\documentclass[letterpaper,11pt,leqno]{article}

\usepackage{paper}
\AtEndEnvironment{thebibliography}{\clearpage}
\usepackage{math}
\usepackage{nicefrac}
\usepackage{verbatim}
\usepackage{placeins}
\usepackage{float}   %
\usetikzlibrary{positioning, calc, arrows.meta, fit, backgrounds}

\definecolor{accent}{RGB}{78,121,167}
\definecolor{accent2}{RGB}{199,107,107}
\definecolor{accent3}{RGB}{119,175,175}

\hypersetup{pdftitle={Who Bears the Markdown?}}

\newcommand{\ExAkmFirms}{79{,}156} %
\newcommand{\ExAkmN}{17{,}955{,}128} %

\newcommand{\KssShMtwoCovRecord}{-0.0796}
\newcommand{\KssShMtwoCovAdjusted}{-0.0759}
\newcommand{\KssShMtwoCovAdjustedMin}{-0.0777}
\newcommand{\KssShMtwoCovAdjustedMax}{-0.0751}
\newcommand{\KssShMtwoCovKStar}{21}
\newcommand{\KssShMFirmVarRecord}{0.215}
\newcommand{\KssShMFirmVarAdjusted}{0.205}
\newcommand{\KssShMWorkerVarRecord}{0.100}
\newcommand{\KssShMWorkerVarAdjusted}{0.087}
\newcommand{\KssShWorkerVarFallMin}{7}
\newcommand{\KssShWorkerVarFallMax}{15}
\newcommand{\KssShFirmVarCovChangeBound}{0.01}

\begin{document}

\title{Who Bears the Markdown?}

\author{Edoardo Maria Acabbi, Andrea Alati, Francesco Del Prato
\thanks{
We thank L\'eonard Bocquet, Jake Bradley, Fabrizio Core, Ana Figueiredo, Pieter Gautier, Kyle Herkenhoff, Giovanni Pica, Robert Shimer, Juan Ignacio Vizcaino and participants at the 3rd GEP Conference, SED 2026, CEFAU workshop, and seminars at Tinbergen Institute and USI Lugano for helpful comments.
We acknowledge support by the state of Baden-W\"urttemberg through bwHPC and the German Research Foundation (DFG) through grant INST 35/1597-1 FUGG.
Edoardo Maria Acabbi gratefully acknowledges funding by the Deutsche Forschungsgemeinschaft (DFG, German Research Foundation) through CRC TRR 224 (project C05), project number 326731373.
Francesco del Prato acknowledges financial support from the Carlsberg Foundation, grant CF23-1544.
The findings and conclusions expressed are solely those of the authors and do not represent the views of the Bank of England or its policy committees.\\
Edoardo Maria Acabbi: \emph{Economics Department, University of Mannheim} (\href{mailto:edoardo.maria.acabbi@uni-mannheim.de}{edoardo.maria.acabbi@uni-mannheim.de}).
Andrea Alati: \emph{Monetary Analysis Directorate, Bank of England} (\href{mailto:alati.andrea@gmail.com}{alati.andrea@gmail.com}).
Francesco Del Prato: \emph{Department of Economics and Business Economics, Aarhus University} (\href{mailto:francesco.delprato@econ.au.dk}{francesco.delprato@econ.au.dk}).\\
\emph{First draft}: 1\textsuperscript{st} July 2026.
}}

\date{December 2026}

\begin{titlepage}
\maketitle

\begin{abstract}
We estimate a production function on Portuguese administrative data to measure each worker's markdown (marginal product over pay) without a wage-setting model.
We find that marginal products vary mostly across firms and pay mostly across workers, so markdowns differ widely both within and across employers.
Inside the firm, coworker differences account for 39 percent of markdown variance and mainly affect pay distribution rather than output.
Across firms, pay is only 2.4 percent higher where the same worker produces 10 percent more, and cutting persistent cross-firm markdown variance by 10 percent raises value added by 4.7 percent.
Existing models of monopsony and compensating differentials reproduce only a small share of these costly cross-firm differences.
\end{abstract}

\vspace{1cm}
{\footnotesize{\color{gray}\textsc{Keywords}}: Monopsony, Markdowns, Worker Heterogeneity, Firm Structure}

{\footnotesize{\color{gray}\textsc{JEL Classification}}: J42, J31, D24}
\end{titlepage}

\section{Introduction}
\label{sec:intro}

When an employer pays workers less than the value they add, which workers bear the gap? Studies of employer market power summarize this gap with the markdown: the value of labor's marginal product divided by what labor is paid. Existing estimates recover one markdown per firm or per market. Take two coworkers who each add 40,000 euros to their firm's value added, one paid 20,000 euros and the other 40,000. Their markdowns are 2 and 1, while the firm's markdown is 1.33, the 80,000 euros they jointly add divided by the 60,000 they are paid. The firm average hides that the first worker receives half of what they add and the second all of it.

In this paper, we develop a worker-level measure of labor markdowns and apply it to Portugal from 2005 to 2023, linking a matched employer-employee census to firm accounts. We extend the production-function approach to markdowns \citep{yeh2022monopsony} from the firm to the worker. We recover each worker's marginal product from firm value added and workforce composition, without assuming a model of wage setting or labor supply. Having a markdown for every worker lets us answer three questions firm-level estimates leave open. Does the markdown follow the worker across jobs, or does it stay with the employer? Which markdown differences actually cost aggregate output, since wedges across employers misallocate labor while gaps among coworkers at the same firm may only affect how labor's return is split? And which theories of labor market power fit the data, given that leading models place the markdown at the employer, observable worker groups, or the job and outside offers?

To construct the measure, we define a worker's \emph{claim} as the value of their marginal product in the firm's value added, and the markdown as the claim divided by pay. We recover claims from a production function in which labor enters through three imperfectly substitutable occupational layers, and workers within each layer differ in efficiency according to a quality schedule over education, age, tenure, sex, occupational tasks and contract type. We estimate this schedule jointly with the technology via a control function, using predetermined capital and lagged workforce composition to address simultaneity. Pay never enters the estimation, so a worker's claim does not depend on their own earnings. Across a firm's workforce, claims add up to labor's output elasticity times value added. Dividing by total payroll recovers the standard firm-level markdown, so the pay-weighted average of individual markdowns equals the firm markdown while showing how it is divided inside the firm.

In the Portuguese data, claims lie well above pay, and firm averages miss a large share of how markdowns vary. At the median, a worker's claim is 1.62 times pay, meaning the median worker receives about 62 percent of their claim. The median claim is 1.31 times employer cost, which includes payroll taxes. Managers and professionals keep a larger share, 74 percent against 61 percent in the other layers, because their earnings exceed those of other workers even relative to their higher marginal product. Markdowns also differ widely inside the same workplace. Averages by sector, year and occupational layer explain very little of the variance in log markdowns (4 percent). Firm-year averages explain 61 percent, leaving 39 percent within firm-years. Even adding the occupational layer leaves 31 percent within the same firm, year and layer. Yet a worker's markdown barely moves while a job lasts: 84 percent of log markdown variance lies between worker--firm spells and only 16 percent within them over time.

Who bears the markdown depends both on where a person works and on who they are. Decomposing log claims, log pay and log markdowns into worker and firm components \citep{abowd1999high} with a leave-out correction for limited-mobility bias \citep{kline2020leave} yields an opposite split for claims and pay. The firm component of claims has more than five times the variance of the worker component. For pay, the worker component has nearly three times the variance of the firm component. High-claim employers pass 2.4 log points of a 10 log-point claim advantage into pay and keep the rest. The firm variance of markdowns is therefore more than twice the worker variance. That incomplete pass-through also turns positive wage sorting into negative sorting in markdowns. High-claim firms carry steep markdowns and disproportionately hire workers who earn high pay relative to their claims across jobs. Those workers' lower personal wedges partly offset the firm markdown. This negative markdown sorting is consistent with high-pay-potential workers sorting toward highly productive firms \citep{bartolucci2018identifying, Acabbi2026ladders}, and with evidence that sorting in AKM wage effects misrepresents worker--firm sorting in the labor market \citep{eeckhout2011identifying}.

Two concerns could still confound the decomposition: unmeasured worker skill and selection into voluntary moves. If skilled workers' unmeasured output is credited to their firm while wages follow the worker, firm markdown components and negative sorting could be overstated; yet adjusting claims for the unobserved skill predicted by workers' pay at earlier employers barely alters either the negative covariance or firm pass-through. Likewise, involuntary job loss from establishment closures and sharp downsizings confirms the same employer-driven pattern without relying on voluntary mobility. Workers hired out of failing workplaces reset immediately to the markdown of other new hires at their destination firm, and five years later continuously re-employed leavers carry substantially higher claims with statistically unchanged pay.

Persistent markdown differences across employers carry a large output cost. When a high-markdown firm stops hiring even though an extra worker would add more value there than at a low-markdown rival, labor is misallocated. Reducing persistent across-firm markdown variance by 10 percent raises aggregate value added by 4.7 percent and reallocates 3.5 percent of effective labor. The calculation holds output prices, capital and pay rates fixed. The 4.7 percent is therefore a partial-equilibrium gain in output, not a change in welfare. Because a firm's marginal revenue product equals its markdown times its pay per efficiency unit, separating the two also changes the standard misallocation benchmark \citep{hsieh2009misallocation}: compressing 10 percent of all persistent marginal-product variance raises value added by 7.5 percent, with markdowns accounting for roughly three fifths of that gain. Cross-firm pay-rate differences, which can reflect skill, effort or amenities, account for the rest. Within firms, shrinking 10 percent of persistent markdown gaps across occupational layers adds just 0.4 percent to value added, and moving labor among coworkers inside a layer adds nothing, as they share the same marginal product per efficiency unit.

Workers' own job changes do little to close these cross-firm wedges. Because markdowns separate pay from marginal product, climbing the wage ladder does not reliably carry labor to higher-marginal-product firms: a worker can earn more by moving to a lower-markdown employer where marginal product actually falls. Across nearly 300,000 employer switches, observed mobility adds only 0.09 percent to annual value added on net (0.05 percent once firms' marginal products adjust to the flows), as moves toward lower marginal products offset about two thirds of the gross gains from moves toward higher ones. Pay growth relative to stayers and firm marginal product move in opposite directions in 46.5 percent of moves, close to the 50.1 percent expected if the two were unrelated. Moves with faster relative pay growth still deliver 88 percent of the net annual gain, because gains and losses across the other moves nearly cancel.

Our measure assumes no model of wage setting, so the gap between claim and pay can also reflect costly amenities, amortized hiring costs or backloaded pay. We therefore ask which theories of labor market power match these facts and whether these non-distortionary channels account for the costly cross-firm wedges. Across firms, markdowns rise with a firm's local payroll share ($+2.9$ log points per 10 share points overall, and $+5.8$ among employers paying above the statutory minimum wage), matching oligopsony parameters estimated on Portuguese data. Oligopsony calibrations near that slope, however, generate only 1.4 to 11.1 percent of markdown variance across firms and hiring cohorts on our region-by-industry markets. Instead, the 0.24 firm pass-through of claims into pay accounts for most cross-firm dispersion, rejecting a common labor-supply elasticity across firms and aligning with empirical rent sharing. Non-wage amenities, measured by revealed firm desirability from worker flows \citep{sorkin2018ranking}, explain at most 0.6 percent of within-sector firm markdown variance beyond claims and size.

Inside firms, coworker markdowns within the same year and occupational layer are higher for women and secondary-educated workers and lower for tertiary-educated workers. Fixed-term workers earn less than permanent coworkers at nearly the same claim, opposite to a compensating differential for job insecurity. Over careers, within-job stability, the displacement reset and slow five-year pay catch-up after employer switches fit job-ladder models. Backloaded pay appears mainly among long-tenured managers. If hiring costs drove the gap, the gap between claims and employer cost would equal hiring cost times turnover. Our proxy, formal training spending, moves with the gap but also with firm productivity, so this test remains inconclusive. No single model fits every margin. Revealed amenities, backloaded pay and on-the-job counter-offers leave the cross-firm wedges behind the 4.7 percent output cost in place, and local employer concentration accounts for a small part of them.

\paragraph{Related literature} Our measure joins the production approach to markups and markdowns \citep{deloecker2012markups,yeh2022monopsony,mertens2023labor} with productivity equations that estimate relative marginal products across worker groups \citep{hellerstein1999wages,cardoso2011productivity}. Applying two-way decompositions \citep{abowd1999high,kline2020leave} to claims and markdowns shows how positive wage sorting \citep{card2013workplace,song2019firming,cardoso2016firms} and sorting onto productive firms missed by pay premia \citep{eeckhout2011identifying,bartolucci2018identifying,Acabbi2026ladders} appear as negative sorting in markdowns, complementing work on market power in wage inequality \citep{deb2024marketpower}. Individual markdowns can also be estimated from wage updates at promotions \citep{herkenhoff2026individual}.

We also link worker markdowns to misallocation and mobility: \citet{hsieh2009misallocation} measure output losses from plant marginal-product dispersion, and \citet{berger2022labor} quantify welfare losses in an oligopsony equilibrium. Building from individual workers separates employer markdowns from cross-firm pay-rate differences and isolates between-firm from within-firm dispersion, while our mover results point to weak alignment between wage ladders and productivity flows \citep{albagli2025transitions,bertheau2025ladders}.

Finally, our results speak to models of imperfect labor markets \citep{manning2003monopsony,azar2024monopsonyreview,kline2025labor}, including oligopsony \citep{berger2022labor,janez2025monopsony,bardoczy2026monopsony}, rent sharing and amenities \citep{cardoso2016firms,card2016bargaining,sorkin2018ranking,lamadon2022imperfect}, type-specific markdowns inside the firm \citep{berger_labor_2026, volpe2026preferences,bils2025robinson}, and dynamic search, hiring-cost or backloaded-pay models \citep{burdett1998wage,postelvinay2002equilibrium,gottfries2026dynamic,lazear1981agency}. Rather than committing to one labor-supply structure, we offer empirical targets across firms, coworkers and job switches.

\paragraph{Outline} Section~\ref{sec:theory} defines claims and markdowns, Section~\ref{sec:data} describes the data, and Section~\ref{sec:measurement} estimates the production function. Section~\ref{sec:markdowns} documents markdown dispersion and sorting, Section~\ref{sec:misallocation} evaluates output costs and mobility, Section~\ref{sec:theories} tests theories of labor market power, and Section~\ref{sec:conclusion} concludes.

\section{Claims and markdowns}
\label{sec:theory}

A worker's \emph{claim} is the value of their marginal product in the firm's value added, and the worker's \emph{markdown} is the ratio of that claim to pay. Production-side studies typically recover a single markdown per firm from labor's output elasticity and payroll share. Measuring a markdown for each employee requires a technology that allows marginal products to differ across coworkers. We split labor into imperfectly substitutable occupational layers and let workers within each layer differ in observable quality (Section~\ref{sec:theory_pf}), derive individual claims as the marginal products of that technology (Section~\ref{sec:theory_claims}) and define individual and firm markdowns by comparing claims with pay (Section~\ref{sec:theory_markdown}).

\subsection{The production function}
\label{sec:theory_pf}

Firm $j$ in sector $s$ produces value added
\begin{equation}
Y_{jt}=\exp(\omega_{jt})\,F_{jt}
\label{eq:va}
\end{equation}
in year $t$, where $F_{jt}$ aggregates capital and labor inputs and $\omega_{jt}$ is Hicks-neutral productivity, scaling value added without altering output elasticities or ratios of marginal products. Value added observed in firm accounts also contains measurement error and shocks realized after inputs and pay are chosen; Section~\ref{sec:measurement_va} explains how we separate $Y_{jt}$ from both.

Let $\mathcal N_{jt}$ denote all workers active in the firm's production in year $t$, owners included, and $\mathcal E_{jt}\subseteq\mathcal N_{jt}$ those on the payroll whose earnings we observe. Each worker $i\in\mathcal N_{jt}$ belongs to one of three occupational layers $g(i,t)$: service and manual workers ($g=1$), technicians and clerks ($g=2$), or managers and professionals ($g=3$), which also includes owners who work in the firm. Worker $i$ supplies $m_{ijt}$ full-time-equivalent (FTE) units of labor, measured in October (Section~\ref{sec:data_pay}), and belongs to observable type $k(i,t)$, defined by characteristics within the layer such as education, tenure, sex, occupational tasks and contract type. Each type carries a quality $q_k$, representing the efficiency units supplied per FTE:
\[
\log q_k=c_k+X_k'\alpha,
\]
where $X_k$ collects type characteristics and $c_k$ are fixed normalization constants. One FTE of a type with quality 1.2, for example, supplies the same effective labor as 1.2 FTEs of a type with quality 1. Summing quality-weighted FTEs across workers in layer $g$ gives the layer's effective labor,
\[
L_{jtg}=\sum_{i\in\mathcal N_{jt}:\,g(i,t)=g}q_{k(i,t)}\,m_{ijt}=\sum_k W_{jtgk}\,q_k,
\]
where $W_{jtgk}$ is the FTE mass of type $k$ employed in layer $g$.

In sector $s$, effective labor across the three layers aggregates into $H_{jt}$, which combines with start-of-year capital $K_{jt}$:
\begin{equation}
H_{jt}=\Big(\sum_{g=1}^{3}a_{sg}L_{jtg}^{\nu^{\mathrm{in}}}\Big)^{1/\nu^{\mathrm{in}}},
\qquad
F_{jt}=\big[a_{sK}K_{jt}^{\nu_s}+(1-a_{sK})H_{jt}^{\nu_s}\big]^{\beta_s/\nu_s},
\label{eq:pf}
\end{equation}
with $\sum_g a_{sg}=1$. Returns to scale are governed by $\beta_s$, while $\nu_s$ controls substitution between capital and effective labor, nesting Cobb--Douglas at $\nu_s=0$. Across occupational layers, the weights $a_{sg}$ and inner curvature $\nu^{\mathrm{in}}\le1$ determine substitutability through the elasticity $\sigma^{\mathrm{in}}=1/(1-\nu^{\mathrm{in}})$. Estimating a common $\nu^{\mathrm{in}}$ across sectors alongside the remaining parameters (Section~\ref{sec:measurement}) gives 0.88, or $\sigma^{\mathrm{in}}\approx 8$: layers are close but imperfect substitutes, so a layer's marginal product falls as the firm expands it relative to the other layers. Fixing $\nu^{\mathrm{in}}=1$ would reduce effective labor to the linear sum $H_{jt}=\sum_g a_{sg}L_{jtg}$, making layers perfect substitutes where one efficiency unit of layer $g$ replaces $a_{sg}/a_{sh}$ efficiency units of layer $h$ regardless of the firm's mix, a restriction evaluated in Appendix~\ref{app:nu_one}.

Claims depend on the technology solely through the output elasticities of~\eqref{eq:pf} with respect to total effective labor, capital and each layer's effective labor:
\begin{equation}
\begin{gathered}
\theta_{L,jt}=\beta_s\,\frac{(1-a_{sK})H_{jt}^{\nu_s}}{a_{sK}K_{jt}^{\nu_s}+(1-a_{sK})H_{jt}^{\nu_s}},
\qquad
\theta_{K,jt}=\beta_s-\theta_{L,jt},
\\
\theta_{jtg}\equiv\frac{\partial\log F_{jt}}{\partial\log L_{jtg}}=\theta_{L,jt}\,\frac{a_{sg}L_{jtg}^{\nu^{\mathrm{in}}}}{\sum_{h=1}^{3}a_{sh}L_{jth}^{\nu^{\mathrm{in}}}}.
\end{gathered}
\label{eq:elasticities}
\end{equation}
The three layer elasticities sum to the overall labor elasticity $\theta_{L,jt}$, the percentage rise in value added when all labor inputs expand by one percent, divided across layers in proportion to $a_{sg}L_{jtg}^{\nu^{\mathrm{in}}}$. Because $\nu^{\mathrm{in}}<1$, that numerator rises less than proportionally with a layer's effective labor. In the Cobb--Douglas limit, $\theta_{L,jt}=\beta_s(1-a_{sK})$ is constant across firms, and because every elasticity depends only on parameters, capital and effective labor, Hicks-neutral productivity leaves elasticities unchanged at fixed inputs.

The technology~\eqref{eq:pf} nests the standard single-labor benchmark: with one layer and uniform quality ($q_k=1$), effective labor reduces to total FTEs and every worker in the firm carries the same marginal product per FTE. Allowing imperfectly substitutable occupational layers (via $a_{sg}$ and $\nu^{\mathrm{in}}$) together with within-layer quality differences ($q_k$) lets claims vary both across occupations and across observable types within the same layer.

\subsection{Claims}
\label{sec:theory_claims}

A worker's claim is their labor input multiplied by its marginal product in value added,
\begin{equation}
\mathcal C_{ijt}\equiv m_{ijt}\,\frac{\partial Y_{jt}}{\partial m_{ijt}},
\label{eq:claim}
\end{equation}
valuing each of the worker's FTE units at the marginal product of an additional FTE of the same type. Let
\[
\pi_{ijt}\equiv\frac{q_{k(i,t)}\,m_{ijt}}{L_{jtg(i,t)}}
\]
denote the worker's share of effective labor in their layer.

\begin{proposition}[Claims]
\label{prop:claims}
Under~\eqref{eq:va} and~\eqref{eq:pf}:
\begin{enumerate}[label=(\alph*)]
\item A worker's claim is $\mathcal C_{ijt}=\theta_{jtg(i,t)}\,\pi_{ijt}\,Y_{jt}$.
\item Claims add up to the labor elasticity times value added, $\sum_{i\in\mathcal N_{jt}}\mathcal C_{ijt}=\theta_{L,jt}\,Y_{jt}$.
\item Holding capital, the effective labor of each layer and the worker's type and FTE units fixed, the worker's claim is proportional to $Y_{jt}$.
\end{enumerate}
\end{proposition}

\begin{proof}
FTE units $m_{ijt}$ enter $Y_{jt}$ only through $L_{jtg(i,t)}$, so $\partial Y_{jt}/\partial m_{ijt}=Y_{jt}\,\theta_{jtg}\,q_{k(i,t)}/L_{jtg}$ with $g=g(i,t)$. Multiplying by $m_{ijt}$ gives (a). The shares $\pi_{ijt}$ sum to one within each layer, so summing (a) over workers gives $\sum_g\theta_{jtg}Y_{jt}=\theta_{L,jt}Y_{jt}$, which is (b). By~\eqref{eq:elasticities}, $\theta_{jtg}$ depends only on the parameters, capital and effective labor, and $\pi_{ijt}$ only on the worker's type and FTE units and on $L_{jtg}$. Both are fixed under the conditions of (c), so the claim moves with $Y_{jt}$ alone.
\end{proof}

By part (b), the claims of all workers in a firm sum to the share of value added that the technology assigns to labor, $\theta_{L,jt}Y_{jt}$.\footnote{Capital's claim is $\theta_{K,jt}Y_{jt}$. With decreasing returns, $\beta_s<1$, the claims of labor and capital together, $\beta_sY_{jt}$, fall short of value added.} Substituting $\pi_{ijt}$ into part (a) gives the empirical formula we evaluate:
\begin{equation}
\mathcal C_{ijt}=\theta_{jtg}\,\frac{q_{k(i,t)}\,m_{ijt}}{L_{jtg}}\,Y_{jt},\qquad g=g(i,t).
\label{eq:claim_formula}
\end{equation}
Each claim equals the layer's claim per efficiency unit, $\theta_{jtg}Y_{jt}/L_{jtg}$, multiplied by the worker's efficiency units, $q_{k(i,t)}m_{ijt}$. Because coworkers in the same firm, year and layer share one claim per efficiency unit, their claims differ solely through observable quality and FTE hours, leaving two full-time coworkers of the same type with identical claims.

For example, consider a firm with value added of 1,000,000 euros, a layer elasticity of 0.4 for technicians and clerks, and 20 efficiency units of effective labor in that layer. The claim per efficiency unit in the layer is $0.4\times1{,}000{,}000/20=20{,}000$ euros: a full-time clerk with secondary education and quality 1.2 receives a claim of $1.2\times20{,}000=24{,}000$ euros, while a full-time coworker of quality 1 receives 20,000 euros. Section~\ref{sec:measurement} estimates the parameters entering $\theta_{jtg}$, $q_k$ and $L_{jtg}$ and evaluates~\eqref{eq:claim_formula} at each firm's observed capital and workforce.

Substituting~\eqref{eq:elasticities}, the claim per efficiency unit takes the form
\[
\frac{\theta_{jtg}Y_{jt}}{L_{jtg}}=\theta_{L,jt}\,Y_{jt}\,\frac{a_{sg}L_{jtg}^{\nu^{\mathrm{in}}-1}}{\sum_{h}a_{sh}L_{jth}^{\nu^{\mathrm{in}}}},
\]
varying across layers inside a firm through both the weights $a_{sg}$ and relative effective labor, so an abundant layer commands a lower claim per efficiency unit. At $\nu^{\mathrm{in}}=0.88$, a firm employing twice as many efficiency units of technicians and clerks as an otherwise identical firm (with the same managers) faces a claim per efficiency unit for technicians and clerks roughly 8 percent lower relative to managers, since $2^{-0.12}\approx0.92$. Because productivity is Hicks-neutral, productivity shocks at fixed inputs scale every worker's claim in the same proportion; any layer-biased productivity shock that moved true marginal products unequally would instead appear in our measure as a shift in markdowns.

\subsection{Markdowns}
\label{sec:theory_markdown}

For each worker on the payroll, $i\in\mathcal E_{jt}$, let $\mathcal P_{ijt}$ denote annualized pay before the employer's social-security contribution, placed on the same time basis as the claim (Section~\ref{sec:data}).\footnote{Section~\ref{sec:measurement_markdowns} also compares claims with employer cost, which includes the contribution.} The worker's markdown is the ratio of claim to pay,
\[
\mu_{ijt}\equiv\frac{\mathcal C_{ijt}}{\mathcal P_{ijt}}.
\]
Throughout the paper, $C_{ijt}\equiv\log\mathcal C_{ijt}$ denotes the log claim, $P_{ijt}\equiv\log\mathcal P_{ijt}$ log pay, and $M_{ijt}\equiv C_{ijt}-P_{ijt}=\log\mu_{ijt}$ the log markdown. Substituting~\eqref{eq:claim_formula} yields
\begin{equation}
M_{ijt}=\underbrace{\log Y_{jt}+\log\theta_{jtg}-\log L_{jtg}}_{\text{common to the layer}}
+\log q_{k(i,t)}-\log\frac{\mathcal P_{ijt}}{m_{ijt}},
\qquad g=g(i,t).
\label{eq:markdown}
\end{equation}
Because the first three terms are shared across all workers in the same firm, year and occupational layer, markdown differences among coworkers reduce to differences in observable quality minus differences in pay per FTE unit, and among coworkers of the same observable type they reflect pay differences alone.

Equation~\eqref{eq:markdown} also shows what within-firm comparisons do not depend on. Comparing two coworkers in the same firm, year and occupational layer cancels value added $Y_{jt}$, the labor elasticity $\theta_{L,jt}$, the layer elasticity $\theta_{jtg}$, capital and every parameter of the production technology. Comparing coworkers across layers of the same firm brings back only the layer weights $a_{sg}$ and the inner curvature $\nu^{\mathrm{in}}$, through $\log(a_{sg}/a_{sh})+(\nu^{\mathrm{in}}-1)\log(L_{jtg}/L_{jth})$. Any multiplicative factor shared by a firm's workers in a given year therefore drops out of within-firm comparisons, including an error in the level of $\theta_{L,jt}$, the choice between expected and realized value added (Section~\ref{sec:measurement_va}), and any firm-level wedge between revenue and physical output elasticities due to unobserved output prices. Sampling error in the estimated quality schedule $q_k$ and individual productivity differences missed by our observable types do not cancel, however: the former affects comparisons across observable types, while the latter scales a single worker's output rather than the firm's aggregate claim.

Returning to the example of Section~\ref{sec:theory_claims}, a clerk with quality 1.2 paid 15,000 euros faces a markdown of 1.6 (log markdown 0.47), whereas the quality-1 coworker earning the same pay faces a markdown of 1.33. A second secondary-educated clerk paid 18,000 euros shares the first clerk's 24,000 euro claim and therefore also records a markdown of 1.33. If that second clerk earns more because they are more productive in a dimension our observable types miss, the lower measured markdown reflects unrecorded productivity rather than a higher share of the clerk's output. Any productivity difference omitted by the quality schedule enters measured markdowns in this way.

Aggregating across a firm's payrolled staff yields the firm-level markdown as total claims divided by total payroll, equivalently the pay-weighted average of individual markdowns:
\[
\mu_{jt}\equiv\frac{\sum_{i\in\mathcal E_{jt}}\mathcal C_{ijt}}{\sum_{i\in\mathcal E_{jt}}\mathcal P_{ijt}}
=\sum_{i\in\mathcal E_{jt}}\frac{\mathcal P_{ijt}}{\sum_{l\in\mathcal E_{jt}}\mathcal P_{ljt}}\,\mu_{ijt}.
\]
When every worker in production is on the payroll, Proposition~\ref{prop:claims}(b) reduces this ratio to $\mu_{jt}=\theta_{L,jt}/s_{L,jt}$, where $s_{L,jt}$ is payroll's share of value added. A labor elasticity of 0.8 alongside payroll equal to half of value added, for example, yields a firm markdown of 1.6. This expression is the value-added counterpart to the plant- and firm-level markdowns of \citet{yeh2022monopsony} and \citet{mertens2023labor}.\footnote{They work with gross output: they divide labor's output elasticity by labor's share of revenue, and then by the same ratio for materials, which removes the markup. Our elasticity is that of value added, which is measured in euros, so the claim is a marginal revenue product and the ratio needs no separate step for the markup.}
At a given labor elasticity, the occupational layers and quality schedule leave the firm's aggregate markdown unchanged, determining only how the firm's labor claim $\theta_{L,jt}Y_{jt}$ is divided across individual workers.\footnote{Owners who work in the firm have claims but no observed pay, so in their firms the claims of payrolled workers add up to less than $\theta_{L,jt}Y_{jt}$.}

\section{Data}
\label{sec:data}

Our panel links two administrative Portuguese censuses at the firm level over 2004--2023. \textit{Quadros de Pessoal} (QP) is a matched employer-employee census recording each worker's job, hours, pay and demographics, while the \textit{Sistema de Contas Integradas das Empresas} (SCIE) supplies the firm accounts for value added and non-labor inputs.

\subsection{Workers and firms}
\label{sec:data_sources}

QP is a mandatory annual survey of all private-sector employers with at least one employee, covering nearly the entire private-sector workforce in Portugal \citep{cardoso2016firms,card2016bargaining}. Every record reports a worker's October job details: employer, base pay and supplementary monthly payments, normal and overtime hours, hire date, contract type, occupation, education, age and sex. Because QP captures virtually every employee in a single reference month and also records owners who work in their firm without drawing a payroll wage, we can construct effective labor $L_{jtg}$ across the entire workforce while measuring hours and pay on a common monthly basis.

The three occupational layers map directly from QP's qualification hierarchy: layer 3 comprises top and middle managers, layer 2 supervisors along with highly qualified and qualified professionals, and layer 1 semi-qualified and unqualified workers as well as apprentices. Throughout the text we refer to each layer by the occupations typical of it (Section~\ref{sec:theory}).\footnote{The match is not exact, because layer 2 also includes many skilled manual jobs.}

Within each layer, a worker's type groups education (below secondary, secondary, tertiary), age, tenure (0--1, 2--5 and 6 or more years), sex, fixed-term and part-time status, and three task scores constructed by mapping O*NET task measures to three-digit ISCO occupations.

SCIE, the census of firm accounts compiled by Statistics Portugal, provides value added at market prices (production net of intermediate consumption) alongside intermediate inputs and investment. We deflate value added and earnings to 2010 euros using the same consumer price index. Because each claim is proportional to value added in the same year, the ratio of claim to pay does not depend on the price deflator.

\subsection{Sample}
\label{sec:data_sample}

The estimation covers four broad sectors: manufacturing, construction, wholesale and retail trade, and transport and logistics. We retain firm-years with more than five workers and strictly positive value added, capital and intermediate consumption, since log production-function estimation requires positive inputs and the size cutoff screens out micro-firms with noisy accounts where owners supply much of total labor. The resulting production panel contains 757,894 firm-years across 97,008 firms (Appendix Table~\ref{tab:pf_sample}), with estimation also drawing on each firm's lagged observation to identify persistent productivity.

Among employees in these firms aged 16 to 78, we keep one record per worker and year, selecting the highest-paid job when a worker holds multiple positions. We exclude observations missing education, which cannot be assigned an observable type, and trim the top and bottom 0.5 percent of earnings each year to limit recording outliers; working owners recorded at a managerial qualification level enter layer 3.

Because the main analysis relies on expected claims built from a forecast of value added using each firm's prior years (Section~\ref{sec:measurement_va}), a firm's initial year in the panel drops out of the baseline sample. That leaves 19,194,082 worker-years over 2005--2023, spanning 3,168,339 workers and 660,544 firm-years across 83,444 firms. Appendix Table~\ref{tab:data_summary} summarizes workers and firms in this main sample (with panel C also listing summary statistics for the expected claims and markdowns built in Section~\ref{sec:measurement}), while Appendix~\ref{app:pf_sample} describes the larger panel available for realized claims.

\subsection{Pay and labor input}
\label{sec:data_pay}

A worker's FTE labor input $m_{ijt}$ equals normal weekly October hours divided by 40, capped at one and excluding overtime, with missing hours coded as full time. Working owners supply one FTE unit split evenly across the firms in which they work. These FTE units enter both effective labor $L_{jtg}$ in the production function and the claim formula~\eqref{eq:claim_formula}.

Annualized pay $\mathcal P_{ijt}$ multiplies October earnings (base pay, overtime and regular and irregular monthly payments) by 14, reflecting Portugal's statutory fourteen monthly installments per year (twelve months plus holiday and Christmas subsidies). For full-year employees this matches annual earnings, while for workers hired mid-year it measures the full-year earnings rate on October terms. Because pay excludes the employer's 23.75 percent social-security contribution, total employer cost per worker equals $1.2375\,\mathcal P_{ijt}$.

Workers hired during the year enter claims and pay differently. Pay is a full-year rate on October terms. Claims come from a production function that links annual value added to October FTEs, so a worker hired in July counts as a full year of labor but produces for only half of it. The 0--1 year tenure loading absorbs this shorter presence together with any lower productivity of new hires (Table~\ref{tab:pf_schedule}). Recent hires' claims therefore carry a duration discount that their annualized pay does not, which lowers their markdowns.

\section{Measuring individual markdowns}
\label{sec:measurement}

Computing a worker's claim as in~\eqref{eq:claim_formula} requires two objects that are not directly observed in the data: the technology parameters that govern the layer elasticities $\theta_{jtg}$ and the quality schedule $q_k$, and a measure of firm value added $Y_{jt}$.
We estimate the production function and the quality schedule jointly (Section~\ref{sec:measurement_pf}).
To prevent contemporaneous firm-level shocks from passing mechanically into markdowns, we measure value added by its expected value, forecasted using past information (Section~\ref{sec:measurement_va}).
Section~\ref{sec:measurement_estimates} reports the production function estimates, and Section~\ref{sec:measurement_markdowns} examines the resulting distribution of markdowns.

\subsection{Estimating the production function}
\label{sec:measurement_pf}

We estimate the production parameters of~\eqref{eq:pf} sector by sector jointly with a quality schedule pooled across the four sectors.
How value added varies with capital and with the effective labor of each occupational layer identifies the output elasticities, while how value added moves with workforce composition identifies the quality schedule.
When two workforces supply the same FTE units within a layer and one holds more workers of a given type, the resulting difference in value added identifies what that type contributes to output.
Pay never enters the estimation: a characteristic that raises earnings without raising output does not raise a worker's claim, which is what gives the gap between claims and pay its economic content.

Because firms choose inputs knowing their productivity, regressing value added directly on inputs confounds technological parameters with unobserved productivity.
We address simultaneity following the control-function approach of \citet{ackerberg2015identification}, building on \citet{olley1996dynamics} and \citet{levinsohn2003estimating}. Identification rests on the timing of input choices: start-of-year capital and the previous year's workforce, both its size in each layer and its composition across types, were chosen before this year's productivity innovation and are therefore orthogonal to it.\footnote{Because SCIE records deflated euro value added rather than physical quantities, the estimated elasticities are revenue elasticities, and firm-specific price variation outside firm and sector-year effects enters the productivity residual \citep{klette1996inconsistency,bond2021unpleasant}.
As Section~\ref{sec:theory_markdown} shows, any firm-year price wedge cancels out of coworker comparisons.}
The parameter $\nu^{\mathrm{in}}$ governing substitution across occupational layers is common to the four sectors and estimated alongside the other parameters determining effective labor in~\eqref{eq:pf}.
Appendix~\ref{app:pf_estimation} details the first stage, the moment conditions, the iterated GMM estimator and the overidentification test.

\subsection{Expected value added}
\label{sec:measurement_va}

Recorded value added in firm accounts, $V_{jt}$, differs from the expected value added $Y_{jt}$ of Section~\ref{sec:theory_pf} because it also absorbs measurement error and developments occurring after inputs and pay are set, such as a late order or delayed payment:
\begin{equation}
\log V_{jt}=\log Y_{jt}+\varepsilon_{jt}.
\label{eq:va_measured}
\end{equation}
Measuring claims from $V_{jt}$ would fold those transitory shocks into the gap between claim and pay and overstate markdown dispersion across firms.
We identify $Y_{jt}$ as the value added the firm expected when making its input choices by assuming $\mathbb{E}[\exp(\varepsilon_{jt})|\mathcal I_{jt}] = 1$, given the firm's information set $\mathcal I_{jt}$.

We construct expected value added from the first stage of the production function estimation.
Writing $\hat\phi_{jt}$ for the first-stage fit from the production-function estimation and $\hat e_{jt}\equiv\log V_{jt}-\hat\phi_{jt}$ for its residual, the forecast is
\begin{equation}
\hat Y_{jt}=\exp(\hat\phi_{jt})\,\frac{1}{n_{jt}}\sum_{\tau\in\mathcal T_{jt}}\exp(\hat e_{j\tau}),
\label{eq:va_forecast}
\end{equation}
where $\mathcal T_{jt}$ denotes the firm's earlier years in the panel and $n_{jt}$ their count, so current inputs drive year-to-year movements while earlier years set only the firm's persistent level.

Throughout the main text we work with expected claims built on $\hat Y_{jt}$, reserving the term realized claims for those evaluated at measured value added $V_{jt}$.
Moving from expected to realized claims rescales every worker's claim in a firm-year by the common factor $V_{jt}/\hat Y_{jt}$ while leaving pay unchanged, so comparisons among coworkers remain identical and only the firm-year component shifts.\footnote{The difference between the two measures is mechanical in this sense, and it says nothing about whether firms insure their workers against shocks.}
Appendix~\ref{app:expected_va} details the forecast's properties, and Appendix Table~\ref{tab:claim_va_robustness} compares the two claim concepts.

\subsection{Estimates}
\label{sec:measurement_estimates}

Depending on the sector, workers' claims sum on average to between 73 and 82 percent of firm value added, which equals the output elasticity of labor in each firm-year (Table~\ref{tab:pf_technology}, panel A).
Across occupational layers, the estimated curvature parameter is $\nu^{\mathrm{in}}=0.880$ (standard error $0.013$), corresponding to an elasticity of substitution of 8.4 (standard error 0.9): the layers are close but not perfect substitutes, and the data reject $\nu^{\mathrm{in}}=1$.

\begin{table}[H]
\caption{Output elasticities and substitution across occupational layers}
\centering
\begingroup
\renewcommand{\arraystretch}{1}
\setlength{\tabcolsep}{5.5pt}
\begin{tabular*}{\textwidth}{@{\extracolsep{\fill}}lcccc@{}}
\toprule
 & Manufacturing & Construction & Wholesale/retail & Logistics \\
\midrule
\multicolumn{5}{l}{\textit{A. Output elasticity of labor}} \\
Estimated substitution (baseline) & 0.786 & 0.809 & 0.823 & 0.731 \\
Perfect substitutes & 0.810 & 0.826 & 0.847 & 0.753 \\
Elasticity of substitution across layers & \multicolumn{4}{c}{8.4 (0.9)} \\
\midrule
\multicolumn{5}{l}{\textit{B. Baseline labor elasticity by occupational layer}} \\
Service and manual workers & 0.245 & 0.167 & 0.226 & 0.080 \\
Technicians and clerks & 0.438 & 0.514 & 0.461 & 0.586 \\
Managers and professionals & 0.104 & 0.128 & 0.136 & 0.065 \\
\midrule
\multicolumn{5}{l}{\textit{C. Capital and returns to scale, baseline}} \\
Output elasticity of capital & 0.042 & 0.042 & 0.019 & 0.033 \\
Capital cost share (median) & 0.113 & 0.063 & 0.103 & 0.162 \\
Returns to scale & 0.828 (0.015) & 0.851 (0.020) & 0.842 (0.017) & 0.764 (0.027) \\
\bottomrule
\end{tabular*}
\endgroup
\note[Notes]{Corrected iterated GMM estimates for 2004--2023, firms with more than five employees. Output elasticities are means across firm-years. The baseline estimates a common elasticity of substitution across occupational layers. The alternative treats the layers as perfect substitutes in effective labor units ($\nu^{\mathrm{in}}=1$, Appendix~\ref{app:nu_one}). The three entries in panel B sum to the baseline labor elasticity up to rounding. The capital cost share is the median ratio of the user cost of capital times the capital stock to value added. Standard errors are in parentheses where reported.}
\label{tab:pf_technology}
\end{table}

Panel B breaks the baseline labor elasticity down by occupational layer.
In manufacturing, technicians and clerks account for 0.438 of the overall 0.786 labor elasticity, ahead of service and manual workers (0.245) and managers and professionals (0.104), reflecting both each layer's weight in the aggregator and the volume of effective labor it supplies.
Panel C benchmarks the estimated capital elasticity against the median capital cost share and finds it smaller in all four sectors.

Table~\ref{tab:pf_schedule} turns to how the production function values observable worker traits within an occupational layer.
Consider two service and manual workers at the same employer who work identical hours and differ only in schooling.
The 0.182 coefficient on secondary education implies roughly a 20 percent higher claim relative to workers below secondary schooling, and among managers and professionals that premium reaches 55 percent.

\begin{table}[H]
\caption{Worker characteristics and estimated labor efficiency}
\centering
\begingroup
\renewcommand{\arraystretch}{1}
\setlength{\tabcolsep}{5.5pt}
\begin{tabular*}{\textwidth}{@{\extracolsep{\fill}}lccc@{}}
\toprule
Characteristic & \shortstack{Service and\\manual workers} & \shortstack{Technicians\\and clerks} & \shortstack{Managers and\\professionals} \\
\midrule
\multicolumn{4}{l}{\textit{A. Education, tenure and sex}} \\
Secondary education & 0.182 (0.031) & 0.228 (0.026) & 0.436 (0.066) \\
Tertiary education & 0.193 (0.086) & 0.065 (0.055) & 0.428 (0.080) \\
Tenure of 0--1 years & $-$0.157 (0.027) & $-$0.298 (0.021) & $-$0.189 (0.042) \\
Tenure of 6 or more years & 0.033 (0.016) & 0.054 (0.010) & 0.028 (0.024) \\
Female & 0.099 (0.045) & 0.083 (0.042) & 0.104 (0.072) \\
\midrule
\multicolumn{4}{l}{\textit{B. Occupational tasks}} \\
Cognitive tasks & 0.049 (0.013) & 0.061 (0.015) & 0.067 (0.042) \\
Routine cognitive tasks & 0.027 (0.010) & 0.032 (0.010) & 0.043 (0.038) \\
Manual tasks & $-$0.004 (0.015) & 0.009 (0.017) & 0.019 (0.031) \\
\midrule
\multicolumn{4}{l}{\textit{C. Characteristics with a common coefficient across layers}} \\
Fixed-term contract & \multicolumn{3}{c}{0.010 (0.012)} \\
Part-time work & \multicolumn{3}{c}{0.144 (0.018)} \\
Age, in decades from 40 & \multicolumn{3}{c}{0.088 (0.009)} \\
Squared age in decades from 40 & \multicolumn{3}{c}{$-$0.025 (0.004)} \\
\bottomrule
\end{tabular*}
\endgroup
\note[Notes]{Coefficients in log efficiency units per full-time equivalent, estimated from firm output under the baseline technology. Local sandwich standard errors are in parentheses. The reference categories are education below secondary, tenure of 2--5 years, male, and an open-ended full-time contract. Task scores are standardized within occupational layer. The age terms are $(\mathrm{age}-40)/10$ and its square. Appendix Table~\ref{tab:pf_schedule_full} reports both technology specifications and describes the task scores.}
\label{tab:pf_schedule}
\end{table}

Several patterns in Table~\ref{tab:pf_schedule} have direct consequences for our estimated markdowns.
Within occupational layers, the estimated efficiency return to tertiary schooling does not exceed that to secondary schooling.
The two loadings are nearly equal among service and manual workers (0.193 against 0.182) and managers and professionals (0.428 against 0.436), while among technicians and clerks tertiary schooling carries a smaller loading than secondary (0.065 against 0.228, standard error 0.055).
Much of the productivity return to university education operates through sorting into higher layers and more cognitive occupations, both held fixed in Table~\ref{tab:pf_schedule}.
University graduates also make up only a small share of the lower two layers (4.6 percent in layer 1 and 11.6 percent in layer 2, against 65.7 percent in layer 3; Appendix Table~\ref{tab:data_summary}), leaving those within-layer loadings less precisely estimated.
By gender, the schedule assigns women claims roughly 9 to 11 percent higher than those of otherwise comparable men in the same occupational layer.
This difference is statistically significant for service and manual workers and, narrowly, for technicians and clerks, but not for managers and professionals.
Finally, the loadings on tenure of 0--1 years also absorb the part-year presence of recent hires (Section~\ref{sec:data_pay}).

\FloatBarrier

\FloatBarrier
\subsection{From claims to markdowns}
\label{sec:measurement_markdowns}

Evaluating~\eqref{eq:claim_formula} at the estimated parameters, each firm's observed capital and workforce, and expected value added $\hat Y_{jt}$ gives every worker's claim, and dividing that claim by annualized pay yields the markdown.
Markdowns are computed for payrolled workers with positive earnings in firm-years that have a value-added forecast, the main sample of Section~\ref{sec:data_sample}.
Working owners carry claims without recorded pay, so they have no markdown of their own while their claims reduce the labor share remaining for payrolled staff.

At the median across all worker-years, the estimated claim equals 1.62 times pay, meaning the median worker takes home about 62 percent of their claim (Table~\ref{tab:distribution}).
Dispersion is wide even across the interquartile range, spanning from 1.17 to 2.29 times pay; evaluated against total employer cost including social-security contributions, the median ratio is 1.31 (Appendix Table~\ref{tab:closing_level}).

Across broad groups in Table~\ref{tab:distribution}, managers and professionals receive 74 percent of their claim at the median, ahead of the 61 percent received by both service and manual workers and technicians and clerks.
Recent hires receive 72 percent of their claim, against 59 percent for longer-tenured workers. Part of this gap is the duration discount in their claims (Section~\ref{sec:data_pay}).
Women receive 58 percent of their claim at the median against 64 percent for men, a raw gap that Section~\ref{sec:theories_types} revisits among coworkers in the same firm, year and occupational layer.
Even wider than these differences in group medians is the spread inside every row of Table~\ref{tab:distribution}: even within managers and professionals, the middle half of workers spans claims from 0.89 to 2.04 times pay. Section~\ref{sec:markdowns} decomposes where that dispersion comes from across firms, coworkers and jobs.

\begin{table}[H]
\caption{Individual markdowns by worker characteristics}
\centering
\begingroup
\setlength{\tabcolsep}{5.5pt}
\renewcommand{\arraystretch}{0.78}
\begin{tabular*}{\textwidth}{@{\extracolsep{\fill}}lrrrr@{}}
\toprule
Worker group & Worker-years & \shortstack{Median\\claim/pay} & \shortstack{Middle 50\%\\of claim/pay} & \shortstack{Median pay as\\\% of claim} \\
\midrule
\textbf{All workers} & \textbf{19,194,082} & \textbf{1.62} & \textbf{1.17--2.29} & \textbf{62\%} \\
\midrule
\multicolumn{5}{l}{\textit{A. Occupational layer}} \\
Service and manual workers & 6,516,978 & 1.64 & 1.21--2.27 & 61\% \\
Technicians and clerks & 11,179,013 & 1.64 & 1.19--2.32 & 61\% \\
Managers and professionals & 1,498,091 & 1.34 & 0.89--2.04 & 74\% \\
\midrule
\multicolumn{5}{l}{\textit{B. Education}} \\
Below secondary & 9,517,663 & 1.52 & 1.13--2.08 & 66\% \\
\bottomrule
\end{tabular*}
\endgroup
\note[Notes]{Each worker-year receives equal weight. The markdown is the worker's estimated claim on expected value added divided by annualized pay. The middle 50\% spans the 25th to 75th percentiles. Each panel groups workers by one characteristic at a time, so comparisons include differences in where the groups work. Low and high task scores are defined relative to the worker-year median within sector and occupational layer, with ties in the low group. FTE measures hours relative to full time. Missing sex, contract type and hours are coded as male, permanent and full-time, respectively.}
\label{tab:distribution}
\end{table}

\FloatBarrier

\section{Individual markdowns}
\label{sec:markdowns}

Individual markdowns vary along two margins that firm-level averages hide: across employers and among coworkers inside the same workplace.
We first measure how much dispersion lies within firms and how stable a worker's markdown stays over a spell (Section~\ref{sec:markdowns_levels}).
We then use worker mobility to separate the firm and worker components of claims, pay and markdowns (Section~\ref{sec:decomposition}), and trace why the two markdown components covary negatively (Section~\ref{sec:markdowns_covariance}).

\subsection{Where markdowns vary}
\label{sec:markdowns_levels}

A firm average misses nearly two fifths of the variation in individual markdowns.
Assigning every worker the mean log markdown at their firm in that year leaves 39.0 percent of total variance unaccounted for (Table~\ref{tab:resolution}).
Distinguishing occupational layers within the firm only brings that share down to 30.7 percent (Appendix Figure~\ref{fig:individual_markdown_distribution}).
Roughly \nicefrac{4}{5} of what the firm average misses therefore lies among coworkers at the same level of the hierarchy.
This spread combines differences in how much of their claim similar coworkers receive with unobserved productivity differences that our worker types do not capture.\footnote{Proxying for unobserved skill with workers' pay at earlier employers (net of former employers' pay premiums), however, lowers the extrapolated within-cell share by only about 0.8 percentage points, from 30.7 to 29.9 percent (Appendix~\ref{app:closing_skill}).}

\begin{table}[H]
\caption{Share of individual variation missed by group averages}
\centering
\begingroup
\setlength{\tabcolsep}{5.5pt}
\renewcommand{\arraystretch}{1}
\begin{tabular*}{\textwidth}{@{\extracolsep{\fill}}lccc@{}}
\toprule
Workers grouped by & Markdown & Claim & Pay \\
\midrule
Sector, year and occupational layer & 96.0\% & 88.0\% & 74.7\% \\
Firm and year & 39.0\% & 21.8\% & 56.9\% \\
Firm, year and occupational layer & 30.7\% & 16.9\% & 40.2\% \\
\bottomrule
\end{tabular*}

\endgroup
\note[Notes]{Each entry is the percentage of the outcome's total variance that remains among workers in the same group. Outcomes are the log markdown, log expected claim and log annualized pay. Group averages are means of these log outcomes. Each worker-year receives equal weight. Appendix Table~\ref{tab:resolution_full} gives the full breakdown.}
\label{tab:resolution}
\end{table}

The claim and pay columns of Table~\ref{tab:resolution} show why firm averages fall short.
Within firm-years, 56.9 percent of total log-pay variance remains among coworkers, compared with only 21.8 percent of log-claim variance, so a firm mean tracks individual claims far better than individual pay.
That gap matters even for simple ranking.
Sorting workers by the average markdown of their coworkers in the same firm and year identifies 63.3 percent of those in the top markdown decile (against 10 percent by chance; Appendix Table~\ref{tab:closing_firm_average}), missing more than one in three high-markdown workers.

Observed demographics and job traits account for only part of this coworker spread.
A regression on sex, education and age absorbs 15 percent of the variance remaining within firm-year-layer cells (Appendix Table~\ref{tab:observables}, column 5).

Although coworkers differ widely in their markdowns, a worker's own markdown shifts little while a job lasts (Table~\ref{tab:closing_four_blocks}).
Across spells observed for at least five eligible years, 84 percent of expected-claim log markdown variance lies between jobs and only 16 percent occurs within jobs over time.
Differences across jobs held by coworkers hired at the same firm in the same year account for 20.7 percent of total variance, while the remaining 63.2 percent combines differences across employers with differences across hiring cohorts.

\begin{table}[H]
\caption{Markdown dispersion between and within jobs}
\centering
\begingroup
\setlength{\tabcolsep}{5pt}
\begin{tabular*}{\textwidth}{@{\extracolsep{\fill}}lcccc@{}}
\toprule
 & \multicolumn{2}{c}{Expected claims} & \multicolumn{2}{c}{Realized claims}\\
\cmidrule(lr){2-3}\cmidrule(lr){4-5}
 & Variance & Share (\%) & Variance & Share (\%)\\
\midrule
\textit{Between jobs} & 0.236 & 83.8 & 0.239 & 68.9\\
\quad Across hiring cohorts & 0.178 & 63.2 & 0.179 & 51.7\\
\quad Across jobs in the same hiring cohort & 0.058 & 20.7 & 0.060 & 17.2\\
\midrule
\textit{Within jobs over time} & 0.046 & 16.2 & 0.108 & 31.1\\
\quad Changes common to the firm and year & 0.022 & 7.9 & 0.085 & 24.4\\
\quad Remaining changes within the job & 0.023 & 8.3 & 0.023 & 6.7\\
\midrule
Total & 0.282 & 100.0 & 0.347 & 100.0\\
\bottomrule
\end{tabular*}
\endgroup
\note[Notes]{Both claim measures use the same 11{,}020{,}556 worker-years in 1{,}104{,}953 worker--firm spells. Spells have at least five eligible years, excluding the first tenure band (0--1 years). The outcome is the log markdown after subtracting the sector-year mean. A hiring cohort comprises workers hired by the same firm in the same year. The common firm-year component is estimated after removing each job's mean. Shares are percentages of total variance for each claim measure. Subtotals are calculated before rounding.}
\label{tab:closing_four_blocks}
\end{table}

Switching from expected to realized claims lifts the within-job share from 16 to 31 percent, with the entire increase concentrated in movements shared across coworkers at the same firm.
Valuing claims at realized output feeds each year's surprise in firm value added into every worker's claim (Section~\ref{sec:measurement_va}), raising the variance of common firm-year changes from 0.022 to 0.085 while leaving idiosyncratic within-job variance unchanged at 0.023.\footnote{Appendix Table~\ref{tab:closing_four_blocks_full} shows how the shares vary with the minimum number of years per job and the hiring cohorts included.}

\FloatBarrier

\subsection{Worker and firm components}
\label{sec:decomposition}

\begin{figure}[t]
\caption{Worker and firm components of claims, pay and markdowns}
\centering
\includegraphics[width=\textwidth,height=.65\textheight,keepaspectratio]{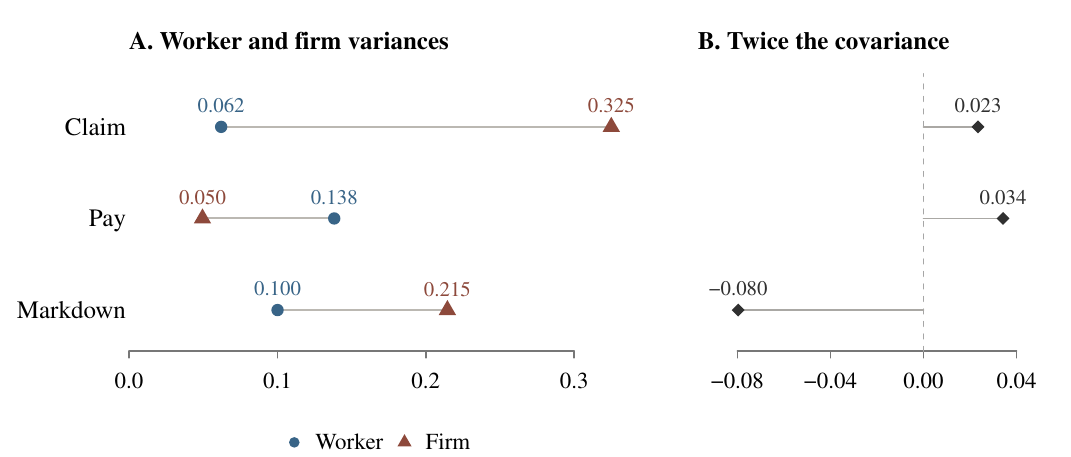}
\note[Notes]{Each row decomposes a different outcome: log claim, log annualized pay or log markdown. Panel A reports the variances of the worker and firm components. Panel B reports twice their covariance, the term that enters the variance decomposition. Estimates use the leave-out correction on the same 17{,}830{,}204 worker-years. The models include worker, firm and year effects and $(\mathrm{age}-40)^2$. Appendix Table~\ref{tab:kss_variance_components} reports the plug-in and corrected estimates, including residual variances.}
\label{fig:var_decomp_akm_kss}
\end{figure}

To separate how much of a worker's markdown travels across employers from how much stays with the firm, we estimate a two-way fixed-effects model \citep{abowd1999high} for log claims, log pay and log markdowns.
Each outcome is written as the sum of a portable worker component $\theta$, a firm component $\psi$ shared by all of a firm's workers, year effects and a control for age, identified from workers who switch employers.
We subscript the components by outcome as $\theta_C,\theta_P,\theta_M$ and $\psi_C,\psi_P,\psi_M$.\footnote{These $\theta$ are worker components, not the output elasticities $\theta_{L,jt}$ and $\theta_{jtg}$ of Section~\ref{sec:theory}.}
Since $M=C-P$ and all three regressions use the same regressors and sample, $\theta_M=\theta_C-\theta_P$ and $\psi_M=\psi_C-\psi_P$ hold identically.
Estimating firm effects from small numbers of movers inflates component variances and biases their covariance downward, so we apply the heteroskedasticity-robust leave-out correction of \citet{kline2020leave}.

Claims and pay split in opposite directions across workers and firms (Figure~\ref{fig:var_decomp_akm_kss}, panel A). For claims, the variance of the firm component is more than five times that of the worker component, 0.325 against 0.062. For pay, the worker component has the larger variance, 0.138 against 0.050. For markdowns, both components are large: the firm variance is 0.215 and the worker variance 0.100.\footnote{Allowing for errors shared among coworkers and within a worker's job lowers the worker variances by \KssShWorkerVarFallMin{} to \KssShWorkerVarFallMax{} percent and changes the firm variances and the covariances by less than \KssShFirmVarCovChangeBound{} (Appendix~\ref{app:kss_shared}).}%

\begin{figure}[t]
\caption{Firm claim, pay and markdown components}
\centering
\subcaptionbox{Claims and pay}{\includegraphics[width=.48\textwidth]{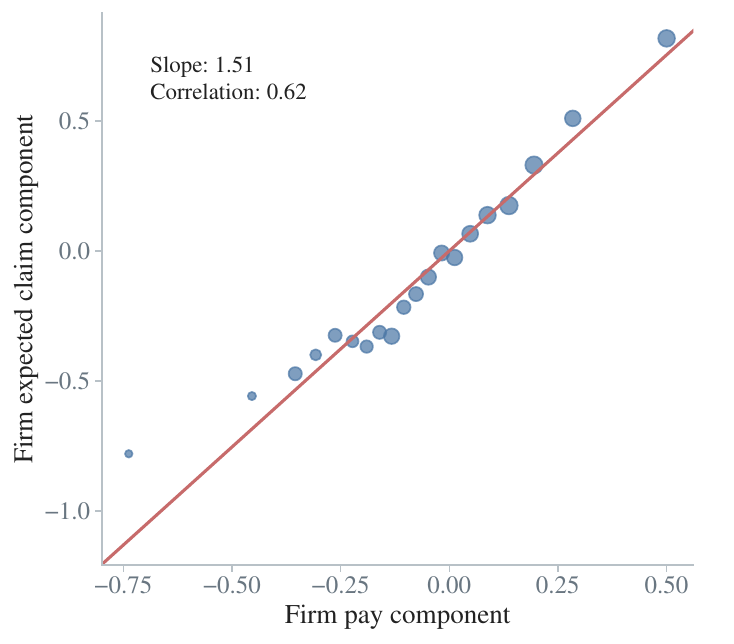}}\hfill
\subcaptionbox{Markdowns and pay}{\includegraphics[width=.48\textwidth]{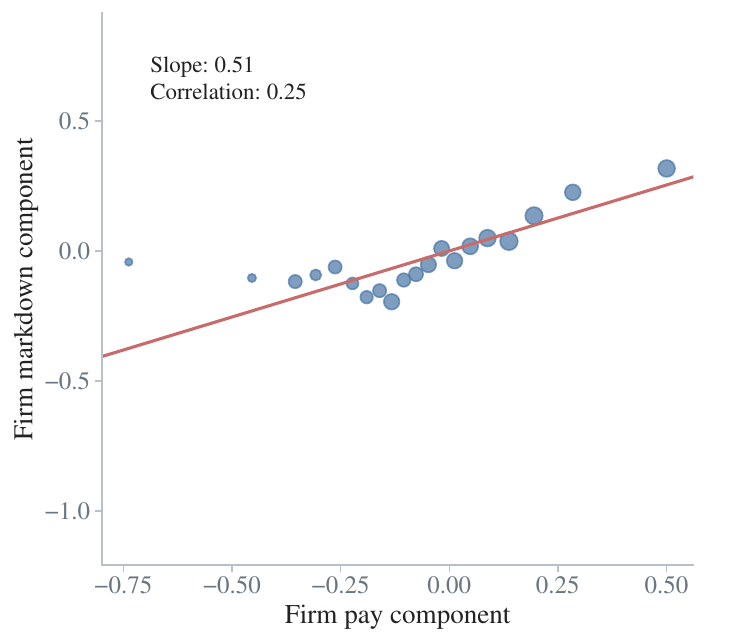}}
\note[Notes]{Uncorrected firm components from models with worker, firm and year effects and $(\mathrm{age}-40)^2$. The common plug-in sample has \ExAkmN{} worker-years and \ExAkmFirms{} firms. Points are twenty equal-count firm-rank bins with worker-year-weighted means. Lines are weighted regressions over all firms, using their worker-year counts.}
\label{fig:firm_wage_markdown_components}
\end{figure}

Panel B of Figure~\ref{fig:var_decomp_akm_kss} shows how worker and firm components align. Both pay and claims exhibit positive sorting, with high-component workers disproportionately employed at high-component firms. For markdowns, the association flips sign: workers whose markdowns tend to be low wherever they work are concentrated at firms with high markdown components. Figure~\ref{fig:firm_wage_markdown_components} shows how firm pay tracks firm claims, and Table~\ref{tab:anatomy} decomposes that negative markdown covariance.

Employers that pay more to the same workers also have substantially higher claim components (Figure~\ref{fig:firm_wage_markdown_components}). The two firm components correlate at 0.62, and the claim component rises by 1.51 log points for every log point of firm pay (panel A), so firm markdowns rise with firm pay as well (panel B). Regressing in the other direction yields a pass-through slope of 0.242: a firm whose claim component is 10 log points higher has a pay component only 2.4 log points higher (Appendix Table~\ref{tab:closing_passthrough}).\footnote{The two slopes come from regressions in opposite directions, so they are not reciprocals. With a correlation of 0.62, a slope of 1.51 in one direction implies a slope of about $0.62^2/1.51\approx0.25$ in the other.} Firms retain most of their claim advantage rather than passing it into wages, which explains why the firm component of markdowns is so large.

Involuntary job loss gives the same answer, which matters because the decomposition rests on workers who mostly choose to move.
At failing workplaces where output fell faster than pay, workers hired straight out of a closing establishment had markdowns 9.2 log points below those of other new hires joining the same firm and layer, yet they start at essentially the same markdown as those peers.
Consistently, among continuously re-employed workers displaced by an establishment closure or sharp downsizing, claims stand 13.6 log points above matched controls five years later while pay is statistically unchanged (Appendix~\ref{sec:markdowns_jobloss}).

\subsection{Why worker and firm components covary negatively}
\label{sec:markdowns_covariance}
Because $\psi_M=\psi_C-\psi_P$ and $\theta_M=\theta_C-\theta_P$, their covariance is
\[
\operatorname{Cov}(\psi_M,\theta_M)
=\operatorname{Cov}(\psi_C,\theta_C)
+\operatorname{Cov}(\psi_P,\theta_P)
-\bigl[\operatorname{Cov}(\psi_C,\theta_P)+\operatorname{Cov}(\psi_P,\theta_C)\bigr].
\]
Table~\ref{tab:anatomy} reports the three pieces with the KSS correction of Figure~\ref{fig:var_decomp_akm_kss}.
The first two are the worker--firm covariances for claims and for pay taken on their own, and both are positive.
The term in brackets pairs the firm component of one outcome with the worker component of the other.
It enters with a minus sign because pay is subtracted from the claim, and it contributes $-0.0686$. Positive sorting in pay \citep{card2013workplace,song2019firming} and in claims offsets about two fifths of that, leaving a markdown covariance of $-0.0398$.\footnote{Wage studies also document sorting into more productive firms \citep{cardoso2016firms}.} In the plug-in decomposition, which separates the two cross terms, this negative contribution comes almost entirely from one pairing: high-claim employers hire workers who earn high pay wherever they work ($-\operatorname{Cov}(\psi_C,\theta_P) = -0.0624$, against $-0.0001$ for $-\operatorname{Cov}(\psi_P,\theta_C)$; Appendix Table~\ref{tab:anatomy_plugin}). Incomplete pass-through turns this positive sorting into a negative markdown covariance. High-claim employers pass about a quarter of their firm claims into pay, so their firm markdowns are steep. The well-paid workers they hire have smaller personal markdowns, which partly offset the firm markdown.

Moreover, most of this sorting runs along dimensions of firm claims that firm pay premia do not reflect. Projecting firm claims on firm pay premia accounts for only about two fifths of the KSS cross-term (and under three tenths of $\operatorname{Cov}(\psi_C,\theta_P)$ in the plug-in estimates), leaving the bulk of the sorting between high-pay workers and high-claim employers orthogonal to $\psi_P$.\footnote{From the KSS variance components in Appendix Table~\ref{tab:kss_variance_components}, $\operatorname{Cov}(\psi_C,\psi_P)=[\operatorname{Var}(\psi_C)+\operatorname{Var}(\psi_P)-\operatorname{Var}(\psi_M)]/2=0.0800$, giving a projection slope of $\psi_C$ on $\psi_P$ of $1.62$; multiplying by $\operatorname{Cov}(\psi_P,\theta_P)=0.0171$ yields $0.0276$, or 40 percent of the $0.0686$ cross-term. In the plug-in estimates, the slope of $1.51$ (Figure~\ref{fig:firm_wage_markdown_components}) times $\operatorname{Cov}(\psi_P,\theta_P)=0.0118$ yields $0.0178$, or 29 percent of $\operatorname{Cov}(\psi_C,\theta_P)=0.0624$.} This matches \citet{eeckhout2011identifying}, who show that non-monotonic wage setting in frictional markets prevents firm wage premia from ranking employers by productivity, and \citet{bartolucci2018identifying}, who rank employers directly from balance-sheet profits and find much stronger positive sorting than wage-only decompositions reveal. It also fits a dynamic human-capital ladder \citep{Acabbi2026ladders}: when workers accumulate portable skills faster at more productive firms, they sort toward high-claim employers even when static firm pay lags behind current marginal products, trading part of current pay for steeper future earnings.

\begin{table}[t]
\caption{Why worker and firm markdown components covary negatively}
\centering
\begingroup
\setlength{\tabcolsep}{5.5pt}
\begin{tabular*}{\textwidth}{@{\extracolsep{\fill}}lllr@{}}
\toprule
Firm component & Worker component & Accounting term & Contribution\\
\midrule
Claim & Claim & \(\operatorname{Cov}(\psi_C,\theta_C)\) & \(0.0117\)\\
Pay & Pay & \(\operatorname{Cov}(\psi_P,\theta_P)\) & \(0.0171\)\\
\multicolumn{2}{@{}l}{Claim and pay, crossed} & \(-[\operatorname{Cov}(\psi_C,\theta_P)+\operatorname{Cov}(\psi_P,\theta_C)]\) & \(-0.0686\)\\
\midrule
Markdown & Markdown & Total covariance & \(-0.0398\)\\
\bottomrule
\end{tabular*}
\endgroup
\note[Notes]{The firm component is common to workers at the same firm. The worker component follows the worker across employers. Because log markdown equals log claim minus log pay, the two claim--pay covariances enter with a minus sign. Estimates use leave-out corrected components on the same 17{,}830{,}204 worker-years as Figure~\ref{fig:var_decomp_akm_kss}. Appendix Table~\ref{tab:anatomy_plugin} reports the full decomposition based on the plug-in estimates.}
\label{tab:anatomy}
\end{table}

Crediting workers with the skill their earlier pay predicts leaves this pattern intact.
Skill that our quality schedule misses would be credited to the firm that employs the worker.
Earlier pay points to such skill: workers who were better paid at previous employers, net of those employers' pay premiums, earn more than their same-layer coworkers today, and the firms that employ them have higher value added for given inputs (Appendix Table~\ref{tab:closing_skill}).
Treating these pay differences entirely as skill and recomputing claims moves the worker--firm markdown covariance by less than one percent, and the firm pay--claim slope stays at 0.21 (Appendix Table~\ref{tab:skill_loading}).
The check departs from our measure on purpose: it lets earlier pay into claims and attributes the whole pay gradient to skill, the case most favorable to the skill reading.
Claims depend on each worker's share of the firm's effective labor, so raising the measured skill of a whole workforce leaves them unchanged.
They move only where coworkers differ.

Taken together, the decomposition assigns the wedge at high-claim firms mainly to the firm, because these firms pass about a quarter of their claim advantage into pay.

Markdowns therefore vary widely among coworkers, persist within jobs and are tied primarily to employers.
Section~\ref{sec:misallocation} measures what these persistent differences cost in aggregate output and whether job changes reduce that cost, before Section~\ref{sec:theories} tests which theories of labor market power can generate them.

\FloatBarrier

\section{The output cost of markdowns}
\label{sec:misallocation}

Section~\ref{sec:markdowns} established that most markdown variation comes from persistent differences across employers, with the remainder spread across occupational layers and coworkers inside the same firm (Tables~\ref{tab:resolution} and~\ref{tab:closing_four_blocks}).
For aggregate output, those two margins work in very different ways.
When markdowns vary across employers, firms stop hiring at different marginal revenue products of labor, which lowers total production.
Markdown gaps among coworkers at the same employer, by contrast, affect how the return to labor is split inside the firm without necessarily distorting total production, since coworkers share the same capital and technology.

We quantify this contrast in partial equilibrium.
After separating firm markdowns from pay rates in marginal revenue products (Section~\ref{sec:misallocation_mrp}), we compute the output gains from compressing persistent markdown dispersion both across firms and across occupational layers inside firms (Section~\ref{sec:misallocation_gains}).
We then decompose the cross-firm gains into firm effects and workforce sorting (Section~\ref{sec:misallocation_components}) and examine whether observed employer-to-employer mobility reallocates labor toward higher-marginal-product firms (Section~\ref{sec:misallocation_incidence}).
Throughout this section we take the measured markdowns as given to establish the output effects.
Section~\ref{sec:theories} then tests which economic mechanisms (oligopsony, rent sharing, amenities, search frictions, hiring costs or backloaded pay) can account for them.

\subsection{Markdowns and marginal products}
\label{sec:misallocation_mrp}

Measuring the output cost of employer markdowns requires separating markdown wedges from pay differences across firms.
A firm's marginal revenue product of labor (marginal product for short) is the value added of one more unit of its effective labor $H_{jt}$, the three-layer aggregate in~\eqref{eq:pf}.
This marginal product equals total worker claims divided by effective labor.
Summing claims and payroll across a firm's workers expresses this marginal product as the product of the firm's markdown and its pay per unit of effective labor,\footnote{We refer to Appendix~\ref{app:misallocation} for the detailed derivation.}
\begin{equation}
\mathrm{MRP}_{jt}=\mu_{jt}\,w_{jt},
\label{eq:misalloc_mrp}
\end{equation}
where $w_{jt}$ denotes total payroll divided by the effective labor of the workers on the payroll, which we refer to as the firm's pay rate.
We can measure a high marginal product either because a firm sets a wide markdown $\mu_{jt}$ or because it pays a high rate $w_{jt}$ per unit of effective labor.

Keeping these two components apart matters because cross-firm differences in $w_{jt}$ need not reflect allocative distortions.
Observable worker types miss dimensions of individual skill, and higher pay rates can also compensate for unobserved effort or workplace amenities.
A standard misallocation calculation along the lines of \citet{hsieh2009misallocation} treats all dispersion in marginal revenue products as distortionary wedges, sweeping pay-rate heterogeneity into the estimated loss.
Identity~\eqref{eq:misalloc_mrp} insulates the markdown component from unmeasured worker skill.
If a firm's employees are uniformly more productive than their observable types indicate, both the firm's claims and its payroll per measured unit of effective labor are overstated by the same factor, leaving their ratio $\mu_{jt}$ unchanged and placing the skill bias inside $w_{jt}$.

In the data, both components account for a substantial share of marginal-product dispersion.
Weighting firms by effective labor within sector-years, log markdowns explain 55 percent of the variance of $\log\mathrm{MRP}_{jt}$ and log pay rates explain 30 percent, with a positive covariance between the two accounting for the remainder.
High-markdown employers thus tend to have high marginal revenue products, and cross-firm pay differentials do not offset those wedges.

\subsection{The output gain}
\label{sec:misallocation_gains}

\label{sec:misallocation_exercise}
Transitory movements in measured markdowns would look like misallocation and inflate the gains from reallocation, so we use only the persistent part of each firm's log markdown.
We start from the firm's average deviation from its sector-year mean and scale it down by the share of that average that is noise.
We measure this share by comparing each firm's average over odd years with its average over even years: a persistent markdown shows up in both, while year-specific noise does not.\footnote{About three-quarters of the dispersion of firm markdowns is persistent, and the correction is small for most firms, since averaging over many years already removes most of the noise. Noise that carries over between neighboring years could make markdowns look more persistent than they are. When we instead measure persistence using markdowns three to five years apart, the persistent share is lower, but the gains are almost unchanged: 4.6 against 4.7 percent of value added when 10 percent of the persistent variance is removed. Appendix~\ref{app:misallocation} gives the details and further checks.}
Our counterfactual shrinks the persistent components of log markdowns toward the sector-year mean so that across-firm markdown variance falls by a fraction $s$.\footnote{We evaluate $s$ at 10, 20 and 40 percent instead of complete equalization, which would move most of the workforce and lean heavily on the extreme tails of the wedge distribution.}
Holding sector-year total effective labor, firm capital, productivity and pay rates $w_{jt}$ fixed, we reallocate effective labor across firms until marginal products line up with the counterfactual wedges.

\begin{figure}[t]
\caption{Value added after reducing persistent dispersion}
\centering
\includegraphics[width=\textwidth]{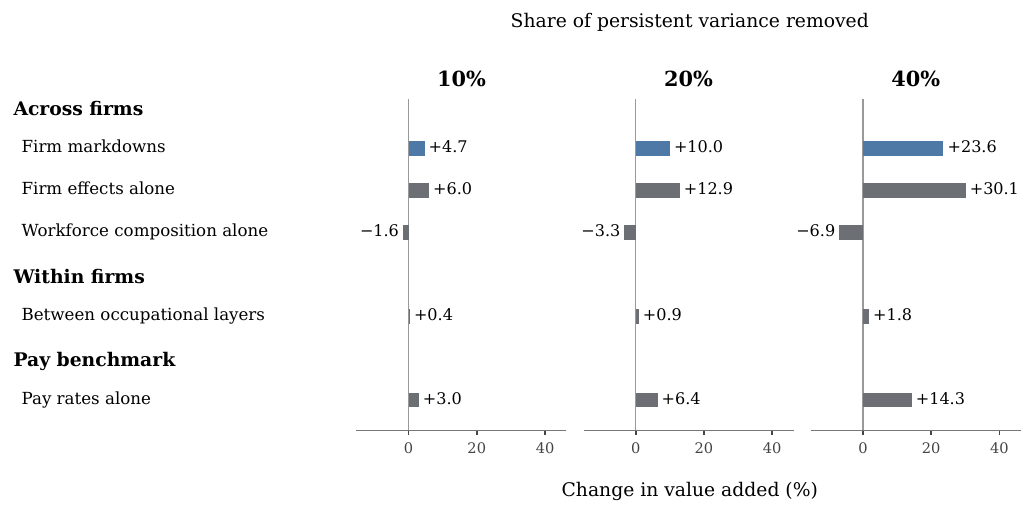}
\note[Notes]{Each row shows the percentage change in value added when the persistent variance of the named component is reduced by the share at the top of the column. The calculations use expected claims. The firm markdown exercise holds pay rates fixed. The pay benchmark varies pay rates while holding markdowns fixed (Appendix Table~\ref{tab:misallocation}, panel A). Firm effects and workforce composition are varied separately (Appendix Table~\ref{tab:misallocation_attribution}). The between-layer exercise compresses the persistent gaps between the markdowns of a firm's occupational layers (Appendix Table~\ref{tab:misallocation}, panel C). Reallocation among workers of the same layer yields no gain by construction as workers are perfect substitutes within a layer.}
\label{fig:misallocation_components}
\end{figure}

\paragraph{Across firms} As shown in Figure~\ref{fig:misallocation_components}, compressing 10 percent of persistent markdown variance raises aggregate value added by 4.7 percent while reallocating 3.5 percent of effective labor across firms. At larger reductions ($s=20$ and $40$ percent), the output gains grow more than proportionally with the variance removed.

A standard misallocation calculation treats cross-firm differences in pay rates as distortions too. n

To see what that assumption adds, suppose that our worker types captured all skill and that pay carried no compensation for effort or amenities, so that every persistent difference in pay rates was a wedge.
Compressing 10 percent of that dispersion, with markdowns fixed, would raise value added by 3.0 percent, and compressing 10 percent of the dispersion in overall marginal products would raise it by 7.5 percent, roughly the sum of the two (Appendix Table~\ref{tab:misallocation}, panel A).
Within this exercise, the output cost of persistent dispersion therefore lies between 4.7 percent, if no pay-rate difference is a distortion, and 7.5 percent, if all of them are.
Markdowns would account for all of that cost in the first case and for about \nicefrac{3}{5} in the second.
The exact split in this range depends on how much of pay-rate dispersion buys unobserved skill, effort or amenities, which our data cannot separate.\footnote{The size of the gain reflects the high estimated labor elasticities and the upper tail of wedges: at a labor elasticity of two thirds the approximate gain is about half as large, and 1 percent of firm-years account for about nine tenths of the net gain (Appendix~\ref{app:misallocation}).}

\phantomsection\label{sec:misallocation_within}\paragraph{Within firms} Markdown differences inside the firm cost far less. Among workers of the same occupational layer they cost nothing by construction: these workers are perfect substitutes in our technology, so an efficiency unit has the same marginal product whoever supplies it, and their markdowns differ only through pay per efficiency unit. Across layers, a firm that marks down one layer more steeply than the others employs too little of it, so narrowing the gap raises output. Yet compressing 10 percent of the persistent variance of the gaps between each layer's markdown and the firm's adds only 0.4 percent to value added (Figure~\ref{fig:misallocation_components} and Appendix Table~\ref{tab:misallocation}, panel C). The persistent layer gaps are small. For technicians and clerks, the largest layer, their persistent variance is 0.01 to 0.02, against 0.12 to 0.17 for firm markdowns across firms in the same sectors.\footnote{The gaps are larger for managers and professionals, 0.07 to 0.15, but that layer holds 8 percent of effective labor (Appendix Table~\ref{tab:misallocation_incidence}). Close substitution across layers ($\sigma^{\mathrm{in}}=8.4$) makes a given gap costlier, because the gap moves the firm's layer mix further. Compressing layer markdowns across firms, with each layer's total effective labor held fixed, adds 4.6 percent, and 5.1 percent together with the within-firm compression.} Inside the firm, markdown differences are therefore almost entirely distributional rather than allocative.

These calculations hold output prices, capital and pay rates constant, even though expanding firms would have to bid up wages and face downward-sloping demand.
Since we also measure revenue value added rather than physical output, we view these numbers as partial-equilibrium output gains rather than welfare gains.

\FloatBarrier

\subsection{Firm effects and workforce composition}
\label{sec:misallocation_components}

The firm markdown combines the firm's effect $\psi_M$ from Section~\ref{sec:decomposition} with the composition of its workforce, the pay-weighted mean of its workers' markdown components.
Compressing 10 percent of the persistent variance of firm effects alone raises value added by 6.0 percent, more than the 4.7 percent baseline, whereas doing the same for composition alone lowers it by 1.6 percent (Figure~\ref{fig:misallocation_components} and Appendix Table~\ref{tab:misallocation_attribution}).
The signs differ because firms with high markdown effects employ workers whose own markdown components are low (Section~\ref{sec:markdowns_covariance}).
Composition offsets part of the firm effect, so compressing it alone moves labor away from high-markdown firms.

The allocative loss, therefore, originates in persistent differences in how steeply employers mark down the same workers.
Estimation error in the two-way decomposition moves firm effects and composition in opposite directions, and so does skill missing from our worker types. Neither changes the firm markdown, so the 4.7 percent gain stays the same. They change only the 6.0 percent gain from firm effects alone.\footnote{About half of the negative covariance between firm effects and composition is shared estimation error \citep{andrews2008high}; see Appendix~\ref{app:misallocation}. Crediting workers with the skill predicted by their earlier pay moves the firm-effects gain from 5.1 to 5.0 percent on the scored subsample and leaves the composition loss at $-1.2$ percent (Appendix Table~\ref{tab:skill_loading}).}

\subsection{Do job changes reduce the cost?}
\label{sec:misallocation_incidence}

Job changes could erode these wedges on their own: if higher pay signaled a higher marginal product, workers climbing the wage ladder would carry labor to where it is most valuable.
Equation~\eqref{eq:misalloc_mrp} shows why they may not.
Since $\mathrm{MRP}_{jt}=\mu_{jt}w_{jt}$, a worker can move to a better-paying firm whose markdown is low enough that the worker's marginal product falls.
We therefore value each job-to-job move within a sector and occupational layer by the gap in marginal product between the new and the old employer, measured in the year before the move, times the efficiency units the mover brings, and compare it with the mover's pay growth relative to stayers in the same sector, layer and year.\footnote{\citet{albagli2025transitions} document large offsetting productivity flows in Chile, and \citet{bertheau2025ladders} show in Denmark that wage and productivity firm rankings give different pictures of reallocation.}

\begin{table}[t]
\caption{Pay growth and the productive value of employer changes}
\label{tab:mover_pay_groups}
\centering
\begin{tabular*}{\textwidth}{@{\extracolsep{\fill}}lrrrrr@{}}
\toprule
\multicolumn{6}{l}{\textit{A. Moves and their value at pre-move marginal products}}\\
& \multicolumn{2}{c}{Number of moves} & \multicolumn{3}{c}{Output change (million euros)}\\
\cmidrule(lr){2-3}\cmidrule(l){4-6}
Pay growth vs.\ stayers & Higher MP & Lower MP & Higher MP & Lower MP & Net\\
\midrule
Faster & 86,296 & 59,578 & $970.2$ & $-498.9$ & $471.3$\\
Slower & 77,707 & 71,846 & $674.1$ & $-611.4$ & $62.7$\\
\midrule
All covered moves & 164,003 & 131,424 & $1{,}644.3$ & $-1{,}110.3$ & $534.0$\\
\midrule
\multicolumn{6}{l}{\textit{B. Mean change relative to stayers (log points)}}\\
& \multicolumn{2}{c}{Pay per FTE} & \multicolumn{2}{c}{Markdown} &\\
\cmidrule(lr){2-3}\cmidrule(lr){4-5}
Pay growth vs.\ stayers & Higher MP & Lower MP & Higher MP & Lower MP &\\
\midrule
Faster & $30.0$ & $27.5$ & $2.0$ & $-72.3$ &\\
Slower & $-30.0$ & $-33.5$ & $54.1$ & $-16.0$ &\\
\bottomrule
\end{tabular*}
\note[Notes]{Higher and lower MP refer to the destination's marginal product per efficiency unit in the worker's layer relative to the origin's, both measured in the origin year. Each move's output contribution is the difference in those marginal products times the worker's efficiency units at the old firm. Euro amounts sum these contributions over the 2005--2022 origin years at 2010 prices. Slower pay growth can include a real pay increase. Totals use unrounded amounts. Panel B gives mean changes from the last year at the old firm to the first year at the new firm, net of the mean change of stayers in the same sector, layer and year. The change in the markdown is the change in the log claim per FTE minus the change in log pay per FTE.}
\end{table}

Pay is a poor guide to marginal product (Table~\ref{tab:mover_pay_groups}).
Relative pay and marginal product move in opposite directions in 46.5 percent of moves, close to the 50.1 percent expected if the two were unrelated.

Job changes therefore reallocate little.
Moves to employers with a lower marginal product offset about two thirds of the gains from moves to employers with a higher one, and on net the observed moves add 0.09 percent to annual value added, or 0.05 percent once marginal products adjust to the flows.
Moves on which pay grows faster than for stayers account for 88 percent of that net gain; on the others, gains and losses nearly cancel.\footnote{The same holds when moves are valued with other years of firm accounts (\hyperref[app:mover_prices]{Appendix~\ref*{app:misallocation}}).}

Narrowing markdown dispersion across employers would therefore raise output as well as change earnings.
Our counterfactuals, however, vary markdowns directly, and measure the output at stake.
Section~\ref{sec:theories} examines possible structural theories generating the wedges, which determines what policies, if at all, would narrow the wedges, and at what cost.

\FloatBarrier
\section{What individual markdowns say about theories of labor market power}
\label{sec:theories}

The evidence so far leaves a clear set of empirical targets for models of labor market power: wide and persistent markdown differences across firms that drive almost all of the output stakes, slow arbitrage through job switches, and large distributional gaps among coworkers inside the same employer.
Because our markdowns come from an estimated production function and recorded pay without assuming a wage-setting model or a labor-supply elasticity, we can test directly which mechanisms generate these patterns.
We can also check whether non-distortionary channels such as costly amenities, hiring outlays or backloaded pay explain the measured wedges away.

\label{sec:theories_levels}
We organize the theories by the level at which they place the markdown: across firms (Section~\ref{sec:theories_firms}), across observable worker groups inside the firm (Section~\ref{sec:theories_types}), and across jobs and careers (Section~\ref{sec:theories_search}).
Table~\ref{tab:closing_four_blocks} already bounds how much dispersion each level can reach. Models assigning one markdown per firm and year speak primarily to cross-cohort differences (63.2 percent of log markdown variance) and common firm-year movements within jobs (7.9 percent), or 71 percent combined.\footnote{A firm-year markdown spills into the other two blocks only because coworkers hired in the same year stay for different sets of calendar years, so their job averages pool over different years of the firm.} Models with observable worker types generate both within-cohort and cross-firm dispersion, since firms employ different worker mixes. Dynamic search and contracting models reach all four blocks, including the 8.3 percent of idiosyncratic movement within a job.

One measurement property applies throughout. Because $M = C - P$, any regressor that moves mechanically with pay, such as a firm's share of market payroll, carries a built-in negative link to the markdown. Whenever pay enters a regressor, we report claim and pay slopes separately alongside pay-free checks. Taking the production estimates as given, we ask which facts each family of models can reproduce.\footnote{All standard errors take the production estimates as given.}

\subsection{Across firms}
\label{sec:theories_firms}

\paragraph{Concentration}
\label{sec:theories_concentration}
In oligopsony models, a firm employing a large share of its local labor market faces less elastic labor supply and sets a wider markdown \citep{berger2022labor,janez2025monopsony,bardoczy2026monopsony}. Two substitution elasticities govern how steeply the markdown climbs with market share: $\eta$ measures how easily workers switch between employers inside the same market, while $\theta$ measures how easily they switch to another market, typically with $\eta > \theta$.
A small employer with a negligible payroll share competes mainly against local rivals, faces an elasticity close to $\eta$, and marks pay down modestly.
A dominant employer captures much of its market, so workers who reject its wage must look outside the market; it therefore faces an elasticity closer to the smaller $\theta$ and sets a wider markdown. Conduct also shapes the profile.
Under quantity competition (Cournot, as in \citealp{berger2022labor}, hereafter BHM, and \citealp{janez2025monopsony}, hereafter JDP), the log markdown rises steeply at low shares and flattens at high shares.
Under wage competition (Bertrand, as in \citealp{bardoczy2026monopsony}, hereafter BBS), the curve starts flat at low shares and turns sharply upward only at large shares.\footnote{Size also widens markdowns in the granular search model of \citet{jarosch2024granular}: a large employer does not compete against itself, removing its own share of job offers from its workers' outside options in bargaining. Our numerical benchmarks below use the closed-form oligopsony formulas of BHM, JDP and BBS.}

We define a local labor market as a Portuguese NUTS2 region crossed with a three-digit industry and compute each firm's share of total market payroll across all QP workers.
Table~\ref{tab:closing_market_power} runs two direct tests on those shares.
Panel A regresses firm-year log claims, log pay and log markdowns on payroll share (worker-weighted, with sector-year effects), and runs the identical regression on the markdowns predicted by BHM's formula at our firms' observed shares.
Panel B evaluates four published parameter sets on our firms' shares, from BHM (U.S. markets), JDP (Portuguese data, separately for production workers and managers) and BBS (U.S. markets), reporting the predicted markdown increase from zero to a 10 percent share and the fraction of measured hiring-cohort variance (labeled firm--entry cohorts in Table~\ref{tab:closing_market_power}) each calibration explains.

\begin{table}[t]
\caption{Firm payroll shares and markdowns}
\centering
\begingroup
\setlength{\tabcolsep}{4pt}
\begin{tabular*}{\textwidth}{p{5.25cm}@{\extracolsep{\fill}}ccccc}
\toprule
\multicolumn{6}{l}{\textit{A. Differences associated with a 10 percentage point higher payroll share}}\\
 & \multicolumn{2}{c}{Markdown} & & & \\
\cmidrule(lr){2-3}
 & Observed & \makecell{BHM\\prediction} & Claim & Pay & \makecell{Pay gain as\\\% of claim gain}\\
\midrule
All firms & $2.9^{***}$ & 12.8 & $7.7^{***}$ & $4.7^{***}$ & 62\\
 & $(0.9)$ & & $(1.9)$ & $(1.1)$ & \\
Known minimum-wage status & $2.5^{**}$ & 13.3 & $6.0^{***}$ & $3.5^{**}$ & 59\\
 & $(1.0)$ & & $(2.3)$ & $(1.4)$ & \\
All eligible workers above minimum & $5.8^{***}$ & 12.9 & $13.8^{***}$ & $8.0^{***}$ & 58\\
 & $(0.8)$ & & $(1.2)$ & $(0.6)$ & \\
\addlinespace
\multicolumn{6}{l}{\textit{B. Markdown predictions under published parameters}}\\
 & \multicolumn{2}{c}{\makecell{Markdown change from 0 to\\10\% share (log points)}} & \multicolumn{3}{c}{\makecell{Predicted cohort variance\\(\% of measured variance)}}\\
\midrule
Berger, Herkenhoff and Mongey & \multicolumn{2}{c}{19.0} & \multicolumn{3}{c}{40.3}\\
J\'a\~nez and Delgado-Prieto, production & \multicolumn{2}{c}{2.5} & \multicolumn{3}{c}{1.4}\\
J\'a\~nez and Delgado-Prieto, managers & \multicolumn{2}{c}{3.9} & \multicolumn{3}{c}{3.0}\\
Bard\'oczy, Bornstein and Salgado & \multicolumn{2}{c}{2.6} & \multicolumn{3}{c}{11.1}\\
\bottomrule
\end{tabular*}
\endgroup
\note[Notes]{A firm's share is its share of payroll in its region (NUTS2) and three-digit industry. Panel A reports differences in log points for a 10 percentage point higher share. The final column divides the pay difference by the expected claim difference and expresses it as a percentage. Regressions use worker-weighted firm-year means and sector-year effects. The BHM column applies the same regression to the markdowns predicted by \citet{berger2022labor} for the same firms. The full sample covers 2005--2023. The minimum-wage samples cover 2010--2023. Panel B evaluates each published formula at payroll shares of zero and 10 percent. Its final column compares predicted and measured log markdown variance across firm--entry cohorts (Table~\ref{tab:closing_four_blocks}). Appendix Table~\ref{tab:closing_market_power_full} gives the formulas and parameters. Standard errors in parentheses are clustered by firm and take production estimates as given. $^{*}p<0.10$, $^{**}p<0.05$, $^{***}p<0.01$.
}
\label{tab:closing_market_power}
\end{table}

Panel A confirms the oligopsony sign, but with a much flatter gradient than BHM predicts.
Across all firms, a 10 percentage point higher payroll share is associated with 7.7 log points higher claims and 4.7 log points higher pay, leaving a markdown 2.9 log points higher.
Because pay rises with payroll share, the positive markdown slope cannot come from the mechanical bias of pay entering the share numerator, which pulls the slope down.
Replacing payroll shares with headcount or FTE shares, or instrumenting with lagged or employment shares, gives nearly the same slope of 2.7 to 2.8 log points per 10 share points (Appendix Table~\ref{tab:closing_share_bias}).
Larger-share firms pass 62 percent of their claim advantage into pay (final column of Table~\ref{tab:closing_market_power}), matching oligopsony qualitatively: dominant employers are more productive and pay more than smaller rivals, just not one for one with what their workers produce.\footnote{This 62 percent ratio compares raw firm-year means without holding worker composition fixed, so it combines firm pay policy with worker sorting. Holding worker composition fixed, pass-through falls to 0.24 (Section~\ref{sec:theories_rents}).} Running the exact same regression on BHM's predicted markdowns for the same firms yields 12.8 log points per 10 share points, more than four times the 2.9 we observe.

Portugal's statutory minimum wage, paid fourteen times a year, reached 760 euros in January 2023, about 61 percent of the 2019 median full-time wage. The share of full-time mainland workers paid at it rose from 13.6 percent in 2013 to 20 to 22 percent over 2017--2022. A binding floor limits how far low-wage employers can push pay below claims, which can flatten the slope.
Rows 2 and 3 of Panel A test this on 2010--2023 firms with verifiable nominal monthly base pay (``known minimum-wage status'', evaluated over full-time, full-pay mainland employees aged 18 to 60, the ``eligible'' workers).
On all such firms, the markdown slope is 2.5 log points per 10 share points.
Restricting to firms where every eligible worker earns strictly above the minimum wage raises it to 5.8 log points, against 13.3 and 12.9 for BHM.
Moving to the above-minimum sample, however, more than doubles both the claim slope (6.0 to 13.8 log points) and the pay slope (3.5 to 8.0), leaving pay gain as a share of claim gain unchanged at 58 to 59 percent.
A binding floor may hold markdowns down at low-wage firms, yet the steeper 5.8 slope also reflects a stronger productivity--size gradient among higher-paying employers, and stays less than half of BHM's prediction.

Panel B explains why the published calibrations diverge so sharply (Appendix Table~\ref{tab:closing_market_power_full} lists the formulas and parameters; Appendix Figure~\ref{fig:section6_across_firms} plots the curves).
BHM pairs very high within-market substitutability ($\eta = 10.85$) with very low across-market substitutability ($\theta = 0.42$).
Because those two elasticities lie far apart, raising a firm's share from zero to 10 percent adds 19.0 log points to its predicted markdown.\footnote{BHM's Panel A regression slope is lower, 12.8, because its Cournot curve is concave, so the average slope across observed shares is flatter than its jump near zero.}
JDP, estimated directly on Portuguese data, finds much closer elasticities ($\eta = 7.82, \theta = 2.40$ for production workers; $\eta = 2.32, \theta = 1.00$ for managers), implying a 0-to-10 percent rise of 2.5 to 3.9 log points.
BBS ($\eta = 2.50, \theta = 0.38$, under Bertrand wage competition in their flexible-wage benchmark) implies a 2.6 log-point rise over the same range.
All three match our 2.9 closely, yet applied to our firms they generate only 1.4 to 11.1 percent of observed markdown variance across hiring cohorts.
BBS reaches 11.1 percent against 3.0 percent for JDP managers despite a smaller 0-to-10 percent rise (2.6 against 3.9) because Bertrand competition with $\theta = 0.38$ bends sharply upward at large shares, whereas Cournot curves flatten.
Only BHM generates a large variance share (40.3 percent), and only by predicting a markdown--share gradient significantly steeper than the data.

Is the gap with BHM about the models or about our markets? Both matter.
Parameters explain part of the gap: BHM and BBS were calibrated to the United States, while JDP was estimated on Portugal and lands right on our observed slope (2.5 to 3.9 against 2.9).
Market definitions explain the rest: our markets (NUTS2 regions by three-digit industries) are coarser geographically than U.S. commuting zones by three-digit industries (BHM) or counties by three-digit industries (BBS), and both coarser geographically and unsplit by occupation relative to JDP's markets (Portuguese municipalities by two-digit industries and occupation).
Measuring shares over markets coarser than the true local labor market makes each firm's share smaller and noisier than its actual local share.
Noise in the share attenuates our estimated regression slope without attenuating BHM's predicted slope (which plugs our coarse shares straight into the formula), and pooling across wider regions shrinks the dispersion any concentration formula can generate.
On our markets, concentration has the sign oligopsony predicts, and its slope lies within the range implied by JDP's Portuguese estimates. Calibrations near that slope account for a small share of markdown variance across firms and hiring cohorts, 1.4 to 11.1 percent. Local concentration therefore explains a small part of the cross-firm wedges, and the rest must come from how pay responds to productivity across firms.

\paragraph{Constant elasticity and rent sharing}
\label{sec:theories_rents}
A second firm-level class of markdown variation ties pay directly to firm productivity.
Under a constant labor-supply elasticity common across firms in a market, optimal pay is a fixed fraction of the marginal revenue product (\citealp{cardoso2016firms}, constant-elasticity benchmark; \citealp{lamadon2022imperfect}, within a market).
Log-log pass-through from claims to pay equals one, and markdowns do not vary across firms.
In rent-sharing models, workers have an outside option or reference wage and share only the surplus above it \citep{card2016bargaining,cardoso2016firms,kline2019profits}.
Because the outside option holds pay up at less productive employers, pass-through falls below one and markdowns widen at higher-claim firms, the same pattern produced when more productive firms face less elastic supply (as in \citealp{cardoso2016firms} with a reference wage, or in oligopsony).

Section~\ref{sec:decomposition} already showed how far pass-through falls below one (Figure~\ref{fig:firm_wage_markdown_components}; Appendix Table~\ref{tab:closing_passthrough}).
Holding worker composition fixed via two-way firm components, a 10 log-point higher firm claim component raises the firm pay component by only 2.4 log points (slope 0.242), leaving 7.6 log points in the firm markdown component.
Pass-through in firm components is far lower than the 0.387 slope across raw firm-year means or the 62 percent ratio in Table~\ref{tab:closing_market_power}, because raw firm averages combine pay policy with worker sorting.\footnote{Leave-out estimation barely alters the variance of the firm claim component (Appendix Table~\ref{tab:kss_variance_components}), and crediting workers with the skill predicted by earlier pay leaves the slope essentially unchanged on the scored subsample, from 0.208 to 0.207 (Appendix Table~\ref{tab:skill_loading}).}
That 0.242 elasticity rejects a common labor-supply elasticity across firms and aligns with empirical rent-sharing studies.
\citet{cardoso2016firms} report matched worker-firm wage elasticities to value added per worker of 0.05 to 0.15, and \citet{kline2019profits} estimate roughly 30 cents of earnings per dollar of patent surplus in levels.
At our median pay-to-claim ratio of about 62 percent, a log elasticity of 0.242 corresponds to roughly 15 cents of pay per euro of claim.

Other firm correlates reinforce this picture (Appendix Table~\ref{tab:closing_firm_correlates}).
Within industry and sector-year, markdowns are 1.1 log points higher for 10 percent more capital per worker, rise slightly with employment (slope 0.018), and are unrelated to sales over materials under expected claims (slope $-0.004$).
Higher-markdown firms also grow faster in the following year, especially within the same firm over time (within-firm slope 0.092; across-firm slope 0.028).
The widest markdowns are thus at capital-intensive firms that keep expanding.

\paragraph{Amenities}
\label{sec:theories_amenities}
A third firm-level channel asks whether the cross-firm wedges behind Section~\ref{sec:misallocation}'s 4.7 percent output cost simply reflect non-wage amenities \citep{sorkin2018ranking,lamadon2022imperfect}.
Under a common labor-supply elasticity, amenities that are costless at the margin attract more workers at every wage.
Whether marginal product stays constant or falls as the firm expands, optimal cash pay remains the same fraction of the claim, so costless amenities raise firm size without changing the markdown \citep{cardoso2016firms,lamadon2022imperfect}.
The cash-pay markdown rises with amenities only when amenities carry a per-worker cost (such as subsidized childcare, health benefits or company cars), delivering part of compensation in kind.

Following \citet{sorkin2018ranking}, we measure revealed firm desirability from employer-to-employer moves (in standard deviations) and regress the firm markdown component on desirability controlling for the firm claim component and size, where size controls for expansion from costless amenities (Appendix Table~\ref{tab:amenity_firm_margin}).
Holding claims and size fixed, a one-standard-deviation more desirable firm has a pay component 3.7 log points higher and a markdown component 3.7 log points lower, equal and opposite by construction at a fixed claim. That negative sign reflects that desirability includes pay.
More informative is the variance contribution.
Within sectors, firm claims and size already explain 86.8 percent of firm markdown component variance, leaving 13.2 percent unexplained.
Revealed desirability accounts for 3.1 to 4.7 percent of that residual, or just 0.41 to 0.60 percent of total within-sector variance (0.56 percent using split-sample IV).
Differences in desirability across firms explain almost none of firm markdown dispersion beyond claims and size (Appendix Table~\ref{tab:amenity_firm_margin}).

\FloatBarrier
\subsection{Within firms}
\label{sec:theories_types}

Inside the same firm, year and occupational layer, markdown dispersion is largely distributional rather than allocative (Section~\ref{sec:misallocation_gains}), reflecting differences in pay relative to estimated quality.
We test two within-firm mechanisms: group-specific labor supply and compensating pay for contract insecurity.

\paragraph{Types}
Recent structural models predict wider markdowns for higher-skilled or higher-earning coworkers through a lower marginal utility of wealth \citep{berger_labor_2026}, skill-group differences in preference dispersion \citep{volpe2026preferences}, or match-specific comparative advantage aligned with absolute advantage \citep{bils2025robinson}.
A classic Robinsonian margin also runs by gender \citep{robinson1933economics}.
If women supply labor less elastically or capture a smaller share of firm surplus \citep{card2016bargaining}, they bear wider markdowns than male coworkers.
By contrast, \citet{volpe2026preferences} restricts firms from conditioning wages on gender within a skill cell, so gender markdown gaps arise strictly through sorting across firms.
In Section~\ref{sec:markdowns_levels}, sex, education and age explained 15 percent of within-cell variance, or about 5 percent of total variance (Appendix Table~\ref{tab:observables}), leaving most coworker dispersion unattributed to observables while still allowing large group means.

\begin{figure}[t]
\caption{Markdown gaps among coworkers}
\centering
\includegraphics[width=\textwidth]{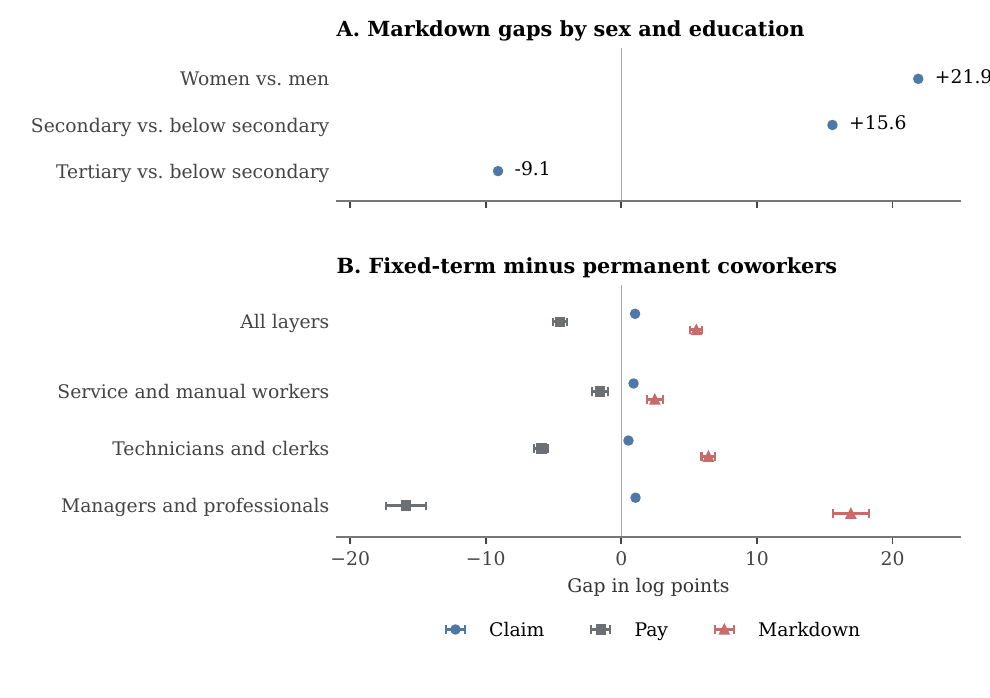}
\note[Notes]{Coworkers are workers in the same firm, year and occupational layer. Panel A plots log markdown gaps by sex and education from a regression with firm-year-layer effects and age controls (Appendix Table~\ref{tab:observables}, column 5); its 95 percent confidence intervals (clustered by worker) are narrower than the markers. Panel B compares fixed-term and permanent coworkers, controlling jointly for part-time status, sex, education, age and tenure, and separates expected claims, pay and markdowns using October labor (Appendix Table~\ref{tab:amenity_contracts}); the bottom legend applies to panel B, with 95 percent confidence intervals clustered by firm. All gaps are in log points, and all intervals take the production estimates as given.}
\label{fig:section6_within_firms}
\end{figure}

Among coworkers in the same firm, year and occupational layer (controlling for age), women bear markdowns 21.9 log points higher than men, while education gaps flip sign (Figure~\ref{fig:section6_within_firms}, panel A).
Relative to workers below secondary schooling, markdowns are 15.6 log points higher for secondary-educated coworkers and 9.1 log points lower for tertiary-educated coworkers.
Both pay and the quality schedule (Table~\ref{tab:pf_schedule}) drive these gaps.
The schedule assigns women 8 to 10 log points higher claims than comparable men (excluding zero in layers 1 and 2, including zero in layer 3), while women earn substantially less.
For education, the reversal from $+15.6$ to $-9.1$ stems partly from the lower tertiary loading among technicians and clerks discussed in Section~\ref{sec:measurement_estimates}, combined with higher tertiary pay. Against the models above, the results are mixed.
The within-firm gender gap aligns with the smaller surplus share \citet{card2016bargaining} estimate for Portuguese women and, unless explained by unmeasured skill or schedule error, goes beyond the gender-blind within-firm wage setting of \citet{volpe2026preferences}.
On education, the wider secondary markdown matches the positive skill gradient in \citet{berger_labor_2026}, \citet{volpe2026preferences} and the Brazilian estimates of \citet{bils2025robinson}, whereas the lower tertiary markdown runs the other way.
These gaps are empirical targets for type-specific models.

\paragraph{Contracts}
\label{sec:theories_contracts}
Contract type provides a cleaner test of compensating differentials than firm-level desirability, since a fixed-term contract offers less job security than an open-ended contract in the same firm, year and occupational layer.
A compensating differential for insecurity would raise pay for fixed-term workers and lower their markdowns.
The data show the reverse (Figure~\ref{fig:section6_within_firms}, panel B; Appendix Table~\ref{tab:amenity_contracts}).
Holding sex, education, age, tenure and part-time status fixed, fixed-term workers face markdowns 5.5 log points higher than permanent coworkers.
They earn 4.5 log points less while their expected claims are only 1.0 log point higher, matching the small fixed-term loading of 0.010 (standard error 0.012) in Table~\ref{tab:pf_schedule}.
The pay penalty widens sharply up the hierarchy, from 1.6 log points among service and manual workers to 5.9 among technicians and clerks and 15.9 among managers and professionals, while the claim gap stays at one log point or less in every layer.
Fixed-term status goes with lower pay at nearly the same marginal product, the opposite of a compensating differential for insecurity. This fits weaker outside options.

\FloatBarrier
\subsection{Job ladders, hiring costs and backloading}
\label{sec:theories_search}

Dynamic models speak both to dispersion among identical coworkers and to two remaining questions from Section~\ref{sec:misallocation}: why ongoing job-to-job mobility fails to close cross-firm wedges, and whether amortized hiring costs or backloaded pay explain away measured markdowns.

\paragraph{Job ladders and outside offers}
In the wage-posting ladder of \citet{burdett1998wage}, identical workers earn different wages across firms, more productive employers pay more and grow larger, quits fall with pay, and a worker's markdown stays fixed within a spell until the worker switches firms.
Allowing counter-offers \citep{postelvinay2002equilibrium} adds within-firm dispersion based on accumulated outside offers and allows markdowns to fall with tenure; in either model, job loss resets a worker's ladder position.

Three patterns support a job ladder while showing that on-the-job renegotiation moves pay slowly.
First, markdowns persist strongly within spells: 84 percent of variance lies between jobs, only 8.3 percent is idiosyncratic within-job movement (Table~\ref{tab:closing_four_blocks}), and ten-year job averages still retain three quarters of cross-job variance (0.315 to 0.239; Appendix Table~\ref{tab:closing_persistence}).
Within local markets (region by three-digit industry and year), moving from bottom to top pay lowers annual switching by 2.5 percentage points, and a firm twice as large pays about 3.3 percent more (slope 0.048 on log size; Appendix Table~\ref{tab:closing_search_frictions}, panel B).
Second, the displacement evidence of Appendix~\ref{sec:markdowns_jobloss} fits a ladder reset. Continuously re-employed leavers carry markdowns 9.3 log points above controls five years out because claims rise much faster than pay.
Workers hired straight after a closure start at essentially the same markdown as other new hires into the same firm and layer (gap 0.3 log points, against $-9.2$ at their old jobs; Appendix Table~\ref{tab:job_loss_horizons}, panel C), even after accounting for selection and pre-closure revenue declines.
Third, the employer switches of Section~\ref{sec:misallocation_incidence} show the same slow pass-through (Appendix Table~\ref{tab:misallocation_movers}).
Relative to same-sector, same-layer stayers, movers enter firms with a 4.8 log-point higher firm-layer claim per efficiency unit (panel A). Yet a 10 log-point claim gain brings only 1.0 log point more pay in year one and 1.2 log points after five years (panel B; 0.9 to 1.2 on the balanced five-year sample).
Low entry pass-through matches workers accepting compressed starting pay for the option value of future raises at more productive firms \citep{postelvinay2002equilibrium}.
The tiny five-year catch-up shows that counter-offers unwind that gap slowly, keeping mover pass-through around half the 2.4 log-point cross-firm slope of Section~\ref{sec:theories_firms} and helping explain why mobility in Section~\ref{sec:misallocation_incidence} leaves cross-firm wedges intact.

\paragraph{Hiring costs}
\citet{gottfries2026dynamic} show that in a dynamic monopsony model with linear hiring and training costs, the wedge between marginal product and employer cost repays amortized hiring outlays.
Here and below, we compare claims with employer cost ($1.2375$ times pay), the firm's actual outlay per worker.
Without discounting, the annual euro gap equals the firm's hiring cost times its separation rate.
A 5,000 euro hiring cost at 20 percent turnover, for instance, implies a 1,000 euro gap, giving a benchmark slope of one euro per euro if full hiring costs were observed.
When hiring costs vary across firms, \citet{gottfries2026dynamic} note that more productive firms with larger training outlays rank higher on the wage ladder.
Consistent with that extension, formal training spending per hire rises nearly one for one with the firm claim component (elasticity 1.17; Appendix Table~\ref{tab:closing_search_frictions}, panel C) and slightly with firm pay (0.020).
Firm accounts record only formal training spending. It includes the training of incumbents and leaves out recruiting and informal onboarding.
Regressing the euro claim-minus-cost gap on formal training cost times turnover gives 1.65 euros per euro (standard error 0.68; 95 percent interval 0.32 to 3.0).
The interval excludes zero and contains the benchmark slope of one.
Training spending also rises with the firm claim component, so the slope does not isolate hiring costs.

\paragraph{Backloading}
Under backloaded pay \citep{lazear1981agency}, workers earn less than their marginal product early in a job and more than their marginal product late in it, so the claim-to-cost ratio falls steadily with tenure and drops below one.
To exclude the duration discount of recent hires (Section~\ref{sec:data_pay}), we follow jobs observed for at least ten consecutive years from tenure two onward, dropping years 0--1 (Appendix Table~\ref{tab:closing_persistence}, panel A).
Over those spells, the median ratio declines modestly, from 1.52 in the first eligible year to 1.39 in the last.
Dropping years 0--1 omits the spell's start and the level of 1.39 depends on the labor elasticity, yet a roughly 9 percent decline over a decade leaves little room for steep economy-wide backloading. Managers and professionals are the exception (Appendix Table~\ref{tab:closing_persistence}, panel B; Appendix Figure~\ref{fig:section6_life_of_job}).
In the tenure cross-section, the median ratio stays flat between 1.36 and 1.43 from 2--5 to 20+ years in layers 1 and 2, whereas among managers it falls from 1.21 at 2--5 years to 0.91 after 20 years, the only layer where median employer cost exceeds the claim.
That fits backloading for senior managers. The quality schedule caps tenure effects at six or more years (Table~\ref{tab:pf_schedule}).

\paragraph{Taking stock} Each family accounts for facts at its own level, and none fits all of them.
Across firms, incomplete pass-through of claims into pay drives most dispersion, fitting rent sharing and productivity-varying supply elasticities rather than a common elasticity.
Concentration gets the slope right under Portuguese-estimated parameters but generates modest variance on our region-by-industry markets, and revealed desirability adds almost nothing beyond firm claims.
Within firms, observable types generate large mean gaps with mixed education signs. Fixed-term contracts move pay opposite to a compensating differential.
Over the life of a job, within-job stability, mobility gradients, the displacement reset and slow mover catch-up fit job ladders, whereas backloading appears mainly among senior managers and hiring costs stay inconclusive.

These results clarify how to read the allocative cost of Section~\ref{sec:misallocation}. The persistent cross-firm wedges behind the 4.7 percent output loss cannot easily be explained away by revealed amenities or economy-wide backloading, nor are they eroded rapidly by on-the-job counter-offers and employer switches.
At the same time, employer concentration alone accounts for only a limited share of those cross-firm differences on our measured markets, suggesting that policies aimed narrowly at local employer concentration would leave most of the output stake in place.
\section{Conclusion}
\label{sec:conclusion}

We have measured a markdown for every worker by comparing the worker's claim with pay. The pay-weighted mean of these markdowns is the firm markdown of the production approach, and the individual markdowns show what that mean hides. Markdowns differ widely among coworkers, with nearly two fifths of the variance of log markdowns within firm-years, and they persist within jobs. They vary more across firms than across workers, because firms with high claims pass about a quarter of their claim advantage into pay. Persistent markdown differences across firms therefore have an output cost. Removing a tenth of their variance raises value added by 4.7 percent in partial equilibrium, while differences within firms cost almost nothing. Workers' own job changes add little output on net, and most of that gain comes from moves that also raise the mover's pay relative to workers who stay. Testing these patterns against leading theories shows that no single mechanism explains all of them: incomplete pass-through drives most cross-firm dispersion, while employer concentration calibrated to Portuguese slopes, revealed amenities and backloading each explain a limited share.

Two extensions would sharpen these results. Skill that earlier employers paid for changes our firm results little, but better measures of skill would separate the productivity that our types miss from true differences in the share of the claim that workers receive, above all among coworkers. A general-equilibrium treatment of the reallocation, in which pay rates and prices respond, would show how much of the production-side gain remains.

For thinking about employer market power, the results draw a line at the boundary of the firm. Within the firm, the markdown is about how the value of labor is shared: it varies among coworkers mostly through pay, and moving labor among them would add little output. Across firms, it is also about how much is produced, because persistent differences in markdowns leave labor where its marginal product is lower. Measures that compress markdown differences between firms therefore have an output side that their effects on wages alone do not show.

\FloatBarrier
\clearpage
\bibliography{bibliography}

\clearpage
\appendix
\setcounter{topnumber}{3}
\setcounter{bottomnumber}{2}
\setcounter{totalnumber}{4}
\renewcommand{\topfraction}{0.9}
\renewcommand{\bottomfraction}{0.6}
\renewcommand{\textfraction}{0.07}
\renewcommand{\floatpagefraction}{0.6}

\section{Data and measurement}
\label{app:measurement}

This appendix covers the main sample (Appendix~\ref{app:data_summary}), the production-function estimation (Appendices~\ref{app:pf_estimation} to~\ref{app:pf_sample}) and the forecast of expected value added (Appendix~\ref{app:expected_va}).

\subsection{Main sample summary}
\label{app:data_summary}

Table~\ref{tab:data_summary} summarizes worker characteristics, pay, expected claims, markdowns and firm accounts in the main expected-claim sample (2005--2023), overall and by occupational layer.

\begin{table}[!htbp]
\caption{Workers, firms and pay in the main sample}
\centering
\begingroup
\setlength{\tabcolsep}{4pt}
\begin{tabular*}{\textwidth}[]{p{5.6cm}@{\extracolsep\fill}cccc}
\toprule
 & All workers & \makecell{Service and\\manual workers} & \makecell{Technicians\\and clerks} & \makecell{Managers and\\professionals}\\
\midrule
\multicolumn{5}{l}{\textit{A. Sample}}\\
Worker-years & 19,194,082 & 6,516,978 & 11,179,013 & 1,498,091\\
Workers & 3,168,339 & 1,752,546 & 2,018,953 & 310,505\\
Firm-years & 660,544 & 538,676 & 641,088 & 328,158\\
Firms & 83,444 & 74,191 & 81,818 & 51,111\\
Working owner-years & 534,887 & 0 & 0 & 534,887\\
\midrule
\multicolumn{5}{l}{\textit{B. Workers (percent unless noted)}}\\
Women & 40.7 & 49.0 & 36.7 & 34.4\\
Below secondary education & 49.6 & 57.6 & 49.9 & 12.0\\
Secondary education & 37.0 & 37.7 & 38.5 & 22.3\\
Tertiary education & 13.4 & 4.6 & 11.6 & 65.7\\
Age (mean, years) & 39.4 & 36.5 & 40.7 & 41.9\\
Tenure 0--1 years & 24.2 & 35.7 & 18.6 & 16.3\\
Tenure 2--5 years & 24.5 & 27.3 & 23.2 & 22.5\\
Tenure 6 or more years & 51.2 & 37.0 & 58.2 & 61.2\\
Fixed-term contract & 27.6 & 39.3 & 22.6 & 14.3\\
Part time & 11.1 & 17.1 & 8.4 & 5.6\\
FTE units (mean) & 0.94 & 0.91 & 0.96 & 0.96\\
\midrule
\multicolumn{5}{l}{\textit{C. Pay and claims (thousand 2010 euros per year)}}\\
Pay, mean & 14.5 & 10.2 & 15.0 & 29.4\\
Pay, median & 11.3 & 9.4 & 12.4 & 25.0\\
Employer cost, mean & 17.9 & 12.6 & 18.5 & 36.4\\
Claim, mean & 26.5 & 19.1 & 28.2 & 46.4\\
Claim, median & 19.7 & 15.5 & 21.5 & 32.4\\
Markdown, median & 1.62 & 1.64 & 1.64 & 1.34\\
\midrule
\multicolumn{5}{l}{\textit{D. Firm-years}}\\
 & Mean & 25th percentile & Median & 75th percentile\\
\cmidrule(lr){2-5}
Value added (thousand euros) & 1,002.6 & 138.0 & 259.8 & 584.8\\
Capital (thousand euros) & 1,341.6 & 57.8 & 177.9 & 554.0\\
Intermediate inputs (thousand euros) & 2,139.3 & 110.2 & 253.5 & 714.9\\
Workers in QP & 33 & 8 & 12 & 24\\
Value added per worker (thousand euros) & 26.0 & 13.3 & 19.3 & 29.0\\
Employer cost over value added & -- & 0.48 & 0.64 & 0.83\\
\bottomrule
\end{tabular*}
\endgroup
\note[Notes]{Main sample: worker-years with expected claims, 2005--2023. Panels A--C give each worker-year equal weight; panel D gives each firm-year of the sample equal weight. A firm-year counts in a layer's column if at least one of its sample workers belongs to that layer, so the layer columns of firm-years and firms do not add up to the first column. Working owners have no pay record, so they have no markdown and are not worker-years of the sample; they enter effective labor and the production function in layer 3 (Section~\ref{sec:data_sample}). Education, tenure and the contract and schedule shares are shares of worker-years; missing sex, contract type and hours are coded as male, permanent and full time. Pay is October earnings at an annual rate (Section~\ref{sec:data_pay}); employer cost is pay times 1.2375; the claim uses expected value added; the markdown is the claim divided by pay. Panel D: value added, capital (the start-of-year stock used in the production function) and intermediate inputs (intermediate consumption) come from SCIE, in 2010 euros. Workers in QP counts all QP records of the firm-year, owners included. The last row divides the employer cost of the firm's sample workers by its value added; it leaves out owners and the workers dropped from the sample.
}
\label{tab:data_summary}
\end{table}

\subsection{Production function estimation}
\label{app:pf_estimation}

\paragraph{Control function}
In the first stage, we predict log value added from the firm's capital, intermediate inputs and workforce in the same year, net of a firm effect. Intermediate inputs respond to productivity, so this prediction contains the firm's productivity: for any candidate value of the parameters, productivity is the prediction minus $\log F_{jt}$. We assume that productivity has a firm component, a component common to the sector and year, and a remainder that follows a first-order autoregression with persistence $\rho_s$. The innovation of this remainder is the news the firm receives in year $t$. Capital at the start of year $t$ was chosen before this news, and so was last year's workforce, both its size in each layer and its composition by type. The estimator therefore sets the innovation to be uncorrelated with these predetermined inputs. Current labor can respond to the news, so it enters the instruments only through its lags. Last year's composition predicts this year's, so it shifts this year's effective labor. Requiring that it not predict the innovation pins down the quality schedule. If the schedule gave secondary education too little weight, for example, the innovation would be higher on average where last year's workforce had more workers with secondary education; the moment conditions rule this out.

\paragraph{Moments and estimator}

We remove the firm component by comparing the same firm across pairs of years. We correct the moments for two features of the panel: the first-stage prediction is itself estimated, and removing a firm effect from short panels biases the estimated persistence.
We then estimate the parameters by iterated GMM, updating the weighting matrix at each step until the estimates and the test statistic stop changing.

\paragraph{Overidentifying restrictions} The headline Hansen statistic is $J=1{,}299.2$ on 1,179 degrees of freedom ($p=8.0\times 10^{-3}$); the fit with layers as perfect substitutes gives $J=1{,}420.3$ on 1,180 degrees of freedom ($p=1.6\times 10^{-6}$). Both fits reject the overidentifying restrictions. If the restrictions held, the statistic would on average equal its degrees of freedom; it exceeds them by 10 percent in the headline fit and by 20 percent with perfect substitutes.

\subsection{Reading the estimates}
\label{app:pf_reading}

Table~\ref{tab:pf_technology_full} reports the production technology from which every worker's claim is built, with one column per sector and standard errors in parentheses. The first rows of each panel report the parameters of the production function: returns to scale $\beta_s$; the weight of capital $a_{sK}$; the weights of the three occupational layers in effective labor, which sum to one; the curvature $\nu_s$ between capital and effective labor, with zero corresponding to Cobb--Douglas; and the persistence $\rho_s$ of productivity. The layer weights compare occupational layers per efficiency unit. In manufacturing, for example, when a firm has equal effective labor in the two layers, an efficiency unit of managerial labor adds 1.24 times as much to effective labor as an efficiency unit of service or manual labor ($0.362/0.293$). Because the layers are imperfect substitutes, this ratio falls as managers become more numerous relative to service and manual workers.

The rows below translate these parameters into the output elasticities of Table~\ref{tab:pf_technology}, averaged across firm-years. Capital and labor elasticities add up to returns to scale. The labor elasticity is divided among occupational layers according to each layer's term in effective labor, so technicians and clerks, the largest group, receive the largest share even in sectors where their weight is not the largest. Panel A also reports the curvature across occupational layers, common to the four sectors. The estimate of 0.880 implies the elasticity of substitution of 8.4 that Section~\ref{sec:measurement_estimates} reports. Panel B fixes the curvature at one, so that the layers are perfect substitutes (Appendix~\ref{app:nu_one}).

\begin{table}[!htbp]
\caption{Full production technology estimates and output elasticities}
\centering
\begingroup
\renewcommand{\arraystretch}{1}
\setlength{\tabcolsep}{5.5pt}
\begin{tabular*}{\textwidth}{@{\extracolsep{\fill}}p{4.5cm}cccc@{}}
\toprule
 & Manufacturing & Construction & Wholesale/Retail & Logistics \\
\midrule
\multicolumn{5}{l}{\textit{A. Headline (free common $\nu^{\mathrm{in}}$)}} \\
Returns to scale $\beta_s$ & 0.828 (0.015) & 0.851 (0.020) & 0.842 (0.017) & 0.764 (0.027) \\
Capital weight $a_{sK}$ & 0.021 (0.007) & 0.043 (0.020) & 0.031 (0.012) & 0.035 (0.022) \\
Service/manual weight & 0.293 (0.009) & 0.268 (0.013) & 0.289 (0.008) & 0.330 (0.019) \\
Technicians/clerks weight & 0.345 (0.009) & 0.388 (0.014) & 0.372 (0.007) & 0.414 (0.020) \\
Managers/professionals weight & 0.362 (0.014) & 0.344 (0.022) & 0.338 (0.011) & 0.256 (0.027) \\
Outer curvature $\nu_s$ & 0.083 (0.031) & 0.016 (0.057) & $-$0.028 (0.040) & 0.020 (0.059) \\
\bottomrule
\end{tabular*}
\endgroup
\note[Notes]{Corrected iterated GMM estimates for 2004--2023, firms with more than five employees. Panel A estimates a common inner curvature, with $\sigma^{\mathrm{in}}=1/(1-\nu^{\mathrm{in}})$; panel B fixes it at one. The occupational layers are service/manual workers, technicians/clerks, and managers/professionals. Parentheses contain delta-method standard errors. Elasticities are means across firm-years; their standard errors, where shown, come from the same sandwich covariance. The capital cost share is the median of user cost times capital divided by value added in SCIE; it is a descriptive benchmark.}
\label{tab:pf_technology_full}
\end{table}

Table~\ref{tab:pf_schedule_full} reports the schedule that converts a worker's characteristics into efficiency units, $\log q_k=c_k+X_k'\alpha$. Each coefficient is the difference in log efficiency units between two workers in the same occupational layer who differ only in that characteristic. Coworkers in the same firm, year and occupational layer share one claim per efficiency unit, so apart from hours this schedule is the only source of differences in their claims. The coefficients are identified from how value added moves with the composition of the workforce, not from pay, so they value characteristics by their estimated contribution to production (Section~\ref{sec:measurement_pf}). Panel A lets the coefficients differ across occupational layers, whereas panel B restricts four of them to be common. The first three columns use the headline technology and the last three the technology with layers as perfect substitutes, panel B of Table~\ref{tab:pf_technology_full}; most coefficients change little between the two.

Secondary and tertiary education raise efficiency units in every layer, and cognitive tasks raise them outside the managerial layer. The female coefficient is positive in every layer (0.083 to 0.104 in the headline specification), and significant at the 5 percent level for service and manual workers and for technicians and clerks; with perfect substitutes it is smaller (0.055 to 0.069) and significant in no layer. Fixed-term contracts carry no detectable productivity difference (0.010), whereas part-time work raises efficiency units per FTE unit by 0.144, about 15 percent.
\begin{table}[!htbp]
\caption{Worker efficiency estimates under both technology specifications}
\centering
\begingroup
\renewcommand{\arraystretch}{1}
\setlength{\tabcolsep}{5.5pt}
\begingroup
\setlength{\tabcolsep}{2pt}
\begin{tabular*}{\textwidth}{@{\extracolsep{\fill}}p{4.1cm}cccccc@{}}
\toprule
 & \multicolumn{3}{c}{Headline (free $\nu^{\mathrm{in}}$)} & \multicolumn{3}{c}{Perfect substitutes ($\nu^{\mathrm{in}}=1$)} \\
\cmidrule(lr){2-4}\cmidrule(lr){5-7}
Occupational layer & \shortstack{Service/\\manual} & \shortstack{Technicians/\\clerks} & \shortstack{Managers/\\professionals} & \shortstack{Service/\\manual} & \shortstack{Technicians/\\clerks} & \shortstack{Managers/\\professionals} \\
\midrule
\multicolumn{7}{l}{\textit{A. Coefficients by occupational layer}} \\
Cognitive tasks & 0.049 & 0.061 & 0.067 & 0.044 & 0.058 & 0.024 \\
 & (0.013) & (0.015) & (0.042) & (0.013) & (0.015) & (0.039) \\
Routine cognitive tasks & 0.027 & 0.032 & 0.043 & 0.024 & 0.033 & $-$0.021 \\
 & (0.010) & (0.010) & (0.038) & (0.010) & (0.010) & (0.036) \\
Manual tasks & $-$0.004 & 0.009 & 0.019 & $-$0.005 & $-$0.003 & 0.011 \\
\bottomrule
\end{tabular*}
\endgroup
\endgroup
\note[Notes]{Coefficients in log worker quality, common across sectors; local sandwich standard errors in parentheses. The occupational layers are service/manual workers, technicians/clerks, and managers/professionals. Task scores are standardized within occupational layer. The cognitive score combines analytical, managing and technical tasks for service/manual workers, analytical and technical tasks for technicians/clerks, and analytical tasks for managers/professionals. Reference categories: education below secondary, tenure 2--5 years, male, open-ended full-time contract, and age 40. Age is $(\mathrm{age}-40)/10$ and its square. Missing contract type is coded as open-ended. The tenure 0--1 coefficients also absorb the part-year presence of recent hires (Section~\ref{sec:data_pay}).}
\label{tab:pf_schedule_full}
\end{table}

\subsection{Production function estimation sample}
\label{app:pf_sample}

Of the 757,894 firm-years in the production panel, 624,898 have the previous year's observation required to estimate the productivity process (Table~\ref{tab:pf_sample}). The table reports 97,008 firms. Variation in the full-time-equivalent labor that firms employ across 905,877 sector-specific worker types identifies the quality schedule.

\begin{table}[!htbp]
\caption{Production function estimation sample}
\centering
\begingroup
\renewcommand{\arraystretch}{1}
\setlength{\tabcolsep}{5.5pt}
\begin{tabular*}{\textwidth}{@{\extracolsep{\fill}}p{3.4cm}cccc@{}}
\toprule
Sector & Firm-years & \makecell{Firm-years with\\required lag} & Firms & Worker types \\
\midrule
Manufacturing & 247{,}619 & 213{,}085 & 25{,}920 & 319{,}210 \\
Construction & 125{,}976 & 98{,}041 & 20{,}680 & 153{,}277 \\
Wholesale/Retail & 345{,}185 & 281{,}588 & 45{,}181 & 315{,}842 \\
Logistics & 39{,}114 & 32{,}184 & 5{,}227 & 117{,}548 \\
\midrule
All & 757{,}894 & 624{,}898 & 97{,}008 & 905{,}877 \\
\bottomrule
\end{tabular*}
\endgroup
\note[Notes]{SCIE and Quadros de Pessoal, 2004--2023, firms with more than five employees. Firm-years enter the production-function panel; an estimating equation also requires the firm's previous year. Worker types are distinct combinations of worker-quality characteristics within sector. The total of worker types sums the sector-specific counts.}
\label{tab:pf_sample}
\end{table}

We build the capital stock by perpetual inventory: we start from the first book value of the firm's tangible fixed assets, add investment and subtract depreciation at sector rates. We use the stock at the start of the year, $K_{jt}$.

Realized claims, built on the firm's measured value added, exist for every worker in the production panel: 20,827,777 employee-years from 2004 to 2023, plus 607,686 owner-years that have claims but no pay. Expected claims require an earlier year of the firm, so a firm's first year in the panel drops out of the expected-claim sample, which removes 1,633,695 worker-years.

\subsection{Expected value added}
\label{app:expected_va}

\paragraph{Setup} Measured value added satisfies~\eqref{eq:va_measured}, $\log V_{jt}=\log Y_{jt}+\varepsilon_{jt}$, where $Y_{jt}$ is the value added the firm expects and $\varepsilon_{jt}$ collects measurement error and the shocks that occur after the firm has chosen its inputs and pay. Let $\mathcal I_{jt}$ be the firm's information when it makes these choices, which includes its inputs and its productivity $\omega_{jt}$ but not $\varepsilon_{jt}$. We assume
\begin{equation}
\E{\exp(\varepsilon_{jt})\mid\mathcal I_{jt}}=1,
\label{eq:app_va_assumption}
\end{equation}
so that $Y_{jt}=\E{V_{jt}\mid\mathcal I_{jt}}$ is the value added the firm expects when it hires and sets pay. We state the assumption in levels because claims are in euros and proportional to value added (Proposition~\ref{prop:claims}). A forecast built in levels then gives expected value added in euros directly, with no retransformation factor to estimate.

\paragraph{The forecast} The forecast combines a prediction from the firm's inputs in year $t$, taken from the first stage of the production-function estimation (Section~\ref{sec:measurement_pf}), with the firm's own level. Separately by sector, the first stage relates log value added linearly to log capital, log intermediate consumption, log FTE units, the shares of the occupational layers in FTE units, indicators for the presence of each layer, the average characteristics of each layer's workers, and year effects. It is estimated by comparing the years of the same firm with one another, so it identifies how value added moves with inputs within a firm, but not the firm's permanent level. Two firms with the same inputs can differ permanently in value added, through productivity or prices that their inputs do not reveal, and the only source for this level is the firm's own value added in other years.
We assume that the first-stage prediction $\hat\phi_{jt}$ recovers $\log F_{jt}+\omega_{jt}$ up to a firm constant $\kappa_j$, so that the residual $\hat e_{jt}\equiv\log V_{jt}-\hat\phi_{jt}$ equals $\kappa_j+\varepsilon_{jt}$. The forecast, which restates~\eqref{eq:va_forecast}, is
\begin{equation}
\hat Y_{jt}=\exp(\hat\phi_{jt})\,\frac{1}{n_{jt}}\sum_{\tau\in\mathcal T_{jt}}\exp(\hat e_{j\tau}),
\label{eq:app_va_forecast}
\end{equation}
where $\mathcal T_{jt}$ is the set of the firm's earlier years in the production panel, within its sector, and $n_{jt}$ their number. Substituting for $\hat\phi_{jt}$ and $\hat e_{j\tau}$, the firm constant cancels:
\begin{equation}
\hat Y_{jt}=e^{\log F_{jt}+\omega_{jt}-\kappa_j}\,e^{\kappa_j}\,\frac{1}{n_{jt}}\sum_{\tau\in\mathcal T_{jt}}e^{\varepsilon_{j\tau}}
=Y_{jt}\,\frac{1}{n_{jt}}\sum_{\tau\in\mathcal T_{jt}}e^{\varepsilon_{j\tau}}.
\label{eq:app_va_cancel}
\end{equation}
For the same reason, adding any firm constant to $\hat\phi$ leaves $\hat Y_{jt}$ unchanged.

Abstracting from estimation error in the first-stage coefficients, \eqref{eq:app_va_cancel} implies that the forecast is unbiased in levels: each $\exp(\varepsilon_{j\tau})$ has mean one by~\eqref{eq:app_va_assumption} and iterated expectations, so $\E{\hat Y_{jt}/Y_{jt}}=1$. Its error is a factor common to the firm-year, which scales the claims of all the firm's workers in that year in the same proportion. In logs, however, the forecast is biased downward when the firm has few earlier years. Let $u_{jt}=n_{jt}^{-1}\sum_{\tau\in\mathcal T_{jt}}\exp(\varepsilon_{j\tau})-1$, which has mean zero and, with shocks independent over time, a variance of about $\sigma_\varepsilon^2/n_{jt}$, where $\sigma_\varepsilon^2$ is the variance of $\varepsilon_{jt}$. A second-order expansion of the logarithm gives
\begin{equation}
\E{\log\hat Y_{jt}-\log Y_{jt}}=\E{\log(1+u_{jt})}\approx-\tfrac12\E{u_{jt}^2}\approx-\frac{\sigma_\varepsilon^2}{2n_{jt}}.
\label{eq:app_va_logbias}
\end{equation}
Our estimate of $\sigma_\varepsilon^2$, the within-firm variance of the first-stage residuals, lies between 0.11 and 0.15 across the four sectors. The log bias is therefore 0.05 to 0.08 with one earlier year, and about 0.01 or less with six or more. The data follow this pattern: from firm-years with one earlier year to those with six or more, the standard deviation of $\log(V_{jt}/\hat Y_{jt})$ falls from 0.50 to 0.39 as the level is estimated more precisely, and its mean falls from 0.015 to $-0.026$ as the log bias of the level shrinks.

A firm's first year in the panel has no earlier year and no forecast. Dropping it removes all of 2004, the first panel year, and the first year of each entrant: 97,008 of the 757,894 firm-years. In worker-years, the sample falls by 7.8 percent, from 20,827,777 with realized claims (2004--2023) to 19,194,082 with expected claims (2005--2023). Gaps in a firm's panel do not reset its history: $\mathcal T_{jt}$ contains all its earlier years in the sector, consecutive or not, since under~\eqref{eq:app_va_assumption} the firm constant $\kappa_j$ shows up equally in the residuals before and after a gap.

\paragraph{The information the forecast uses} The firm's level uses strictly earlier years, so $V_{jt}$ never enters its own level. It does enter each sector's pooled first stage. That first stage has 72 coefficients, 19 of them year effects, and is fitted on 39,114 to 345,185 firm-years. The ratio of coefficients to observations, a guide to the weight of one observation in its own prediction, is 0.02 to 0.2 percent. Because $\hat\phi_{jt}$ includes the year effects, expected value added includes the sector's common shock in year $t$. The forecast treats that shock as known to the firm, and $\varepsilon_{jt}$ is the firm's shock relative to its sector and year.

\paragraph{Expected and realized claims} Replacing $\hat Y_{jt}$ by $V_{jt}$ in~\eqref{eq:claim_formula} gives realized claims, equal to expected claims times $V_{jt}/\hat Y_{jt}$. Pay is the same under both, so the realized log markdown equals the expected one plus $\log(V_{jt}/\hat Y_{jt})$, which is constant within the firm-year. On the 19,194,082 worker-years with both measures, the median markdown is 1.62 using expected claims and 1.61 using realized claims (Table~\ref{tab:claim_va_robustness}, panel A). Realized value added raises total log markdown variance from 0.322 to 0.380. Within-firm-year variance stays at 0.125, and the between-firm-year share consequently rises from 61.0 to 67.0 percent. The last column shows the additional effect of including all worker-years with realized claims.

Panels B and C compare expected claims on their sample with realized claims on the full realized-claim sample. The scale share measures the contribution to markdown variance of the claim per efficiency unit common to a firm, year and occupational layer. Firm components account for the largest variance share under both valuations.

\begin{table}[!htbp]
\caption{How valuing claims at expected or realized value added changes markdowns}
\centering
\begingroup
\setlength{\tabcolsep}{5.5pt}
\begin{tabular*}{\textwidth}{@{\extracolsep{\fill}}lccc@{}}
\toprule
 & \multicolumn{2}{c}{Common worker-years} & Full sample\\
\cmidrule(lr){2-3}\cmidrule(l){4-4}
 & Expected claims & Realized claims & Realized claims\\
\midrule
\multicolumn{4}{l}{\textit{A. Markdown distribution}}\\
Worker-years & 19,194,082 & 19,194,082 & 20,827,777\\
Median markdown $\mu$ & 1.62 & 1.61 & 1.61\\
$\operatorname{Var}(\ln\mu)$ & 0.322 & 0.380 & 0.389\\
Between-firm-year share & 0.610 & 0.670 & 0.680\\
Within-firm-year variance & 0.125 & 0.125 & 0.125\\
\midrule
\multicolumn{4}{l}{\textit{B. Claim scale}}\\
Scale share $S$ & 0.671 & --- & 0.734\\
\midrule
\multicolumn{4}{l}{\textit{C. Worker and firm components of log markdown variance}}\\
AKM of $\ln\mu$: $\operatorname{Var}(\psi)$ share & 0.693 & --- & 0.572\\
AKM of $\ln\mu$: $\operatorname{Var}(\theta)$ share & 0.374 & --- & 0.332\\
AKM of $\ln\mu$: $2\operatorname{Cov}(\theta,\psi)$ share & $-0.280$ & --- & $-0.244$\\
\bottomrule
\end{tabular*}
\endgroup
\note[Notes]{Panel A compares valuations on identical worker-years in the first two columns. The third includes all worker-years with realized claims. Panels B and C use the estimation sample for each statistic under each valuation. Dashes indicate that a separate estimate for realized claims on the common sample is unavailable. The residual accounts for the remaining variance share in panel C.}
\label{tab:claim_va_robustness}
\end{table}
\FloatBarrier
\section{Individual markdowns: additional results}
\label{app:markdowns}

This appendix collects the exhibits behind Section~\ref{sec:markdowns}. The realized-claim versions of Tables~\ref{tab:distribution}, \ref{tab:resolution_full}, \ref{tab:observables} and~\ref{tab:inequality_accounting} and of Figures~\ref{fig:individual_markdown_distribution} and~\ref{fig:firm_wage_markdown_components} are in Appendix~\ref{app:realized}.

\subsection{Variation across groups and worker characteristics}

\begin{figure}[!htbp]
\caption{The distribution of individual markdowns}
\centering
\includegraphics[width=\textwidth,height=.65\textheight,keepaspectratio]{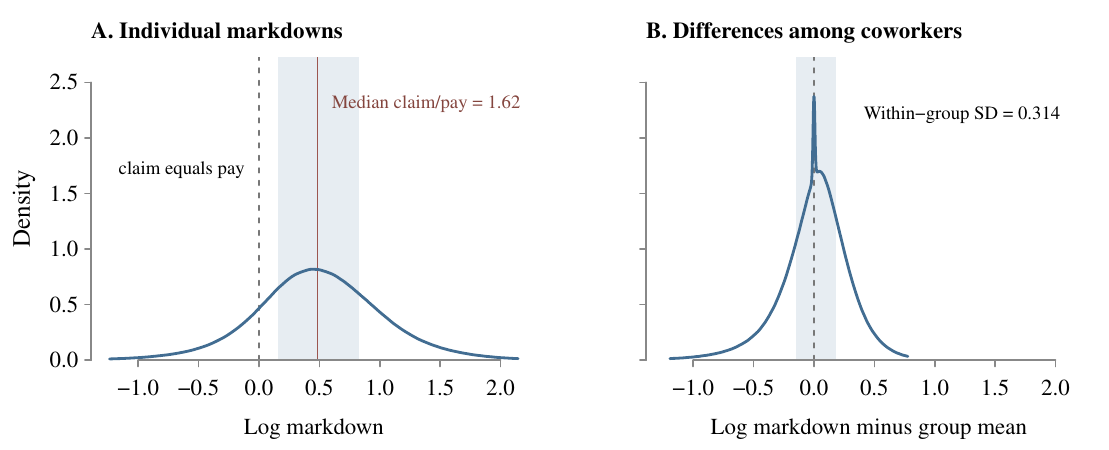}
\note[Notes]{Each observation is a worker-year with an expected claim. Panel A shows the log of the claim-to-pay ratio. Panel B subtracts the mean log markdown among workers in the same firm, year and occupational layer. Zero in panel B denotes the group mean. The spike at zero comes from the 1.4 percent of worker-years with no coworker in the same firm, year and occupational layer. Shading marks the middle 50 percent of each distribution. Each density uses the full sample and is displayed from its 0.5th to its 99.5th percentile.}
\label{fig:individual_markdown_distribution}
\end{figure}

The median worker-year has a claim equal to 1.62 times pay (Figure~\ref{fig:individual_markdown_distribution}, panel A). Markdowns vary less among coworkers in the same firm, year and occupational layer. Subtracting the group mean reduces the standard deviation of log markdowns from 0.567 to 0.314 (panel B).

Firm-year means account for 78.2 percent of the variance in claims, 43.1 percent in pay, and 61.0 percent in markdowns (Table~\ref{tab:resolution_full}). The remaining markdown dispersion is substantial. The root mean squared deviation of a worker's log markdown is 0.354 from the firm-year mean and 0.314 from the mean for coworkers in the same firm, year and occupational layer (last column of Table~\ref{tab:resolution_full}).

\begin{table}[!htbp]
\caption{Variation between and within groups}
\centering
\begingroup
\setlength{\tabcolsep}{5.5pt}
\begin{tabular*}{\textwidth}{@{\extracolsep{\fill}}lrlccc@{}}
\toprule
 & & & \multicolumn{2}{c}{Share of variance (\%)} & \\
\cmidrule(lr){4-5}
Grouping & Groups & Outcome & Between & Within & Within RMS (logs) \\
\midrule
Economy-wide & 1 & Markdown & 0.0 & 100.0 & 0.5672\\
 &  & Claim & 0.0 & 100.0 & 0.7137\\
 &  & Pay & 0.0 & 100.0 & 0.5608\\
\addlinespace
Sector and year & 76 & Markdown & 2.4 & 97.6 & 0.5604\\
 &  & Claim & 2.0 & 98.0 & 0.7064\\
 &  & Pay & 5.1 & 94.9 & 0.5463\\
\addlinespace
Occupational layer & 3 & Markdown & 0.9 & 99.1 & 0.5645\\
 &  & Claim & 9.4 & 90.6 & 0.6793\\
 &  & Pay & 21.2 & 78.8 & 0.4977\\
\addlinespace
Sector, year and layer & 228 & Markdown & 4.0 & 96.0 & 0.5556\\
 &  & Claim & 12.0 & 88.0 & 0.6697\\
 &  & Pay & 25.3 & 74.7 & 0.4845\\
\addlinespace
Firm and year & 660,544 & Markdown & 61.0 & 39.0 & 0.3540\\
 &  & Claim & 78.2 & 21.8 & 0.3335\\
 &  & Pay & 43.1 & 56.9 & 0.4229\\
\addlinespace
Firm, year and layer & 1,507,922 & Markdown & 69.3 & 30.7 & 0.3140\\
 &  & Claim & 83.1 & 16.9 & 0.2932\\
 &  & Pay & 59.8 & 40.2 & 0.3555\\
\bottomrule
\end{tabular*}
\endgroup
\note[Notes]{Each worker-year receives equal weight. All rows use the same sample of expected claims, annualized pay, and markdowns, measured in logs. Between and within shares sum to 100 percent for each outcome and grouping. Within RMS is the root mean squared deviation from the group mean.}
\label{tab:resolution_full}
\end{table}

Women's markdowns are 10.4 log points higher than men's after accounting for year, education and age (Table~\ref{tab:observables}, column (1)). The gap is 23.9 log points among workers in the same firm and year, and 21.9 among workers who also share an occupational layer. The tertiary-education gap changes sign. Relative to workers with less than secondary education, it goes from 4.3 log points in column (1) to $-22.6$ within firm and year. Comparing workers in the same occupational layer narrows that gap to $-9.1$ log points. Figure~\ref{fig:section6_within_firms}, panel A, shows the sex and education estimates from column (5).

\begin{table}[!htbp]
\caption{Worker characteristics and log markdowns}
\centering
\begingroup
\setlength{\tabcolsep}{5.5pt}
\begin{tabular*}{\textwidth}{@{\extracolsep{\fill}}lccccc@{}}
\toprule
 & (1) & (2) & (3) & (4) & (5)\\
Fixed effects & Year & Sector $\times$ year & \shortstack{Sector $\times$ year\\+ layer} & Firm $\times$ year & \shortstack{Firm $\times$ year\\$\times$ layer}\\
\midrule
Women & 0.104$^{***}$ & 0.096$^{***}$ & 0.086$^{***}$ & 0.239$^{***}$ & 0.219$^{***}$\\
 & (0.001) & (0.001) & (0.001) & (0.001) & (0.0005)\\
Secondary education & 0.216$^{***}$ & 0.230$^{***}$ & 0.245$^{***}$ & 0.130$^{***}$ & 0.156$^{***}$\\
 & (0.001) & (0.001) & (0.001) & (0.0005) & (0.0004)\\
Tertiary education & 0.043$^{***}$ & 0.052$^{***}$ & 0.157$^{***}$ & $-0.226^{***}$ & $-0.091^{***}$\\
 & (0.001) & (0.001) & (0.001) & (0.001) & (0.001)\\
Age & 0.021$^{***}$ & 0.022$^{***}$ & 0.023$^{***}$ & 0.018$^{***}$ & 0.021$^{***}$\\
 & (0.0002) & (0.0002) & (0.0002) & (0.0001) & (0.0001)\\
Age$^2$/100 & $-0.020^{***}$ & $-0.020^{***}$ & $-0.021^{***}$ & $-0.018^{***}$ & $-0.019^{***}$\\
 & (0.0002) & (0.0002) & (0.0002) & (0.0001) & (0.0001)\\
\midrule
Observations & 19,194,082 & 19,194,082 & 19,194,082 & 19,193,878 & 18,927,980\\
$R^2$ & 0.06 & 0.07 & 0.08 & 0.68 & 0.73\\
Within $R^2$ & 0.044 & 0.046 & 0.050 & 0.167 & 0.151\\
\bottomrule
\end{tabular*}
\endgroup
\note[Notes]{The dependent variable is the log markdown based on expected claims. Each column includes sex, education, age and age squared, with the fixed effects shown in the heading. Column (3) adds separate occupational-layer effects to sector-by-year effects. Column (5) compares workers in the same firm, year and occupational layer. The reference groups are men and workers with less than secondary education. Standard errors in parentheses are clustered by worker. $^{*}p<0.10$, $^{**}p<0.05$, $^{***}p<0.01$.}
\label{tab:observables}
\end{table}

Panel A of Table~\ref{tab:inequality_accounting} decomposes the variance of log pay into the variances of log claims and log markdowns and their covariance. Panel B compares mean log claims, pay and markdowns across occupational layers, using service and manual workers as the reference group.

\begin{table}[!htbp]
\caption{Pay dispersion and occupational gaps in claims, pay and markdowns}
\centering
\begingroup
\setlength{\tabcolsep}{5.5pt}
\begin{tabular*}{\textwidth}{@{\extracolsep{\fill}}lcccc}
\toprule
\multicolumn{5}{l}{\textit{A. Variance of log pay}}\\
 & $\operatorname{Var}(C)$ & $\operatorname{Var}(M)$ & $-2\operatorname{Cov}(C,M)$ & $\operatorname{Var}(P)$\\
All workers & 0.5093 & 0.3217 & $-0.5166$ & 0.3145\\
\midrule
\multicolumn{5}{l}{\textit{B. Mean log gaps relative to service and manual workers}}\\
\multicolumn{2}{l}{Occupational layer} & Claim gap & Pay gap & Markdown gap\\
\multicolumn{2}{l}{Technicians/clerks} & 0.3441 & 0.3408 & 0.0033\\
\multicolumn{2}{l}{Managers/professionals} & 0.7765 & 0.9775 & $-0.2010$\\
\bottomrule
\end{tabular*}
\note[Notes]{Each worker-year in the full analysis panel receives equal weight. $C$, $P$ and $M$ denote log expected claims, log annualized pay and log markdowns per worker. Since $P=C-M$, the first three terms in panel A sum to the variance of log pay. Panel B subtracts the service and manual worker mean from each occupational layer mean.}
\endgroup
\label{tab:inequality_accounting}
\end{table}

\subsection{Employer-cost accounting}
\label{app:employer_cost}

For the median worker-year, the expected claim is 1.312 times employer cost (Table~\ref{tab:closing_level}, panel A). In the aggregate, total expected claims are 1.481 times total employer cost, so firms spend about two-thirds of their workers' claims on labor. Realized claims give similar ratios.

Panel B returns to markdowns measured against pay. With expected claims, differences between observed types within the same firm, year and occupational layer account for 28.0 percent of total log markdown variance. This is close to the 30.7 percent that lies within those cells (Table~\ref{tab:resolution}). The 28.0 percent is an upper bound on what observed types explain, and a loose one: a worker who is the only one of a given type in a cell contributes their entire deviation from the cell mean to the between-type component.

\begin{table}[!htbp]
\caption{Claims relative to employer cost and dispersion of pay-based markdowns}
\centering
\begingroup
\setlength{\tabcolsep}{5.5pt}
\begin{tabular*}{\textwidth}{@{\extracolsep{\fill}}lcc}
\toprule
 & Expected claims & Realized claims\\
\midrule
\multicolumn{3}{l}{\textit{A. Claim divided by employer cost}}\\
Median worker-year ratio & 1.312 & 1.304\\
Mean worker-year ratio & 1.563 & 1.571\\
Total claims / total employer cost & 1.481 & 1.495\\
\midrule
\multicolumn{3}{l}{\textit{B. Dispersion of log(claim/pay)}}\\
Variance of log(claim/pay) & 0.322 & 0.380\\
Between-type share of total variance (\%) & 28.0 & 23.7\\
\bottomrule
\end{tabular*}
\endgroup
\note[Notes]{Both columns use the same 19,194,082 worker-years, covering 3,168,339 workers and 83,444 firms. Expected claims use past value added and realized claims use current value added. Employer cost includes the employer's 23.75\% social-security contribution on annualized pay. Panel B measures differences between observed production types within cells defined by firm, year and occupational layer, as a share of total log markdown variance.
}
\label{tab:closing_level}
\end{table}

\subsection{Firm averages and jobs: claim concepts and samples}
\label{app:closing_claims}

Using realized claims raises the share of the top markdown decile identified by the firm-year ranking from 63.3 to 65.1 percent (Table~\ref{tab:closing_firm_average}, panel A). On the common sample, switching claim measures shifts every worker's log markdown in a firm-year by the same amount, so each worker's distance from the firm-year mean is unchanged (panel B).

\begin{table}[!htbp]
\caption{How well do group averages identify workers with high markdowns?}
\centering
\begingroup
\setlength{\tabcolsep}{4pt}
\begin{tabular*}{\textwidth}{@{\extracolsep{\fill}}lcccc}
\toprule
\multicolumn{5}{l}{\textit{A. Share of high-markdown worker-years identified by each ranking (\%)}}\\
 & \multicolumn{2}{c}{Top 10\%} & \multicolumn{2}{c}{Top 25\%}\\
\cmidrule(lr){2-3}\cmidrule(lr){4-5}
Average used to rank workers & Expected & Realized & Expected & Realized\\
\midrule
Same firm and year & 63.3 & 65.1 & 68.7 & 70.0\\
Same sector, year and occupational layer & 24.1 & 23.9 & 41.7 & 41.5\\
\quad Random benchmark for either ranking & 10.0 & 10.0 & 25.0 & 25.0\\
Same firm, previous year & 46.5 & 42.9 & 50.9 & 48.2\\
\quad Previous-year random benchmark & 8.1 & 8.2 & 20.3 & 20.5\\
\midrule
\multicolumn{5}{l}{\textit{B. Absolute distance from the firm-year mean, common sample}}\\
Share of worker-years (\%) & \multicolumn{2}{c}{Expected claims} & \multicolumn{2}{c}{Realized claims}\\
\cmidrule(lr){2-3}\cmidrule(lr){4-5}
More than 25 log points from the mean & \multicolumn{2}{c}{38.7} & \multicolumn{2}{c}{38.7}\\
More than 50 log points from the mean & \multicolumn{2}{c}{12.1} & \multicolumn{2}{c}{12.1}\\
\bottomrule
\end{tabular*}
\endgroup
\note[Notes]{Workers without a previous-year score remain in the denominator, which lowers the random benchmark for that ranking. Panel A ranks worker-years within each year by individual log markdown, then reports the percentage of the top group also ranked in that group by the indicated average. Each average excludes the worker. Annual rates are pooled using target-group weights over 2005--2023. Panel B measures distance in either direction.
}
\label{tab:closing_firm_average}
\end{table}

Switching from expected to realized claims raises the variance of changes common to the firm and year from 0.022 to 0.085 (Table~\ref{tab:closing_four_blocks}). Across samples (Table~\ref{tab:closing_four_blocks_full}), common firm-year changes account for 7.5--8.5 percent of dispersion under expected claims and 23.6--24.8 percent under realized claims. For either claim measure, every component share stays within two percentage points of its baseline value.

\begin{table}[!htbp]
\caption{Job markdown dispersion across samples}
\centering
\begingroup
\setlength{\tabcolsep}{4pt}
\begin{tabular*}{\textwidth}{@{\extracolsep{\fill}}lcccc@{}}
\toprule
 & Baseline & & & Entry after 2006\\
Share of variance (\%) & $\geq 5$ years & $\geq 3$ years & $\geq 10$ years & $\geq 5$ years\\
\midrule
\multicolumn{5}{l}{\textit{A. Expected claims}}\\
Across hiring cohorts & 63.2 & 63.1 & 63.8 & 64.4\\
Across jobs in the same hiring cohort & 20.7 & 21.2 & 19.6 & 19.3\\
Changes common to the firm and year & 7.9 & 7.5 & 8.5 & 7.9\\
Remaining changes within the job & 8.3 & 8.3 & 8.1 & 8.3\\
\midrule
\multicolumn{5}{l}{\textit{B. Realized claims}}\\
Across hiring cohorts & 51.7 & 52.0 & 52.1 & 53.2\\
Across jobs in the same hiring cohort & 17.2 & 17.8 & 16.4 & 16.0\\
Changes common to the firm and year & 24.4 & 23.6 & 24.8 & 24.0\\
Remaining changes within the job & 6.7 & 6.7 & 6.7 & 6.8\\
\midrule
Worker-years & 11,020,556 & 12,752,338 & 7,113,907 & 3,706,437\\
Jobs & 1,104,953 & 1,608,765 & 510,814 & 466,351\\
\bottomrule
\end{tabular*}
\endgroup
\note[Notes]{Shares are percentages of the variance of the sector-year-adjusted log markdown in each sample. A job is a worker-firm spell. The thresholds count eligible years after excluding the first tenure band (0--1 years). The first three columns include all hiring cohorts. The last includes only cohorts hired after 2006. The firm-year component captures changes shared by workers at the same firm after job means are removed.
}
\label{tab:closing_four_blocks_full}
\end{table}

\subsection{Worker and firm variance components}

Table~\ref{tab:kss_variance_components} gives the full decomposition behind Figure~\ref{fig:var_decomp_akm_kss}. Under both estimators, the firm component has the larger variance for claims, and the worker component for pay. For markdowns, twice the worker--firm covariance is $-0.0796$ after correction and $-0.0863$ in the plug-in estimate.

\begin{table}[!htbp]
\caption{Worker and firm variance components}
\centering
\begingroup
\setlength{\tabcolsep}{5.5pt}
\begin{tabular*}{\textwidth}{@{\extracolsep{\fill}}lcccc@{}}
\toprule
Outcome & Worker variance & Firm variance & \shortstack{Twice the worker--firm\\covariance} & Residual variance\\
\midrule
\multicolumn{5}{l}{\textit{A. Corrected estimates}}\\
Log claim & $0.0621$ & $0.3250$ & $0.0234$ & $0.0940$\\
Log pay & $0.1383$ & $0.0495$ & $0.0342$ & $0.0988$\\
Log markdown & $0.1001$ & $0.2146$ & $-0.0796$ & $0.0951$\\
\midrule
\multicolumn{5}{l}{\textit{B. Plug-in estimates}}\\
Log claim & $0.0807$ & $0.3300$ & $0.0146$ & $0.0618$\\
Log pay & $0.1566$ & $0.0539$ & $0.0264$ & $0.0654$\\
Log markdown & $0.1174$ & $0.2184$ & $-0.0863$ & $0.0634$\\
\bottomrule
\end{tabular*}
\endgroup
\note[Notes]{Entries are in squared log units. Both estimators use the common leave-one-out connected sample of 17,830,204 worker-years. Each model includes worker, firm and year effects and $(\mathrm{age}-40)^2$. Panel A uses the heteroskedasticity correction with 200 random draws to approximate leverages.
}
\label{tab:kss_variance_components}
\end{table}

Appendix~\ref{app:kss_shared} measures the bias that errors shared among coworkers and within jobs leave in these estimates.

\begin{table}[!htbp]
\caption{Why worker and firm markdown components covary negatively (plug-in)}
\centering
\begingroup
\setlength{\tabcolsep}{5.5pt}
\begin{tabular*}{\textwidth}{@{\extracolsep{\fill}}lllr@{}}
\toprule
Firm component & Worker component & Accounting term & Contribution\\
\midrule
Claim & Claim & \(\operatorname{Cov}(\psi_C,\theta_C)\) & \(0.0062\)\\
Pay & Pay & \(\operatorname{Cov}(\psi_P,\theta_P)\) & \(0.0118\)\\
Claim & Pay & \(-\operatorname{Cov}(\psi_C,\theta_P)\) & \(-0.0624\)\\
Pay & Claim & \(-\operatorname{Cov}(\psi_P,\theta_C)\) & \(-0.0001\)\\
\midrule
Markdown & Markdown & Total covariance & \(-0.0445\)\\
\bottomrule
\end{tabular*}
\endgroup
\note[Notes]{The firm component is common to workers at the same firm. The worker component follows the worker across employers. Because log markdown equals log claim minus log pay, the two claim--pay covariances enter with a minus sign. The first four rows give their signed contributions to the total. Estimates use uncorrected components on the same \ExAkmN{} worker-years as Figure~\ref{fig:firm_wage_markdown_components}, with worker, firm and year effects and $(\mathrm{age}-40)^2$. Figure~\ref{fig:var_decomp_akm_kss} reports twice the covariance and shows the leave-out correction on its connected sample.}
\label{tab:anatomy_plugin}
\end{table}

\paragraph{Split-sample check} Appendix~\ref{app:misallocation} also estimates the decomposition on two disjoint halves of the workers (panel C of Table~\ref{tab:misallocation_components}). About half of the covariance across firms between a firm's markdown component and the average worker component of its workforce (the firm effect and workforce composition of Appendix~\ref{app:misallocation}) is shared estimation error. The sign stays negative under this check, under the leave-out correction and after the shared-error adjustment.

\subsection{Errors shared across coworkers and within jobs}
\label{app:kss_shared}
The leave-out correction treats the errors of different worker-years as independent. Errors are shared, however, among coworkers in the same firm and layer, who share one claim per efficiency unit, and across the years of a worker's job. We measure the bias these shared errors leave in the corrected estimates. We fit the covariances of errors shared within a firm, within a firm and layer, and within a worker's job, up to five years apart, to the residual moments of the plug-in model. Simulating the leave-out estimator under the fitted covariances then gives the bias in each component. The bias in the markdown covariance is small. Twice the covariance moves from $\KssShMtwoCovRecord$ to $\KssShMtwoCovAdjusted$, and it stays between $\KssShMtwoCovAdjustedMin$ and $\KssShMtwoCovAdjustedMax$ across sixteen variants of the fit (Tables~\ref{tab:kss_shared_main} and~\ref{tab:kss_shared_specs}). The shared covariances would have to be \KssShMtwoCovKStar{} times larger to set it to zero. The firm variance of markdowns moves from \KssShMFirmVarRecord{} to \KssShMFirmVarAdjusted{}, and the worker variance from \KssShMWorkerVarRecord{} to \KssShMWorkerVarAdjusted{}.

\begin{table}[H]
\caption{Leave-out estimates with errors shared across coworkers and within jobs}
\centering
\begingroup
\small
\setlength{\tabcolsep}{3pt}%
\begin{tabular*}{\textwidth}{@{\extracolsep{\fill}}llrrrrrrr@{}}
\toprule
\multicolumn{9}{l}{\textit{A. Five-year cutoff ($L=5$)}} \\
 & & & & \multicolumn{3}{c}{Bias contributions} & & \\
\cmidrule(lr){5-7}
Outcome & Component & Leave-out & Bias & Firm & Layer & Job & Adjusted & $k^*$ \\
\midrule
Log claim & Worker variance & $0.0621$ & $0.0091$ & $0.0007$ & $0.0022$ & $0.0062$ & $0.0530$ & $6.8$ \\
 & Firm variance & $0.3250$ & $0.0074$ & $0.0036$ & $0.0031$ & $0.0007$ & $0.3177$ & $44.1$ \\
 & \shortstack[l]{Twice worker--firm\\covariance} & $0.0234$ & $-0.0027$ & $-0.0006$ & $-0.0009$ & $-0.0011$ & $0.0261$ &  \\
\addlinespace
Log pay & Worker variance & $0.1383$ & $0.0093$ & $0.0001$ & $0.0011$ & $0.0082$ & $0.1290$ & $14.8$ \\
 & Firm variance & $0.0495$ & $0.0038$ & $0.0014$ & $0.0014$ & $0.0009$ & $0.0458$ & $13.2$ \\
\bottomrule
\end{tabular*}%
\endgroup
\note[Notes]{Panel A uses minimum distance, row-weighted moments, and heteroskedastic idiosyncratic noise. We allow firm, layer, and job errors to be shared up to five years apart. Panel B uses a three-year cutoff. The multiple $k^*$ scales the fitted shared-error covariances so that the adjusted component is zero. A blank marks opposite signs or a zero in either the leave-out estimate or its bias. The tables use the shared-error calibration and sealed leave-out estimates from \texttt{05\_match/bias\_table.csv}, based on the Portuguese matched employer--employee data.
}
\label{tab:kss_shared_main}
\end{table}

\begin{table}[H]
\caption{Twice the worker--firm markdown covariance across sixteen specifications}
\centering
\begin{tabular*}{\textwidth}{@{\extracolsep{\fill}}lllrrrr@{}}
\toprule
Fit & Weights & Noise & $L$ & Bias & Adjusted & $k^*$ \\
\midrule
md & row & het & 5 & $-0.0038$ & $-0.0759$ & $21.2$ \\
md & row & het & 3 & $-0.0021$ & $-0.0775$ & $37.6$ \\
md & row & hom & 5 & $-0.0037$ & $-0.0759$ & $21.4$ \\
md & row & hom & 3 & $-0.0021$ & $-0.0776$ & $38.3$ \\
md & pair & het & 5 & $-0.0034$ & $-0.0762$ & $23.2$ \\
md & pair & het & 3 & $-0.0019$ & $-0.0777$ & $41.5$ \\
md & pair & hom & 5 & $-0.0036$ & $-0.0761$ & $22.3$ \\
md & pair & hom & 3 & $-0.0020$ & $-0.0777$ & $40.0$ \\
exact & row & het & 5 & $-0.0045$ & $-0.0752$ & $17.8$ \\
exact & row & het & 3 & $-0.0036$ & $-0.0761$ & $22.2$ \\
exact & row & hom & 5 & $-0.0046$ & $-0.0751$ & $17.5$ \\
exact & row & hom & 3 & $-0.0036$ & $-0.0760$ & $22.1$ \\
exact & pair & het & 5 & $-0.0042$ & $-0.0754$ & $18.8$ \\
exact & pair & het & 3 & $-0.0033$ & $-0.0763$ & $23.8$ \\
exact & pair & hom & 5 & $-0.0043$ & $-0.0753$ & $18.4$ \\
exact & pair & hom & 3 & $-0.0034$ & $-0.0763$ & $23.7$ \\
\bottomrule
\end{tabular*}%
\note[Notes]{Each row adjusts the leave-out estimate of twice the worker--firm covariance of log markdowns ($\KssShMtwoCovRecord$) for the bias from shared errors under one specification of the calibration. Fit: minimum distance on lags 0--8 (md) or exactly identified on lags up to $L$ (exact). Weights: moments weighted by observation (row) or by coworker pair (pair). Noise: heteroskedastic (het) or homoskedastic (hom) idiosyncratic errors.}
\label{tab:kss_shared_specs}
\end{table}

\subsection{Skill seen by earlier employers}
\label{app:closing_skill}

Among workers in the same firm, year and occupational layer, both earlier-pay scores predict current pay much more strongly than they predict assigned claims (Table~\ref{tab:closing_skill}, panel A). The first score measures pay relative to former coworkers of the same production type. The second removes the former employer's pay premium and compares pay with that of workers of the same type, layer, sector and year.\footnote{We estimate pay premiums using worker, firm and year effects and age squared on the largest connected set of a random half of workers. The other half supplies the scored sample.} The two scores have reliabilities of 0.202 and 0.577 in their respective samples.

Earlier pay can reflect outside offers that the worker's history signals, or skill that the schedule does not record. Unrecorded skill would understate the worker's claim and markdown. It would then account for part of the markdown dispersion among coworkers and part of the negative worker--firm covariance of Section~\ref{sec:markdowns_covariance}. If all the pay that the scores predict is skill, the share of markdown variance within firm, year and layer falls from 30.7 to 29.9 percent (panel C), and the covariance moves by less than one percent (Table~\ref{tab:skill_loading}).

Panel C asks how much markdown dispersion would remain if the pay predicted by earlier wages were entirely due to skill missing from the production schedule. Within each firm, year and layer, let $m$ be the demeaned log markdown and $s$ the demeaned mean of the two half-scores. Under independent measurement errors across halves, the covariance of the two half-scores estimates the variance $v_t$ of the latent score, and $v_t/\operatorname{Var}(s)$ is its reliability. Let $a$ be the corrected log pay slope in panel B. Adding $a$ times the latent score to the log claim gives the following within-cell variance on the scored sample:
\[
 V_{\rm adj}=V+2a\operatorname{Cov}(m,s)+a^2 v_t,\qquad V=\operatorname{Var}(m).
\]
For the score net of former employer premiums, the variance falls from 0.07427 to 0.07168 among 1.11 million scored worker-years. The adjustment shifts log claims within cells; it does not rescale them to keep the firm's total claim in euros fixed.

To translate the result to all 19.19 million worker-years, we apply the proportional reduction $r=1-V_{\rm adj}/V$ to the full panel's within-cell variance, holding between-cell variance fixed. If the initial within share is $S$, the adjusted share is $S(1-r)/(1-Sr)$, with adjusted total variance in the denominator. Under this extrapolation the share falls from 30.65 to 30.56 percent for the first score and to 29.90 percent for the second. The second score covers 5.8 percent of the panel.

Panel D asks a different question: do firms whose workers earned more at earlier employers also produce more? We use firm-years with at least three scored workers and compare the workforce mean of the second score with log realized value added and log total pay. Controls include beginning-of-year capital, effective labor in each occupational layer, indicators for absent layers and the fraction of workers scored. With sector-year effects, the output and pay slopes are 0.434 and 0.463. Adding firm effects gives 0.038 and 0.054. The association therefore comes from differences across firms. Within a firm over time, the output slope is too imprecise to say how much of the pay gradient reflects productive skill.

\begin{table}[!htbp]
\caption{What earlier pay predicts about current claims, pay and markdowns}
\centering
\begingroup
\setlength{\tabcolsep}{5pt}
\begin{tabular*}{\textwidth}{@{\extracolsep{\fill}}lcc@{}}
\toprule
 & \shortstack{Pay relative to\\former coworkers} & \shortstack{Pay net of former\\employer premium}\\
\midrule
\multicolumn{3}{l}{\textit{A. Slope on the earlier-pay score}}\\
Log claim & $-0.013^{***}$ & $-0.006^{***}$\\
 & ($0.004$) & ($0.002$)\\
Log pay & $0.143^{***}$ & $0.186^{***}$\\
 & ($0.009$) & ($0.005$)\\
Log markdown & $-0.156^{***}$ & $-0.192^{***}$\\
 & ($0.009$) & ($0.005$)\\
\midrule
\multicolumn{3}{l}{\textit{B. Slope corrected for reliability}}\\
Log claim & $-0.066$ & $-0.010$\\
Log pay & $0.709$ & $0.323$\\
Log markdown & $-0.775$ & $-0.332$\\
Score reliability & $0.202$ & $0.577$\\
\midrule
\multicolumn{3}{l}{\textit{C. Sensitivity to omitted skill}}\\
Observed score variance & $0.003287$ & $0.040579$\\
Latent score variance & $0.000663$ & $0.023419$\\
Covariance of log markdown and score & $-0.000514$ & $-0.007785$\\
Scored sample: within variance before & $0.087982$ & $0.074269$\\
Scored sample: within variance after & $0.087587$ & $0.071683$\\
Full panel: within share before (\%) & $30.65$ & $30.65$\\
Full panel: within share after (\%) & $30.56$ & $29.90$\\
Change (percentage points) & $-0.10$ & $-0.75$\\
\midrule
Worker-years & 2,666,367 & 1,110,586\\
Workers & 624,478 & 264,790\\
Firms & 62,931 & 50,784\\
\midrule
\multicolumn{3}{l}{\textit{D. Firm outcomes and the workforce mean of the second score}}\\
Fixed effects & Sector--year & Firm and sector--year\\
Log realized value added & $0.434$ & $0.038$\\
 & ($0.041$) & ($0.041$)\\
Log total pay & $0.463$ & $0.054$\\
 & ($0.028$) & ($0.023$)\\
Firm-years & 99,703 & 94,874\\
\bottomrule
\end{tabular*}
\endgroup
\note[Notes]{Both scores use pay at earlier, different employers. Panel A uses expected claims and compares workers in the same firm, year and occupational layer. Firm-clustered standard errors are in parentheses. $^{*}p<0.10$, $^{**}p<0.05$, $^{***}p<0.01$. Panel B divides the slopes by split-half reliability (odd and even past years), assuming classical measurement error. Panel C attributes all pay predicted by the score to skill missing from claims and applies the adjustment among scored workers to the full panel. Panel D uses only the second score, and its two columns differ in the fixed effects they include. It instruments the workforce mean of one half-score with the other and averages the slopes from reversing the halves. Parentheses in D give the mean of the two firm-clustered standard errors.
}
\label{tab:closing_skill}
\end{table}

\paragraph{Implications for firm claims} Table~\ref{tab:skill_loading} repeats the main estimates after letting earlier pay enter effective labor, both through a firm's workforce as a whole and through differences among its workers. We use the second score, which removes former employers' pay premiums. Requiring at least three scored workers per firm-year leaves 875,664 worker-years. This sample differs from the main one: before any adjustment, its firm pay--claim slope is 0.208, against 0.242 in the main analysis. The first column therefore repeats each estimate on the same observations as the other two.

At full attribution, we add $0.463(\bar s_{jt}-\bar s)$ to each worker's log quality, where $\bar s_{jt}$ is the mean score of the firm's scored workers and $\bar s$ is its worker-weighted mean across firm-years. The coefficient is the payroll slope in Table~\ref{tab:closing_skill}, panel D. A firm whose scored workers have a mean score 10 log points above average thus gains 4.6 log points of measured quality per worker. Scored workers receive a further $0.186(s_i-\bar s_{jt})$, using the pay slope on the observed score in panel A. Unscored labor receives only the common adjustment. At half attribution we halve both terms. Holding capital, technology parameters and baseline expected value added fixed, we recompute effective labor, marginal products and worker claims, then re-estimate the worker and firm effects and repeat the allocation exercise. At full attribution the firm-year marginal product per efficiency unit changes by 6.2 log points in root mean square, yet the pay slopes and the two allocation gains change little.

\begin{table}[!htbp]
\caption{Firm claims and pay when earlier earnings predict productive skill}
\centering
\begin{tabular*}{\textwidth}{@{\extracolsep{\fill}}lccc@{}}
\toprule
 & \multicolumn{3}{c}{Share of pay gradient attributed to skill}\\
\cmidrule(lr){2-4}
Estimate & 0\% & 50\% & 100\%\\
\midrule
Worker--firm markdown covariance (Table~\ref{tab:anatomy}) & $-0.0638$ & $-0.0635$ & $-0.0633$\\
Firm pay--claim slope (Figure~\ref{fig:firm_wage_markdown_components}) & $0.208$ & $0.207$ & $0.207$\\
First-year mover pay--claim slope (Table~\ref{tab:misallocation_movers}) & $0.0988$ & $0.0994$ & $0.0995$\\
\midrule
\multicolumn{4}{l}{\textit{Gain in value added (\%) from compressing the component in Figure~\ref{fig:misallocation_components}}}\\
Firm effects & $5.08$ & $5.04$ & $5.01$\\
Workforce composition & $-1.25$ & $-1.21$ & $-1.18$\\
\bottomrule
\end{tabular*}
\note[Notes]{All columns use the same observations for each row. The worker and firm effects use 767,211 worker-years. The firm slope uses 89,447 firm-years, weighted by the number of scored workers, and the mover slope uses 42,316 moves. The last two rows compress 10 percent of the persistent variance in the indicated component and reallocate labor among the 99,703 covered firm-years within each sector and year.
}
\label{tab:skill_loading}
\end{table}

\subsection{Markdowns when workers lose their jobs}
\label{sec:markdowns_jobloss}

Involuntary job loss moves workers between firms for reasons outside their choice. It tests whether claims follow the firm while pay follows the worker.

\begin{figure}[!htbp]
\caption{Employment, claims and pay after establishment closures and downsizing}
\centering
\includegraphics[width=\textwidth,height=.55\textheight,keepaspectratio]{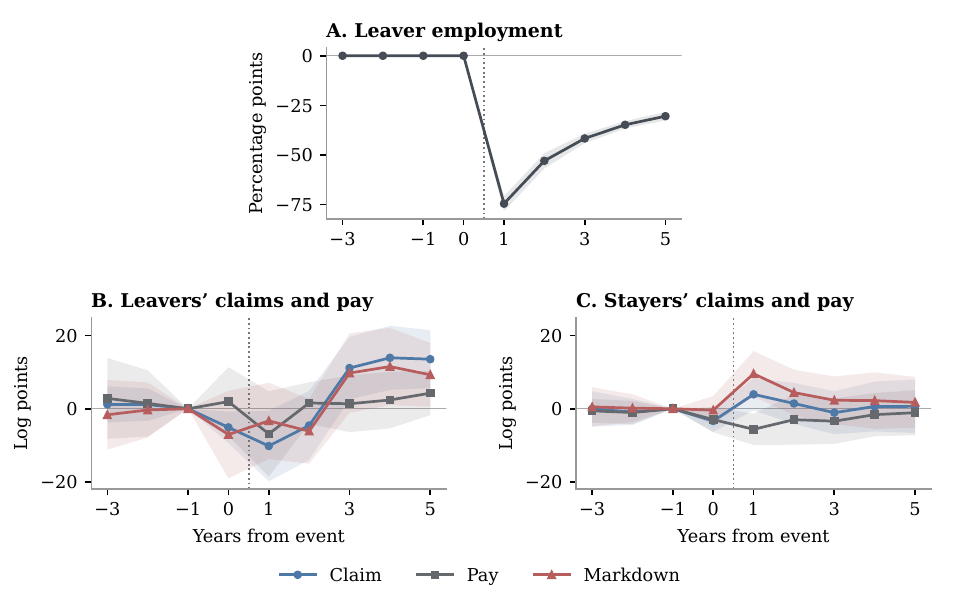}
\note[Notes]{Panel A includes all eligible leavers. Panels B and C follow workers observed every year from $-3$ through $+5$. Estimates are differences from matched controls in the change since year $-1$. The dotted line marks the event between year 0, the last October before closure or downsizing, and year 1. Panel A reports percentage points. Panels B and C report log points (100 times the difference in logs). Claims are expected claims and pay is the annualized October rate. Shading shows simultaneous 95 percent bootstrap confidence bands for each outcome path.}
\label{fig:job_loss}
\end{figure}

\paragraph{Design} We follow workers at establishments with at least 50 employees that close or cut employment by at least 30 percent, in events between 2008 and 2020. Year zero is the last October before the closure or the decline, and the event-study outcomes are measured as changes from the year before, $t=-1$. Leavers are workers who leave the establishment around the event, and stayers are workers still there one year later. Each is compared with a matched worker at an establishment without such an event, chosen on a propensity score. Figure~\ref{fig:job_loss} plots the event-study paths, and Table~\ref{tab:job_loss_horizons} reports estimates at selected horizons.

\paragraph{Leavers and stayers} The largest effect of displacement is on employment: one year out, leavers are 74.5 percentage points less likely than matched controls to hold a covered job, and gaps of 41.6 and 30.4 percentage points remain three and five years later (Figure~\ref{fig:job_loss}, panel A). To follow the same workers at every horizon, panels B and C keep workers continuously employed in the covered data from three years before the event through five years after it. These paths describe workers who find new jobs quickly.\footnote{Pay here is the annualized October rate. It excludes earnings lost during non-employment, which \citet{jacobson1993earnings} and \citet{bertheau2023unequal} include in total earnings losses.}

Among these continuously observed leavers, claims and pay both dip in the first year ($-10.2$ and $-6.9$ log points; Table~\ref{tab:job_loss_horizons}, panel A), leaving a markdown gap of $-3.3$ log points, and then diverge as workers settle into healthier employers. Three years after the event, their markdown is 9.8 log points above that of controls. By year five, expected claims stand 13.6 log points above matched controls while pay is only 4.3 log points higher (statistically indistinguishable from zero), leaving a markdown gap of 9.3 log points (Figure~\ref{fig:job_loss}, panel B). Stayers at downsizing establishments open a markdown gap of similar size immediately (Figure~\ref{fig:job_loss}, panel C; Table~\ref{tab:job_loss_horizons}, panel B). In the first year after a headcount cut of at least 30 percent, their expected claims rise by 3.9 log points while pay drops by 5.6 log points, opening a 9.6-log-point markdown gap. By year five, that gap narrows to 1.7 log points.

\begin{table}[!htbp]
\caption{Job loss at selected horizons and markdowns on direct moves}
\centering
\begingroup
\setlength{\tabcolsep}{5.5pt}
\begin{tabular*}{\textwidth}{@{\extracolsep{\fill}}lcccc@{}}
\toprule
 & \multicolumn{3}{c}{Continuously observed workers} & All eligible workers\\
 & \multicolumn{3}{c}{Change in logs} & Change in probability\\
\cmidrule(lr){2-4}\cmidrule(lr){5-5}
Horizon & Claim & Pay & Markdown & Covered employment\\
\midrule
\multicolumn{5}{l}{\textit{A. Leavers}}\\
$t=0$ & $-0.051$ & $0.020$ & $-0.071$ & $0.000$\\
 & ($0.016$) & ($0.039$) & ($0.050$) & ($0.000$)\\
$t=1$ & $-0.102$ & $-0.069$ & $-0.033$ & $-0.745$\\
 & ($0.036$) & ($0.049$) & ($0.043$) & ($0.014$)\\
$t=3$ & $0.111$ & $0.014$ & $0.098$ & $-0.416$\\
 & ($0.032$) & ($0.032$) & ($0.045$) & ($0.008$)\\
$t=5$ & $0.136$ & $0.043$ & $0.093$ & $-0.304$\\
 & ($0.030$) & ($0.025$) & ($0.036$) & ($0.008$)\\
\midrule
\multicolumn{5}{l}{\textit{B. Stayers}}\\
$t=0$ & $-0.034$ & $-0.030$ & $-0.004$ & $0.000$\\
 & ($0.011$) & ($0.013$) & ($0.015$) & ($0.000$)\\
$t=1$ & $0.039$ & $-0.056$ & $0.096$ & $0.084$\\
 & ($0.017$) & ($0.016$) & ($0.024$) & ($0.002$)\\
$t=3$ & $-0.011$ & $-0.034$ & $0.023$ & $-0.054$\\
 & ($0.022$) & ($0.024$) & ($0.025$) & ($0.011$)\\
$t=5$ & $0.007$ & $-0.011$ & $0.017$ & $-0.060$\\
 & ($0.028$) & ($0.024$) & ($0.026$) & ($0.012$)\\
\midrule
\multicolumn{5}{l}{\textit{C. Direct hires after closure}}\\
 & \multicolumn{2}{c}{Old job} & \multicolumn{2}{c}{New job}\\
\cmidrule(lr){2-3}\cmidrule(lr){4-5}
 & Gap & 95\% interval & Gap & 95\% interval\\
Log markdown & $-0.092$ & $[-0.169, -0.016]$ & $0.003$ & $[-0.019, 0.026]$\\
\bottomrule
\end{tabular*}
\endgroup
\note[Notes]{In A and B, year zero is the last October before closure or downsizing. Estimates are changes since $t=-1$ relative to one-to-one propensity-score matched controls. Log outcomes use expected claims and annualized October pay for workers observed every year from $t=-3$ through $t=5$. Covered employment uses all eligible workers in the indicated group. Parentheses give bootstrap standard errors from 999 draws. Events sharing workers or origin firms are resampled together, holding balancing weights fixed. Panel C compares 1,985 moves from closures with 17,037 other moves to the same destination firm and occupational layer by the next October. Gaps are differences in mean log expected-claim markdowns within hiring cohorts, weighted by closure moves. Intervals cluster by origin establishment and destination firm.
}
\label{tab:job_loss_horizons}
\end{table}

\phantomsection\label{app:closure_paths}
\paragraph{Before and after a closure} Both the run-up to closure and the move into a new firm confirm that this divergence reflects workers leaving deteriorating workplaces and resetting to their new employer's markdown.

Before a closure, pay held up far better than output. We follow workers who spent four consecutive Octobers at a closing establishment and first reappear at a different employer two or three Octobers later, with a hire date that confirms the gap. We match 4,894 such workers on industry, occupational layer, year and the delay before reappearing to 18,946 workers who left establishments with at least 50 employees that stayed open. Over the last three years at the old workplace, pay grew 4.5 log points less at closing workplaces (95 percent interval $-6.6$ to $-2.5$), expected claims grew 7.9 log points less ($-10.3$ to $-5.5$), and realized claims (valued at actual firm value added) grew 20.7 log points less ($-27.9$ to $-13.4$). The share of the realized claim received as pay therefore rose 16.1 log points more (9.1 to 23.1), and 17.1 log points more when measured with the employers' totals of claims and pay, so these workers shared in an employer-wide collapse in marginal products. Intervals cluster by old establishment.

Once displaced workers land at a new firm, their markdown resets completely. Panel C of Table~\ref{tab:job_loss_horizons} compares workers hired into a new firm by the next October with other new hires entering the same firm and occupational layer that year. At their old jobs, closure movers carried markdowns 9.2 log points below those peers: their claims had fallen faster than their pay. At the new employer, they start at essentially the same markdown, with a gap of 0.3 log points.
\FloatBarrier
\section{Reallocation exercise: construction and robustness}
\label{app:misallocation}

Table~\ref{tab:misallocation} reports the exact gains under the headline technology in panel A. Removing 10 percent of persistent firm markdown variance raises value added by 4.7 percent and reallocates 3.5 percent of effective labor. Removing 10 percent of the persistent variance of marginal products, which combine the markdown and the pay rate, raises value added by 7.5 percent. Panel B approximates the firm markdown gain at two labor elasticities. Panel C moves each layer's labor separately and adds the markdown gaps between the layers of a firm. Figure~\ref{fig:misallocation_components} plots the rows used in Section~\ref{sec:misallocation}.

\begin{table}[!htbp]
\caption{Value-added gains from removing persistent markdown dispersion}
\centering
\begingroup
\renewcommand{\arraystretch}{1}
\setlength{\tabcolsep}{5.5pt}
\begin{tabular*}{\textwidth}{@{\extracolsep{\fill}}lccc@{}}
\toprule
 & \multicolumn{3}{c}{Share of persistent variance removed}\\
\cmidrule(lr){2-4}
 & 10\% & 20\% & 40\%\\
\midrule
\multicolumn{4}{l}{\textit{A. Exact calculation under the headline technology}}\\
\multicolumn{4}{l}{\textit{Gain in value added (\%)}}\\
Total firm markdown & 4.7 & 10.0 & 23.6\\
Pay rates across firms & 3.0 & 6.4 & 14.3\\
All persistent marginal-product differences & 7.5 & 16.2 & 38.1\\
\addlinespace
\multicolumn{4}{l}{\textit{Effective labor reallocated (\%)}}\\
Firm markdown exercise & 3.5 & 7.2 & 16.1\\
\midrule
\multicolumn{4}{l}{\textit{B. Normal approximation to the firm markdown gain (\%)}}\\
At the estimated labor elasticity & 3.3 & 6.8 & 14.3\\
At a labor elasticity of two thirds & 1.7 & 3.4 & 7.1\\
\midrule
\multicolumn{4}{l}{\textit{C. Each layer reallocated with its own total fixed (\%)}}\\
Markdowns across firms, each layer's total held fixed & 4.6 & 9.9 & 23.0\\
Layer markdowns within firms & 0.4 & 0.9 & 1.8\\
Across and within firms together & 5.1 & 11.0 & 26.2\\
\bottomrule
\end{tabular*}
\endgroup
\note[Notes]{Within each sector-year the exercise fixes total effective labor and each firm's capital and productivity. The firm markdown exercise also fixes each firm's pay rate. The sample covers 660,544 firm-years of 83,444 firms in 76 sector-years (2005--2023), using expected value added. Gains are the change in total value added in each sector-year, averaged across sector-years with value-added weights. Labor reallocated is half the sum of absolute changes in firms' effective labor, as a share of the total. The normal approximation is $\exp(\tfrac12 k\,\Delta)-1$, where $\Delta$ is the fall in the variance of the log marginal product in the main exercise and $k=\theta_L/(1-\theta_L)$ is evaluated in each sector-year (3.94 on average, weighting by value added) or set to 2. Panel C moves each layer's labor separately, with each layer's sector-year total fixed: its first row removes the persistent firm markdown in every layer of the firm, the second the persistent gap between each layer's markdown and the firm's, and the third both. The 97,350 firm-years of the production-function sample that are not in the analysis panel (7.3 percent of effective labor) stay out of the exercise.}
\label{tab:misallocation}
\end{table}

\paragraph{Marginal product, markdown and pay rate} Effective labor is the aggregate $H_{jt}$ of~\eqref{eq:pf}, and the marginal revenue product of a unit of it is $\mathrm{MRP}_{jt}=\theta_{L,jt}\hat Y_{jt}/H_{jt}$, evaluated at expected value added. By~\eqref{eq:elasticities}, the claim per efficiency unit of layer $g$ is $\theta_{jtg}\hat Y_{jt}/L_{jtg}=\mathrm{MRP}_{jt}\,\partial H_{jt}/\partial L_{jtg}$, where $\partial H_{jt}/\partial L_{jtg}=a_{sg}(L_{jtg}/H_{jt})^{\nu^{\mathrm{in}}-1}$ is what one more efficiency unit of the layer adds to effective labor. By~\eqref{eq:claim_formula}, the claim of worker $i$ is therefore $\mathrm{MRP}_{jt}$ times the worker's contribution to effective labor, $(\partial H_{jt}/\partial L_{jtg})\,q_{k(i,t)}m_{ijt}$ with $g=g(i,t)$. Because $H_{jt}$ has constant returns in the three layers, these contributions add up to $H_{jt}$ over all of the firm's workers. Write $H^{\mathcal E}_{jt}=\sum_g(\partial H_{jt}/\partial L_{jtg})\,L^{\mathcal E}_{jtg}$ for the contribution of the workers on the payroll, $\mathcal E_{jt}$, where $L^{\mathcal E}_{jtg}$ is their effective labor in layer $g$. Summing claims over the payroll gives $\sum_{i\in\mathcal E_{jt}}\mathcal C_{ijt}=\mathrm{MRP}_{jt}H^{\mathcal E}_{jt}$, and dividing by their pay gives
\begin{equation}
\mathrm{MRP}_{jt}=\mu_{jt}\,w_{jt},
\qquad
w_{jt}\equiv\frac{\sum_{i\in\mathcal E_{jt}}\mathcal P_{ijt}}{H^{\mathcal E}_{jt}}.
\label{eq:app_misalloc_identity}
\end{equation}
Working owners are in $H_{jt}$ but not in $H^{\mathcal E}_{jt}$. They raise the firm's output and lower its marginal product like any worker, while the firm markdown and pay rate are computed on the payroll alone. In the counterfactual, owners' effective labor moves with the firm's and is valued at the firm's pay rate. With perfect substitutes, $\nu^{\mathrm{in}}=1$, the weight $\partial H_{jt}/\partial L_{jtg}$ is the constant $a_{sg}$ (Appendix~\ref{app:nu_one}).

\paragraph{The persistent wedge} We first cap each firm-year's log markdown at the 1st and 99th percentiles of its sector-year. The cap affects only how we measure the persistent part; it leaves the observed allocation, markdowns, pay rates and marginal products unchanged. Let $d_{jt}$ be the capped log markdown minus its sector-year mean, and $\pi_j$ the firm's average of $d_{jt}$ over its years.\footnote{This $\pi_j$ is a firm-level object, unrelated to the worker's share of layer effective labor, $\pi_{ijt}$, of Section~\ref{sec:theory_claims}.} We measure the persistent variance $V^{p}_{s}$ in sector $s$ as the covariance across firms between a firm's average in odd years and its average in even years, so noise that is independent across years does not enter it. The transitory variance $V^{e}_{s}$ is the variance of $d_{jt}$ around the firm's own average. About three-quarters of the dispersion of firm markdowns is persistent: the persistent share, $V^{p}_s/(V^{p}_s+V^{e}_s)$, is 0.80, 0.72, 0.80 and 0.74 in manufacturing, construction, wholesale and retail, and logistics (the sector order used throughout).

A firm observed for only a few years has a noisy average, so we shrink $\pi_j$ toward zero by its reliability:
\begin{equation}
\hat\pi_j=r_j\,\pi_j,
\qquad
r_j=\frac{V^{p}_s}{V^{p}_s+V^{e}_s/T_j},
\label{eq:app_misalloc_shrink}
\end{equation}
where $T_j$ is the firm's number of years; the mean reliability by sector is 0.95, 0.89, 0.94 and 0.91. The counterfactual markdown is given by
\begin{equation}
\mathrm{MRP}^{*}_{jt}\propto\mu^{*}_{jt}\,w_{jt},
\qquad
\log\mu^{*}_{jt}=\log\mu_{jt}-\big(1-\sqrt{1-s}\,\big)\,\hat\pi_{j},
\label{eq:misalloc_cf}
\end{equation}
which leaves the transitory part of the markdown in place and multiplies the persistent part by $\sqrt{1-s}$, so that the persistent variance falls by the share $s$. Removing 10, 20 and 40 percent of the persistent variance scales each firm's persistent log markdown down by 5.1, 10.6 and 22.5 percent. At $s=10$ percent, for example, a firm whose persistent log markdown is 0.30 above its sector mean moves to 0.285. The exercises that remove pay-rate differences, or all marginal-product differences, apply the same steps to $\log w_{jt}$ or to $\log\mathrm{MRP}_{jt}$, each capped separately.

Expected value added averages a firm's earlier years (Section~\ref{sec:measurement_va}), so neighboring years share information. Measured from covariances three to five years apart, the persistent shares are 0.74, 0.58, 0.70 and 0.69, and the output gains are nearly the same (Table~\ref{tab:misallocation_robustness}).

\paragraph{The new allocation} Within each sector-year, we scale firm $j$'s effective labor by $x_{jt}$, holding fixed total effective labor and each firm's capital, productivity, layer mix and pay rate. Because $H_{jt}$ has constant returns in the layers, scaling every layer by $x_{jt}$ scales $H_{jt}$ by $x_{jt}$. By~\eqref{eq:pf} and~\eqref{eq:elasticities}, the share of labor in the bracket of $F_{jt}$ is $\theta_{L,jt}/\beta_s$, so value added becomes
\begin{equation}
Y_{jt}(x_{jt})=\hat Y_{jt}\Big[\Big(1-\frac{\theta_{L,jt}}{\beta_s}\Big)+\frac{\theta_{L,jt}}{\beta_s}\,x_{jt}^{\nu_s}\Big]^{\beta_s/\nu_s},
\label{eq:app_misalloc_y}
\end{equation}
and its marginal product is $\mathrm{MRP}_{jt}(x_{jt})=\theta_{L,jt}(x_{jt})\,Y_{jt}(x_{jt})/(x_{jt}H_{jt})$, with $\theta_{L,jt}(x_{jt})$ the labor elasticity at the new labor input. The new allocation solves, in each sector-year,
\begin{equation}
\mathrm{MRP}_{jt}(x_{jt})=\lambda_{st}\,\mu^{*}_{jt}\,w_{jt}\ \text{ for every firm},
\qquad
\sum_j x_{jt}H_{jt}=\sum_j H_{jt},
\label{eq:app_misalloc_cf}
\end{equation}
where the multiplier $\lambda_{st}$ keeps total effective labor at its observed level. The curvature $\nu_s$ is close to zero in every sector (between $-0.028$ and $0.083$; Table~\ref{tab:pf_technology_full}), so the Cobb--Douglas case gives the intuition. There, $x_{jt}\propto(\mu^{*}_{jt}/\mu_{jt})^{-1/(1-\theta_{L,jt})}$. With labor elasticities of 0.73 to 0.82, a firm's labor responds to its wedge with an elasticity between about 4 and 6: a firm whose markdown falls by 5 log points relative to other firms expands its labor by 19 to 28 log points. This is why the gains are large. We solve~\eqref{eq:app_misalloc_cf} exactly in every sector-year. The gain is $\sum_j Y_{jt}(x_{jt})/\sum_j\hat Y_{jt}-1$ in each sector-year, averaged across sector-years with value-added weights.

The normal approximation in panel B of Table~\ref{tab:misallocation} is the gain that would follow if log marginal products were normally distributed, $\exp(\tfrac12 k\,\Delta_{st})-1$, where $\Delta_{st}$ is the fall in the variance of the log marginal product, weighted by effective labor, and $k=\theta_L/(1-\theta_L)$. At the estimates, the value-added-weighted mean of $k$ is 3.6, 4.2, 4.7 and 2.7 by sector. The first row of panel B uses the estimated $k$ of each sector-year; the second keeps the same falls in variance and sets $k=2$.

\paragraph{Robustness} In Table~\ref{tab:misallocation_robustness}, dropping the cap, with the rest of the baseline unchanged, lets a small number of firm-years with extreme measured markdowns define their firms' persistent wedges, and the gains are larger: by about a quarter at $s=10$ percent and by about two thirds at 40 percent. Across sectors, wholesale and retail gains the most and construction the least. The bottom rows show where the gains come from. The 1 percent of firm-years whose value added grows most account for 87 to 94 percent of the net gain, and the 99th percentile of the labor scaling $x_{jt}$ rises from 1.29 to 2.82 as the share removed grows. The exact gains are 1.4 to 1.7 times the normal approximation, a ratio that rises with $s$, as expected if wedges have fatter tails than the normal.

\begin{table}[!htbp]
\caption{Sensitivity and concentration of the output gain}
\centering
\begingroup
\renewcommand{\arraystretch}{1}
\setlength{\tabcolsep}{5.5pt}
\begin{tabular*}{\textwidth}{@{\extracolsep{\fill}}lccc@{}}
\toprule
 & \multicolumn{3}{c}{Share of persistent variance removed}\\
\cmidrule(lr){2-4}
 & 10\% & 20\% & 40\%\\
\midrule
\multicolumn{4}{l}{\textit{A. Sensitivity to persistence and capping (value-added gain, \%)}}\\
Baseline & 4.7 & 10.0 & 23.6\\
Persistence from covariances three to five years apart & 4.6 & 9.9 & 23.2\\
Without capping log markdowns & 5.8 & 13.3 & 39.0\\
\midrule
\multicolumn{4}{l}{\textit{B. Value-added gain by sector (\%)}}\\
Manufacturing & 4.4 & 9.2 & 21.0\\
Construction & 3.9 & 8.3 & 19.3\\
Wholesale and retail & 5.2 & 11.3 & 27.0\\
Logistics & 5.0 & 10.8 & 26.3\\
\midrule
\multicolumn{4}{l}{\textit{C. Where the net gain comes from}}\\
Share of net gain from the top 1\% of firm-years (\%) & 87 & 89 & 94\\
99th percentile of effective labor after / before reallocation & 1.29 & 1.67 & 2.82\\
Exact gain / approximate gain & 1.41 & 1.48 & 1.65\\
\bottomrule
\end{tabular*}
\endgroup
\note[Notes]{Headline technology, expected value added, the sample of Table~\ref{tab:misallocation}. The baseline caps log markdowns at the 1st and 99th percentiles of the sector-year before measuring persistence, and measures persistence from the covariance of odd-year and even-year firm averages. The lag-based row measures the persistent variance as the mean covariance of $d_{jt}$ at lags of three to five years. Sector gains are value-added-weighted means over the sector's 19 years. The top 1 percent are the firm-years with the largest increase in value added, and their share is of the net gain. The 99th percentile of $x_{jt}$ is weighted by effective labor. The last row divides the exact gain by the normal approximation at the estimated labor elasticity (first row of panel B in Table~\ref{tab:misallocation}).}
\label{tab:misallocation_robustness}
\end{table}

\paragraph{Firm effects and workforce composition} To separate firm effects from workforce composition (Section~\ref{sec:misallocation_components}), we use the two-way decomposition of Section~\ref{sec:decomposition}. It writes the log markdown of a worker as the sum of a worker effect, a firm effect, year and age terms and a residual. Aggregating over the firm's payroll splits the log firm markdown into three parts,
\begin{equation}
\log\mu_{jt}=\psi_{M,j}+\chi_{jt}+\xi_{jt},
\qquad
\chi_{jt}=\frac{\sum_{i}\mathcal P_{ijt}\,\theta_{M,i}}{\sum_{i}\mathcal P_{ijt}},
\label{eq:app_misalloc_components}
\end{equation}
where $\psi_{M,j}$ is the firm effect, $\theta_{M,i}$ the worker effect, and the workforce composition $\chi_{jt}$ is the pay-weighted mean worker effect of the firm's workers in the year, over the workers on the payroll who have one. The remainder $\xi_{jt}$ collects four things: the year and age terms; the pay-weighted mean residual; the gap between the log of summed claims over summed pay and the pay-weighted mean of the workers' log markdowns; and the workers without a worker effect. The year term is common within a sector-year and drops out of deviations from sector-year means. Coverage is high: firms with a firm effect hold 99.6 percent of the effective labor in the exercise, and workers with a worker effect receive 94.5 percent of its pay.

Each part goes through the same steps as the log markdown: the cap at the 1st and 99th percentiles of the sector-year, deviations from the sector-year mean, and the firm's average over its years. Composition changes from year to year with the firm's workers, so we measure its persistent part and shrink it exactly as in~\eqref{eq:app_misalloc_shrink}. The firm effect is constant over the firm's years, so the odd-even comparison cannot detect its estimation error. Instead, we estimate the two-way model separately on two disjoint random halves of the workers, which gives each firm two independent estimates of its firm effect. Within a sector, their covariance across firms measures the variance of the true firm effects, and their squared difference measures the noise, which falls with the number of worker-years behind the estimate. We shrink each firm's effect toward zero by its reliability, the share of its variance that is signal given its number of worker-years; the mean reliability by sector is 0.92, 0.84, 0.89 and 0.92. Firms without a firm effect, and firm-years in which no worker has a worker effect, keep their observed wedge. The two exercises then remove a share $s$ of the persistent variance of the firm effect or of composition, holding the pay rate and the other parts fixed, and solve~\eqref{eq:app_misalloc_cf} as in the main exercise.

At 10 percent removal, compressing firm effects alone raises value added by 6.0 percent, while compressing workforce composition alone lowers it by 1.6 percent (Table~\ref{tab:misallocation_attribution}). Table~\ref{tab:misallocation_components} shows how the two components offset one another across firms.

\begin{table}[!htbp]
\caption{Output and labor reallocation from firm effects and workforce composition}
\centering
\begingroup
\renewcommand{\arraystretch}{1}
\setlength{\tabcolsep}{5.5pt}
\begin{tabular*}{\textwidth}{@{\extracolsep{\fill}}lccc@{}}
\toprule
 & \multicolumn{3}{c}{Share of persistent variance removed}\\
\cmidrule(lr){2-4}
 & 10\% & 20\% & 40\%\\
\midrule
\multicolumn{4}{l}{\textit{A. Gain in value added (\%)}}\\
Total firm markdown & 4.7 & 10.0 & 23.6\\
Firm effects alone & 6.0 & 12.9 & 30.1\\
Workforce composition alone & $-1.6$ & $-3.3$ & $-6.9$\\
\midrule
Main gain minus sum of separate gains (pp) & 0.3 & 0.4 & 0.3\\
\midrule
\multicolumn{4}{l}{\textit{B. Effective labor reallocated (\%)}}\\
Total firm markdown & 3.5 & 7.2 & 16.1\\
Firm effects alone & 4.4 & 9.2 & 20.2\\
Workforce composition alone & 1.9 & 3.9 & 8.3\\
\bottomrule
\end{tabular*}
\endgroup
\note[Notes]{Headline technology, expected value added, the sample of Table~\ref{tab:misallocation}. Each row removes a share of the persistent variance across firms of the stated part of the log firm markdown, holding the pay rate and the other parts fixed. Firm effects are those of the two-way decomposition of log markdowns in Section~\ref{sec:decomposition}, shrunk toward zero by their reliability across two disjoint random halves of the workers. Workforce composition is the pay-weighted mean worker effect of the firm's workers in the year, with its persistent part measured as in the main exercise. Firms without a firm effect, and firm-years without a worker with a worker effect, keep their observed wedge. The last row of panel A subtracts the two separate gains from the main gain before rounding. Each exercise solves for a new allocation, so the separate gains need not sum to the main gain. Labor reallocated is defined as in Table~\ref{tab:misallocation}.}
\label{tab:misallocation_attribution}
\end{table}

Table~\ref{tab:misallocation_components} splits the variance across firms of the persistent firm markdown, here the firm's unshrunk average, into the contributions of the three parts and their covariances. With firms equally weighted and weighted by effective labor, firm effects account for 140.9 and 151.5 percent of that variance, composition for 28.4 and 28.8 percent, and the remainder for 3.8 and 2.4 percent. Twice the covariance of firm effects and composition is $-68.5$ and $-85.4$ percent, and the covariances of the remainder with the other two parts add $-4.6$ and $2.7$ percent. Because of the negative covariance between firm effects and composition, the gain from removing firm effects alone exceeds the main gain in every sector, whereas the gain from composition alone is negative (Table~\ref{tab:misallocation_attribution}).

Errors in firm and worker effects estimated on the same workers are correlated. In panel C, the covariance is $-0.079$ when the firm effects and the worker effects behind composition come from the same half of the workers and $-0.039$ when they come from different halves. About half of it is shared estimation error.

\begin{table}[!htbp]
\caption{Firm effects and workforce composition: variance shares and coverage}
\centering
\begingroup
\renewcommand{\arraystretch}{1}
\setlength{\tabcolsep}{5.5pt}
\begin{tabular*}{\textwidth}{@{\extracolsep{\fill}}lcc@{}}
\toprule
 & Unweighted & Effective-labor-weighted\\
\midrule
\multicolumn{3}{l}{\textit{A. Contributions to persistent firm markdown variance (\%)}}\\
Firm effects & 140.9 & 151.5\\
Workforce composition & 28.4 & 28.8\\
Remainder & 3.8 & 2.4\\
Firm effects and composition, twice the covariance & $-68.5$ & $-85.4$\\
Firm effects and remainder, twice the covariance & $-1.0$ & 8.9\\
Composition and remainder, twice the covariance & $-3.6$ & $-6.2$\\
\midrule
Total variance (squared log units) & 0.167 & 0.131\\
\midrule
\multicolumn{3}{l}{\textit{B. Coverage (\%)}}\\
Effective labor in firms with a firm effect (\%) & \multicolumn{2}{c}{99.6}\\
Pay of workers with a worker effect (\%) & \multicolumn{2}{c}{94.5}\\
\midrule
\multicolumn{3}{l}{\textit{C. Firm--composition covariance across worker splits (squared log units)}}\\
Same half of workers & \multicolumn{2}{c}{$-0.0789$}\\
Other half of workers & \multicolumn{2}{c}{$-0.0385$}\\
\bottomrule
\end{tabular*}
\endgroup
\note[Notes]{Headline technology, expected value added, all four sectors. Panel A: the persistent firm markdown is the firm's average over its years of its capped log markdown in deviation from the sector-year mean; firm effects and composition are the firm's averages of the two parts in~\eqref{eq:app_misalloc_components}, capped and demeaned in the same way, without shrinkage; the remainder is the difference. Shares are of the variance across the 79,156 firms with all three parts; the weighted column weights each firm by its effective labor summed over its years. The last row of panel A reports the variance in squared log units. Panel B: shares of the effective labor and of the pay in the exercise. Panel C reports raw covariances in squared log units across firms between the firm effect estimated on one half of the workers and the composition built from the worker effects of the same half or of the other half, averaged over the two halves, for the 65,923 firms with workers in both halves.}
\label{tab:misallocation_components}
\end{table}

\paragraph{Who already works at firms that would expand?} Table~\ref{tab:misallocation_incidence} describes the workforce of the firms that expand, those whose labor scaling $x_{jt}$ exceeds one (Section~\ref{sec:misallocation_gains}). It assigns each worker-year the counterfactual of the worker's employer at $s=10$ percent. The exercise scales each firm's whole effective labor and does not move individual workers between employers. For each group of workers, it reports the group's share of effective labor, the share of the group's effective labor in expanding firms, and the mean change in the log markdown of the group's employers, under the main exercise and under the exercise on firm effects alone.

\begin{table}[!htbp]
\caption{Who already works at firms that would expand?}
\centering
\begingroup
\renewcommand{\arraystretch}{1}
\setlength{\tabcolsep}{5.5pt}
\begin{tabular*}{\textwidth}{@{\extracolsep{\fill}}lcccc@{}}
\toprule
 & \shortstack{Share of total\\effective labor} & \shortstack{Group's effective labor\\in expanding firms} & \multicolumn{2}{c}{\shortstack{Change in employer's\\log markdown}}\\
\cmidrule(lr){4-5}
Worker group & (\%) & (\%) & Main exercise & Firm effects alone\\
\midrule
All workers & 100.0 & 42.6 & 0.001 & 0.001\\
\midrule
\multicolumn{5}{l}{\textit{Worker markdown within sector-year}}\\
Lowest fifth & 18.2 & 12.4 & 0.016 & 0.018\\
Second fifth & 19.4 & 18.2 & 0.009 & 0.012\\
Middle fifth & 20.1 & 31.7 & 0.004 & 0.005\\
Fourth fifth & 20.8 & 55.7 & $-0.003$ & $-0.003$\\
Highest fifth & 21.5 & 87.5 & $-0.018$ & $-0.022$\\
\addlinespace
\multicolumn{5}{l}{\textit{Occupational layer}}\\
Service/manual workers & 32.6 & 39.4 & 0.002 & 0.005\\
Technicians \& clerks & 59.1 & 42.6 & 0.001 & 0.001\\
Managers \& professionals & 8.2 & 55.2 & $-0.005$ & $-0.010$\\
\addlinespace
\multicolumn{5}{l}{\textit{Gender}}\\
Men & 58.0 & 45.8 & $-0.000$ & $-0.002$\\
Women & 42.0 & 38.1 & 0.003 & 0.005\\
\addlinespace
\multicolumn{5}{l}{\textit{Education}}\\
Below secondary & 46.1 & 36.6 & 0.003 & 0.006\\
Secondary & 40.2 & 44.6 & $-0.000$ & 0.000\\
Tertiary & 13.7 & 56.6 & $-0.005$ & $-0.009$\\
\addlinespace
\multicolumn{5}{l}{\textit{Age}}\\
Under 30 & 18.4 & 41.9 & 0.001 & 0.002\\
30--49 & 58.3 & 43.4 & 0.001 & 0.001\\
50 and over & 23.2 & 41.2 & 0.001 & 0.002\\
\addlinespace
\multicolumn{5}{l}{\textit{Tenure}}\\
0--1 years & 18.5 & 40.0 & 0.002 & 0.004\\
2--5 years & 24.7 & 41.7 & 0.002 & 0.003\\
6 years or more & 56.8 & 43.8 & $-0.000$ & $-0.000$\\
\addlinespace
\multicolumn{5}{l}{\textit{Worker quality $q$}}\\
Quintile 1 & 14.7 & 37.9 & 0.003 & 0.004\\
Quintile 2 & 18.3 & 37.8 & 0.003 & 0.005\\
Quintile 3 & 20.2 & 40.5 & 0.002 & 0.003\\
Quintile 4 & 22.0 & 45.0 & $-0.000$ & $-0.000$\\
Quintile 5 & 24.8 & 48.4 & $-0.002$ & $-0.003$\\
\bottomrule
\end{tabular*}
\endgroup
\note[Notes]{Headline technology, expected value added, the sample of Table~\ref{tab:misallocation}, $s=10$ percent. Each worker-year takes its employer's counterfactual. Effective labor is the worker's efficiency units, quality $q$ times FTE units; all columns weight by it. The first column uses all effective labor as its denominator. The second uses the group's own effective labor and counts current employers with $x_{jt}>1$ in the main exercise. The last two columns are the mean change in the log markdown of the worker's employer, which with the pay rate fixed is also the change in the worker's log claim, under the main exercise and under the exercise on firm effects alone (Table~\ref{tab:misallocation_attribution}). Quintiles of worker quality $q$ and of the worker's markdown are taken within the sector-year.}
\label{tab:misallocation_incidence}
\end{table}

Before reallocation, firms that would expand already employ 42.6 percent of all effective labor. That share rises from 12.4 percent in the lowest worker-markdown fifth to 87.5 percent in the highest. Expanding firms also employ more educated workers, more workers in the top layer and more men. They hold 57 percent of the effective labor of workers with tertiary education, against 37 percent for those below secondary; 55 percent for managers and professionals, against 39 percent for service and manual workers; and 46 percent of men's effective labor, against 38 percent of women's. With pay rates fixed, the change in a firm's markdown is also the change in each of its workers' log claims. At the employers of the top worker-markdown fifth, markdowns fall by 0.018 in logs; the gradients by education, layer and skill point the same way, and the changes in markdowns are mostly larger under firm effects alone.

\paragraph{Workers' moves} Table~\ref{tab:misallocation_movers} reports how pay follows the firm part of the claim when workers change employer, the result cited in Section~\ref{sec:theories_search}. A move is the same worker at a different firm in two consecutive years. For the third and fifth year, the sample keeps the movers who stay at the new firm throughout, so the number of moves falls with the horizon. Panel A gives the mean changes, net of stayers in the same sector, layer and year, and the shares of moves to a firm with a higher persistent markdown or marginal product. Panel B gives the pass-through of the firm part to pay for all moves and for two subsamples. One keeps the moves that reach the fifth year, so that the sample is the same at every horizon. The other drops moves in which the admission date at the new firm is before the move, which are likely transfers or changes of firm identifier. Following the same moves at all three horizons gives pass-through estimates of 0.092 in year one and 0.123 in year five. Excluding moves that preserve tenure gives 0.107 and 0.132. Panel C reports first-year estimates of 0.077 for women and 0.115 for men, and panel D the shares of moves to a firm with a higher persistent markdown for the same groups.

\begin{table}[!htbp]
\caption{Workers' moves: the firm part of the claim and pay}
\centering
\begingroup
\renewcommand{\arraystretch}{1}
\setlength{\tabcolsep}{5.5pt}
\begin{tabular*}{\textwidth}{@{\extracolsep{\fill}}lccc@{}}
\toprule
 & \multicolumn{3}{c}{Year at the new firm} \\
\cmidrule(l){2-4}
 & First & Third & Fifth \\
\midrule
\multicolumn{4}{@{}l}{\emph{A. Moves and changes relative to stayers}} \\[2pt]
\quad Moves (number) & 620{,}152 & 219{,}612 & 115{,}020\\
\quad Firm part of the claim (log points) & 4.8 & 9.5 & 11.6\\
\quad Measured worker quality (log points) & $-10.1$ & 5.6 & 5.0\\
\quad Pay (log points) & $-1.7$ & 3.1 & 5.0\\
\quad Moves to a firm with a higher persistent markdown (\%) & 50.8 & 52.2 & 53.1\\
\quad Moves to a firm with a higher persistent marginal product (\%) & 52.7 & 54.7 & 55.8\\
\addlinespace
\multicolumn{4}{@{}l}{\emph{B. Elasticity of pay with respect to the firm part of the claim}} \\[2pt]
\quad All moves & 0.102 & 0.116 & 0.123\\
\quad & (0.004) & (0.003) & (0.004)\\
\quad Same moves observed at every horizon & 0.092 & 0.114 & 0.123\\
\quad & (0.004) & (0.004) & (0.004)\\
\quad Excluding moves that preserve tenure & 0.107 & 0.127 & 0.132\\
\quad & (0.004) & (0.003) & (0.004)\\
\addlinespace
\multicolumn{4}{@{}l}{\emph{C. Pay elasticity by mover group}} \\[2pt]
\multicolumn{4}{l}{\textit{Sex}}\\
\quad Men & 0.115 & 0.129 & 0.133\\
\quad Women & 0.077 & 0.090 & 0.100\\
\multicolumn{4}{l}{\textit{Age at the old firm}}\\
\quad Under 30 & 0.095 & 0.118 & 0.134\\
\quad 30--49 & 0.108 & 0.116 & 0.114\\
\quad 50 or more & 0.095 & 0.097 & 0.102\\
\multicolumn{4}{l}{\textit{Tenure at the old firm}}\\
\quad 0--1 years & 0.104 & 0.127 & 0.138\\
\quad 2--5 years & 0.102 & 0.115 & 0.122\\
\quad 6 years or more & 0.095 & 0.098 & 0.104\\
\addlinespace
\multicolumn{4}{@{}l}{\emph{D. Moves to a firm with a higher persistent markdown, by mover group (\%)}} \\[2pt]
\multicolumn{4}{l}{\textit{Sex}}\\
\quad Men & 51.1 & 53.1 & 53.8\\
\quad Women & 50.4 & 50.7 & 51.8\\
\multicolumn{4}{l}{\textit{Age at the old firm}}\\
\quad Under 30 & 50.9 & 52.9 & 54.3\\
\quad 30--49 & 50.8 & 52.2 & 52.9\\
\quad 50 or more & 50.7 & 49.8 & 49.9\\
\multicolumn{4}{l}{\textit{Tenure at the old firm}}\\
\quad 0--1 years & 50.6 & 51.9 & 52.6\\
\quad 2--5 years & 51.3 & 52.6 & 53.3\\
\quad 6 years or more & 50.9 & 52.5 & 53.6\\
\bottomrule
\end{tabular*}
\endgroup
\note[Notes]{Expected claims. Pay and claims are measured per FTE. Changes run from the last year at the old firm to the first, third or fifth year at the new firm, net of the mean change of workers who stay at their firm in the same sector, occupational layer and year. The firm part is the log claim per efficiency unit of the firm-year-layer cell; measured quality is the log of the worker's efficiency units per FTE. A firm's persistent markdown is the time mean of its sector-year demeaned log markdown, and its persistent marginal product the time mean of its sector-year demeaned log claim per efficiency unit. Pass-through is the least-squares slope of the pay change on the change in the firm part; standard errors, clustered by new firm, in parentheses. Panel B compares all moves, the common fifth-year sample and moves that do not preserve tenure. Panels C and D use all moves and measure age and tenure at the old firm.}
\label{tab:misallocation_movers}
\end{table}

Table~\ref{tab:mover_accounting} separates the change in pay per FTE from the change in measured quality, and values the moves. Panel A follows the same movers across horizons, and panels B and C use the moves available at each horizon. On the same observations and with the same stayer adjustment, the slope for pay per efficiency unit equals the slope for pay per FTE minus the slope for measured quality. The latter is $-0.019$ in year one and $-0.006$ in year five: moves to firms with a larger firm part come with slightly larger falls in measured quality.

Panel D values each move at both employers' marginal products in the year before entry. For a worker who moves from firm $o$ to firm $d$ in year $t$, the first-order change is $h_{i,t-1}(r_{d,g,t-1}-r_{o,g,t-1})$, where $h$ is the worker's FTE at the old firm times measured quality, and $r$ is the expected claim per efficiency unit for layer $g$. Both rates are available for 295,427 of the 328,947 moves within sector and layer. These moves account for 48.2 percent of all movers' origin efficiency units. The finite change evaluates each firm's production function at its labor input after the origin year's incoming and outgoing movers, holding capital and implied productivity fixed. The finite change gives 317.4 million euros, against 534.0 million at the initial marginal products. The denominator for both calculations is 606.1 billion euros of expected value added pooled across all panel firms in 2005--2022. The pay-group contributions in Table~\ref{tab:mover_pay_groups} add up at initial marginal products. Under the finite change, the value of one move also depends on the other workers entering and leaving the same firms.

\begin{table}[!htbp]
\caption{Pay adjustment and the value of observed moves}
\centering
\begin{tabular*}{\textwidth}{@{\extracolsep{\fill}}lccc@{}}
\toprule
Year at the new firm & First & Third & Fifth\\
\midrule
\multicolumn{4}{l}{\textit{A. Mean changes for the same moves at all horizons (log points)}}\\
Firm part of claim & $10.8$ & $11.6$ & $11.6$\\
Measured quality per FTE & $-12.5$ & $4.6$ & $5.0$\\
Pay per FTE & $-0.6$ & $2.9$ & $5.0$\\
\midrule
\multicolumn{4}{l}{\textit{B. Slopes on the change in the firm part, all moves}}\\
Pay per FTE & $0.102$ ($0.004$) & $0.116$ ($0.003$) & $0.123$ ($0.004$)\\
Measured quality per FTE & $-0.019$ ($0.003$) & $-0.008$ ($0.002$) & $-0.006$ ($0.002$)\\
Pay per efficiency unit & $0.121$ ($0.004$) & $0.125$ ($0.003$) & $0.130$ ($0.004$)\\
Moves & 620,152 & 219,612 & 115,020\\
\midrule
\multicolumn{4}{l}{\textit{C. Slopes for moves within sector and occupational layer}}\\
Pay per FTE & $0.091$ ($0.004$) & $0.103$ ($0.005$) & $0.109$ ($0.005$)\\
Measured quality per FTE & $-0.004$ ($0.003$) & $-0.000$ ($0.003$) & $-0.001$ ($0.003$)\\
Pay per efficiency unit & $0.095$ ($0.004$) & $0.103$ ($0.005$) & $0.110$ ($0.005$)\\
Moves & 328,947 & 111,683 & 56,164\\
\midrule
\multicolumn{4}{l}{\textit{D. Value of entry moves at pre-move marginal products}}\\
 & Positive & Negative & Net\\
Contribution (\% of expected value added) & $0.271$ & $-0.183$ & $0.088$\\
\bottomrule
\end{tabular*}
\note[Notes]{Panel A follows the same 115,020 moves. In panels B and C the regressor is the change in the firm-year-layer claim per efficiency unit. Outcomes are changes in logs net of stayers. Standard errors in parentheses are clustered by destination firm. Panel C requires the same sector and layer in the last year at the old firm, the first year at the new firm and the year shown. Panel D values covered moves once, at entry, using both employers' rates in the preceding year. Its denominator includes all panel firms in the base years.}
\label{tab:mover_accounting}
\end{table}

\paragraph{Pay growth and the value of moves} Table~\ref{tab:mover_pay_groups} in Section~\ref{sec:misallocation_incidence} splits the moves of panel D by two directions: whether the destination's marginal product is higher or lower than the origin's, and whether the mover's pay per FTE grows faster or more slowly than that of stayers in the same sector, layer and year. Of the 620,152 changes of employer between consecutive Octobers, 295,427 are covered. If the two directions were independent, their observed frequencies would imply that 50.1 percent of moves go in opposite directions; the observed share is 46.5 percent. Movers whose pay grows more slowly than stayers' account for 41.0 percent of the gross gains, but losses on their other moves offset about nine tenths of those gains. Of the 534.0 million euros in net gains, 471.3 million, or 88.3 percent, comes from moves on which pay grows faster than for stayers.

\phantomsection\label{app:mover_prices}\paragraph{Valuing the same moves with different years of accounts} With realized value added, moves on which pay grows faster than for stayers account for 80.3 percent of the net first-order gain, compared with 88.3 percent using expected value added. We also re-estimate each employer's expected value added from either the third and fourth years before the origin year (the earlier accounts) or the first and second (the later accounts). This changes only the firm's own level in the forecast of expected value added (Section~\ref{sec:measurement_va}), holding its current inputs and the technology fixed. On the 179,914 moves with both histories, the faster group's share is 88.7 percent at baseline, 89.3 percent using the earlier accounts and 85.3 percent using the later ones. Using historical layer marginal products themselves, so that inputs also vary, gives 89.8 and 88.4 percent on 174,983 moves (89.6 percent at baseline).

Classifying moves using the earlier accounts and then valuing each group using the later accounts preserves both opposing flows. Moves to a higher marginal product on which pay grew more slowly contribute $+380.5$ million euros. Moves to a lower marginal product on which pay grew faster contribute $-279.1$ million. Reversing the windows gives $+376.8$ million and $-283.9$ million. The two windows give different productive directions for 18.0 percent of individual moves (19.7 percent using historical layer marginal products).

\paragraph{Other measures of pay and productivity} Ranking moves by the change in the average pay of the two employers, which excludes the mover, instead of by the mover's own pay, reverses the direction of relative pay growth on 35.7 percent of the 295,423 moves with both measures. Keeping the mover's own pay, pay growth and productivity go in opposite directions on 46.5 percent of moves when productivity is the marginal product, 46.3 percent when it is expected value added per payroll FTE, and 45.9 percent when it is firm TFP. These alternatives change only the direction of a move; the euro amounts and the finite output gain use the estimated production function.

\paragraph{Layers} Because the layers are imperfect substitutes, with the estimated inner curvature $\nu^{\mathrm{in}}=0.880$ (standard error 0.013, elasticity of substitution 8.35), each layer of a firm has its own marginal product per efficiency unit, $\theta_{jtg}\hat Y_{jt}/L_{jtg}$, and its own markdown. The main exercise moves each firm's effective labor as a whole, with its mix of layers unchanged. Panel C of Table~\ref{tab:misallocation} instead moves each layer's labor separately, holding each layer's sector-year total fixed (layers absent from a firm stay absent). Its first row removes the same persistent firm markdown in every layer of the firm. The second keeps the firm markdown in place and removes the persistent part of the gap between each layer's log markdown and the firm's, measured with the same cap, odd-even persistence and shrinkage by sector and layer. It leaves out firm-years with only one layer on the payroll, where the gap is zero by construction (3.9 percent of labor); layers made up only of working owners take the firm's wedge in the first row and none in the second. The third row combines the first and second.

Holding each layer's total fixed lowers the gain across firms only from 4.7 to 4.6 percent at $s=10$ percent, because the layers are close substitutes and small changes in their relative marginal products absorb the constraint. Removing the layer gaps adds 0.4 percent, and both together result in 5.1 percent; Section~\ref{sec:misallocation_within} explains why the within-firm gain is small. Appendix~\ref{app:nu_one} reports the exercise with the layers as perfect substitutes.
\FloatBarrier
\section{Models of labor market power: additional evidence}
\label{app:theories}

The tables for Section~\ref{sec:theories} report results with expected claims and, where the claim concept matters, with realized claims. The two concepts differ by the log ratio of realized to expected value added, which is constant within the firm-year, so they can differ only in comparisons across firms and over time.

\subsection{Across firms: concentration, pass-through and amenities}
\label{app:share_bias}

Table~\ref{tab:closing_market_power_full} applies four published parameter sets to the same Portuguese payroll shares. The BHM parameters generate 40.3 percent of observed markdown variance across hiring cohorts, compared with 1.4--11.1 percent under the other parameter sets. Across worker-years, BHM predicts 21.2 percent of observed markdown variance using expected claims and 17.9 percent using realized claims.

\begin{figure}[!htbp]
\caption{Predicted markdowns and the fitted gradient by firm payroll share}
\centering
\includegraphics[width=.77\textwidth]{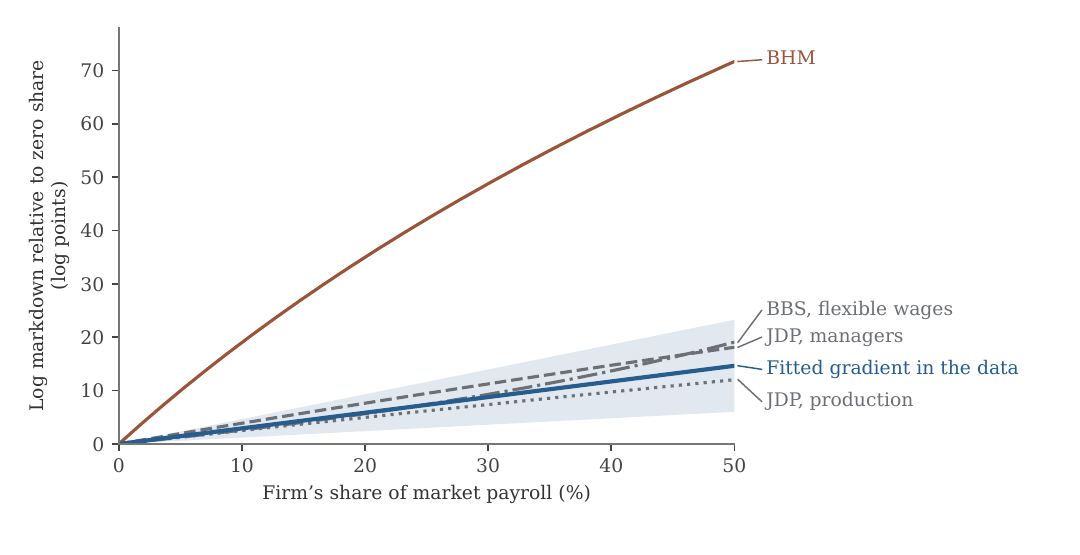}
\note[Notes]{Each model curve shows the predicted log markdown relative to its value at zero payroll share, using the parameters in Table~\ref{tab:closing_market_power_full}. BHM denotes Berger, Herkenhoff and Mongey, JDP denotes J\'a\~nez and Delgado-Prieto, and BBS denotes Bard\'oczy, Bornstein and Salgado. The blue line shows the fitted gradient for all firms using expected claims (slope 0.296). Shading gives its 95 percent confidence interval. Payroll shares are measured within region (NUTS2) and three-digit industry.}
\label{fig:section6_across_firms}
\end{figure}

Figure~\ref{fig:section6_across_firms} shows what the gradients imply at a 10 percent payroll share. Relative to zero share, BHM predicts a markdown increase of 19.0 log points. The fitted increase in the data is 2.9 log points, close to the 2.5--3.9 log points predicted by the other three calibrations. The BHM slope is 2.10 at zero share and 1.28 in a regression of predicted log markdowns on observed shares, compared with an observed markdown slope of 0.293. Panel B of Table~\ref{tab:closing_market_power_full} shows that claims rise faster than markdowns with payroll share. Among firms where all eligible workers earn above the minimum wage, the claim slope is 1.381 and the markdown slope is 0.580, implying a pay slope of about 0.80.

\begin{table}[!htbp]
\caption{Concentration model parameters, predicted markdown dispersion and observed slopes}
\centering
\begingroup
\setlength{\tabcolsep}{4pt}
\begin{tabular*}{\textwidth}{@{\extracolsep{\fill}}lcccccc@{}}
\toprule
\multicolumn{7}{l}{\textit{A. Published parameters and predicted markdown dispersion}}\\
 & \multicolumn{2}{c}{Parameters} & \multicolumn{3}{c}{\shortstack{Predicted variance as \%\\of observed variance}} & Local slope\\
\cmidrule(lr){2-3}\cmidrule(lr){4-6}
Model & $\eta$ & $\theta$ & \shortstack{Worker\\expected} & \shortstack{Worker\\realized} & \shortstack{Cohort\\expected} & at zero share\\
\midrule
Berger, Herkenhoff and Mongey & 10.85 & 0.42 & 21.2 & 17.9 & 40.3 & 2.10\\
J\'a\~nez and Delgado-Prieto, production & 7.82 & 2.40 & 0.7 & 0.6 & 1.4 & 0.26\\
J\'a\~nez and Delgado-Prieto, managers & 2.32 & 1.00 & 1.6 & 1.3 & 3.0 & 0.40\\
Bard\'oczy, Bornstein and Salgado & 2.50 & 0.38 & 5.5 & 4.7 & 11.1 & 0.24\\
\midrule
\multicolumn{7}{l}{\textit{B. Observed slopes of log markdown and log claim on firm payroll share}}\\
Sample & \multicolumn{2}{c}{Log markdown} & \multicolumn{2}{c}{Log claim} & \multicolumn{2}{c}{Firm-years}\\
\cmidrule(lr){2-3}\cmidrule(lr){4-5}\cmidrule(lr){6-7}
All firms & \multicolumn{2}{c}{$0.293^{***}$} & \multicolumn{2}{c}{$0.767^{***}$} & \multicolumn{2}{c}{660,544}\\
 & \multicolumn{2}{c}{$(0.088)$} & \multicolumn{2}{c}{$(0.191)$} & \multicolumn{2}{c}{}\\
Known minimum-wage status & \multicolumn{2}{c}{$0.247^{**}$} & \multicolumn{2}{c}{$0.596^{***}$} & \multicolumn{2}{c}{510,461}\\
 & \multicolumn{2}{c}{$(0.104)$} & \multicolumn{2}{c}{$(0.230)$} & \multicolumn{2}{c}{}\\
All eligible workers above minimum & \multicolumn{2}{c}{$0.580^{***}$} & \multicolumn{2}{c}{$1.381^{***}$} & \multicolumn{2}{c}{201,826}\\
 & \multicolumn{2}{c}{$(0.079)$} & \multicolumn{2}{c}{$(0.123)$} & \multicolumn{2}{c}{}\\
\bottomrule
\end{tabular*}
\endgroup
\note[Notes]{Payroll share $s$ is measured within region (NUTS2) and three-digit industry. The parameters $\eta$ and $\theta$ govern substitution within and between markets, respectively. With $\mu=1+1/\varepsilon$, the first three rows use Cournot conduct, $1/\varepsilon=(1-s)/\eta+s/\theta$. The last uses Bertrand conduct with flexible wages, $\varepsilon=(1-s)\eta+s\theta$. The local slope is $d\ln\mu/ds$ at $s=0$. Worker-level percentages pool annual variances using worker-year counts (2005--2023). Cohorts are defined by firm and year of entry as in Table~\ref{tab:closing_four_blocks}. Panel B uses expected claims and worker-weighted firm-year means, with sector-year effects. The full sample covers 2005--2023 and both minimum-wage samples cover 2010--2023. Parentheses give firm-clustered standard errors conditional on the production estimates. $^{*}p<0.10$, $^{**}p<0.05$, $^{***}p<0.01$.
}
\label{tab:closing_market_power_full}
\end{table}

A pay premium can raise a firm's payroll share and lower its markdown at the same time. Table~\ref{tab:closing_share_bias} checks how much the choice of share measure matters. Replacing payroll shares with employment shares, or instrumenting payroll shares, gives expected-claim slopes of 0.266--0.281, close to the baseline of 0.293. BHM predicts 1.28--1.29 under the same specifications. Restricting the sample to firms where every eligible worker earns at least 5 percent above the minimum gives an observed slope of 0.569, compared with the BHM prediction of 1.26.\footnote{Municipality markets and sectoral wage floors were not available for these checks.}

With realized claims, the within-firm slope over five years is $-0.420$ (standard error 0.103). A pay rise itself raises payroll share and lowers the markdown.

\begin{table}[!htbp]
\caption{Observed and BHM-predicted markdown slopes across market-share specifications}
\centering
\begingroup
\setlength{\tabcolsep}{4pt}
\begin{tabular*}{\textwidth}{@{\extracolsep{\fill}}lcccc@{}}
\toprule
 & \multicolumn{2}{c}{Observed markdown slope} & BHM & \\
\cmidrule(lr){2-3}
Specification & Expected & Realized & prediction & Observations\\
\midrule
\multicolumn{5}{l}{\textit{A. Payroll share and minimum-wage coverage}}\\
All firms & $0.293^{***}$ & $0.247^{***}$ & 1.28 & 660,544\\
 & $(0.088)$ & $(0.090)$ &  & \\
Known minimum-wage status & $0.247^{**}$ & $0.209^{**}$ & 1.33 & 510,461\\
 & $(0.104)$ & $(0.099)$ &  & \\
All eligible workers above minimum & $0.580^{***}$ & $0.552^{***}$ & 1.29 & 201,826\\
 & $(0.079)$ & $(0.088)$ &  & \\
All eligible workers at least 5\% above minimum & $0.569^{***}$ & $0.555^{***}$ & 1.26 & 132,731\\
 & $(0.092)$ & $(0.104)$ &  & \\
\midrule
\multicolumn{5}{l}{\textit{B. Alternative share measures and instruments}}\\
Headcount share & $0.274^{***}$ & $0.229^{**}$ & 1.29 & 660,544\\
 & $(0.091)$ & $(0.092)$ &  & \\
Full-time-equivalent share & $0.279^{***}$ & $0.231^{**}$ & 1.29 & 660,544\\
 & $(0.092)$ & $(0.094)$ &  & \\
Payroll share instrumented by its two-year lag & $0.281^{***}$ & $0.222^{**}$ & 1.28 & 480,444\\
 & $(0.094)$ & $(0.092)$ &  & \\
Payroll share instrumented by headcount share & $0.266^{***}$ & $0.222^{**}$ & 1.28 & 660,544\\
 & $(0.087)$ & $(0.089)$ &  & \\
Payroll share instrumented by FTE share & $0.268^{***}$ & $0.223^{**}$ & 1.28 & 660,544\\
 & $(0.088)$ & $(0.089)$ &  & \\
\midrule
\multicolumn{5}{l}{\textit{C. Within-firm changes and rival exits}}\\
Five-year changes, firm effects & --- & $-0.420^{***}$ & 1.19 & 322,383\\
 &  & $(0.103)$ &  & \\
Payroll share instrumented by rival exits & $-0.326$ & $-0.328$ & 0.95 & 910,176\\
 & $(0.327)$ & $(0.397)$ &  & \\
\quad Excluding firms that hired from exiting rivals & $-0.170$ & $-0.065$ & 0.93 & 910,118\\
 & $(0.319)$ & $(0.315)$ &  & \\
\bottomrule
\end{tabular*}
\endgroup
\note[Notes]{Each observed coefficient relates the firm-year mean log markdown to market share, with sector-year effects and worker weights. Markets are regions (NUTS2) by three-digit industry, using full QP totals. The BHM column applies the same specification, sample, shares and instrument (where applicable) to predicted log markdowns. Minimum-wage rows cover 2010--2023. Five-year changes use realized claims only. For rival exits the count is stacked event observations. The instrument is the share gain from rival closures (first stage 0.678, $F=21.2$). Parentheses give firm-clustered standard errors conditional on the production estimates. $^{*}p<0.10$, $^{**}p<0.05$, $^{***}p<0.01$.
}
\label{tab:closing_share_bias}
\end{table}

\paragraph{Pass-through} Holding workforce composition fixed through the firm components, a 10-log-point higher claim component is associated with a 2.4-log-point higher pay component (Table~\ref{tab:closing_passthrough}). Using firm-year means, which also reflect differences in workforce composition, the pay elasticity is 0.387 with expected claims and 0.333 with realized claims.

\begin{table}[!htbp]
\caption{Pass-through of firm claims to pay}
\centering
\begingroup
\setlength{\tabcolsep}{5pt}
\begin{tabular*}{\textwidth}{@{\extracolsep{\fill}}llcc@{}}
\toprule
Pay regressed on claim & Claim measure & Pay elasticity & Firm-years\\
\midrule
Firm components & Expected & $0.242^{***}$ & 648,062\\
 & & $(0.007)$ & \\
Firm-year means & Expected & $0.387^{***}$ & 660,544\\
 & & $(0.008)$ & \\
Firm-year means & Realized & $0.333^{***}$ & 660,544\\
 & & $(0.007)$ & \\
\bottomrule
\end{tabular*}
\endgroup
\note[Notes]{Each regression uses one observation per firm-year, worker weights and sector-year effects. The first row uses the plug-in firm components of log pay and expected log claim from Section~\ref{sec:decomposition}, holding workforce composition fixed. Firm-year means also reflect workforce composition. Parentheses give firm-clustered standard errors conditional on the production estimates. $^{*}p<0.10$, $^{**}p<0.05$, $^{***}p<0.01$.
}
\label{tab:closing_passthrough}
\end{table}

\paragraph{Other firm correlates} Firms with more capital per worker have higher markdowns under either claim measure (Table~\ref{tab:closing_firm_correlates}). For log sales over materials, the slope is $-0.004$ with expected claims and 0.104 with realized claims, which incorporate current value added. Higher markdowns also predict faster employment growth in the following year, both across firms and within the same firm over time.

\begin{table}[!htbp]
\caption{Firm characteristics, markdowns and subsequent employment growth}
\centering
\begingroup
\setlength{\tabcolsep}{5pt}
\begin{tabular*}{\textwidth}{@{\extracolsep{\fill}}lcc@{}}
\toprule
 & Expected claims & Realized claims\\
\midrule
\multicolumn{3}{l}{\textit{A. Outcome: log markdown}}\\
Log capital per worker & $0.113^{***}$ & $0.118^{***}$\\
 & $(0.004)$ & $(0.005)$\\
Log sales over materials & $-0.004$ & $0.104^{***}$\\
 & $(0.007)$ & $(0.007)$\\
Log employment & $0.018^{***}$ & $0.027^{***}$\\
 & $(0.005)$ & $(0.005)$\\
Firm-years & \multicolumn{2}{c}{660,139}\\
\midrule
\multicolumn{3}{l}{\textit{B. Outcome: next-year employment growth}}\\
Log markdown, across firms & $0.028^{***}$ & $0.048^{***}$\\
 & $(0.003)$ & $(0.006)$\\
Log markdown, within firms & $0.092^{***}$ & $0.080^{***}$\\
 & $(0.007)$ & $(0.013)$\\
Firm-years & \multicolumn{2}{c}{549,586}\\
\bottomrule
\end{tabular*}
\endgroup
\note[Notes]{Regressions use one observation per firm-year, worker weights and sector-year effects. Panel A enters all three characteristics jointly and adds industry effects. Panel B requires employment in the following year. The within-firm regression adds firm effects. Employment and growth use full-time equivalents in the production panel. Parentheses give firm-clustered standard errors conditional on the production estimates. $^{*}p<0.10$, $^{**}p<0.05$, $^{***}p<0.01$.
}
\label{tab:closing_firm_correlates}
\end{table}

\phantomsection\label{app:amenities}
\paragraph{Employer desirability} Among all firms, the claim component and size leave 13.2 percent of the within-sector variance of firm markdown components unexplained (Table~\ref{tab:amenity_firm_margin}, panel A). Desirability accounts for 3.1 percent of that remainder, equivalent to 0.41 percent of total variance. On firms observed in both worker halves, the corresponding total shares are 0.60 percent by OLS and 0.56 percent by IV. At a given claim and size, more desirable firms pay more and have smaller markdowns. The desirability measure includes pay, so these estimates describe overall revealed preference.

\begin{table}[!htbp]
\caption{Employer desirability and the dispersion of firm markdowns}
\centering
\begingroup
\setlength{\tabcolsep}{5.5pt}
\begin{tabular*}{\textwidth}{@{\extracolsep{\fill}}lccc@{}}
\toprule
 & (1) OLS & (2) OLS & (3) IV\\
 & All firms & Both halves & Both halves\\
\midrule
\multicolumn{4}{l}{\textit{A. Within-sector variance of the firm markdown component (\%)}}\\
Total variance left after claim and size & 13.2 & 12.9 & 12.9\\
Desirability share of the remainder & 3.1 & 4.7 & 4.3\\
Desirability share of total variance & 0.41 & 0.60 & 0.56\\
\midrule
\multicolumn{4}{l}{\textit{B. Firm markdown component}}\\
Desirability, controlling for &  &  & \\
\quad No controls & $0.154^{***}$ & $0.178^{***}$ & $0.170^{***}$\\
 & $(0.014)$ & $(0.017)$ & $(0.017)$\\
\quad Size & $0.158^{***}$ & $0.177^{***}$ & $0.175^{***}$\\
 & $(0.014)$ & $(0.017)$ & $(0.017)$\\
\quad Claim component & $-0.037^{***}$ & $-0.048^{***}$ & $-0.046^{***}$\\
 & $(0.004)$ & $(0.005)$ & $(0.005)$\\
\quad Claim component and size & $-0.037^{***}$ & $-0.048^{***}$ & $-0.045^{***}$\\
 & $(0.004)$ & $(0.004)$ & $(0.004)$\\
Size, with claim component & $0.000$ & $0.003$ & $0.001$\\
 & $(0.005)$ & $(0.005)$ & $(0.005)$\\
\midrule
\multicolumn{4}{l}{\textit{C. Firm pay component}}\\
Desirability, controlling for &  &  & \\
\quad No controls & $0.091^{***}$ & $0.108^{***}$ & $0.103^{***}$\\
 & $(0.006)$ & $(0.007)$ & $(0.007)$\\
\quad Size & $0.092^{***}$ & $0.107^{***}$ & $0.104^{***}$\\
 & $(0.006)$ & $(0.007)$ & $(0.007)$\\
\midrule
Firms & 40,572 & 29,628 & 29,628\\
Worker-years & 17,707,057 & 16,350,674 & 16,350,674\\
Split-half correlation & --- & 0.866 & 0.866\\
First-stage $F$ & --- & --- & 8,044\\
\bottomrule
\end{tabular*}
\endgroup
\note[Notes]{Firms are weighted by production worker-years. Desirability is measured from worker flows and scaled in standard deviations. All specifications include sector effects. Column (2) uses firms observed in both random halves of the workers. Column (3) instruments desirability in one half with the other, scaling both by the standard deviation of their common component. Panel A uses the partial $R^2$ in the residual after claim and size (split-sample corrected in column 3). Size is log worker-years per year present. Holding the firm claim component fixed, the pay slopes equal the negatives of the markdown slopes because $\psi_M=\psi_C-\psi_P$. Robust standard errors in parentheses condition on the production and firm component estimates. $^{*}p<0.10$, $^{**}p<0.05$, $^{***}p<0.01$.
 Conditioning on claims absorbs costly amenities that move with firm productivity. Perks that workers pay for one for one through lower cash pay leave desirability unchanged, so the measure does not register them.}
\label{tab:amenity_firm_margin}
\end{table}

\subsection{Within firms: contracts}
\label{app:contracts}

Table~\ref{tab:amenity_contracts} compares coworkers in the same firm, year and occupational layer, holding sex, education, age and tenure fixed. The pooled fixed-term markdown gap is 5.5 log points using October labor and 5.4 using annual-average labor. It is largest among managers and professionals under either measure. For part-time workers, the pooled markdown gap changes from 5.3 to $-0.3$ log points. The pay gap is the same in both calculations, so the difference lies in the assigned claim. The two pairs of columns differ in the measure of labor and in the technology: the annual-average columns use the fit with layers as perfect substitutes, the only one we estimate with that measure of labor (Appendix~\ref{app:nu_one}). The measure of labor accounts for nearly all of the part-time difference: with perfect substitutes and October labor, the part-time gap is 5.0 log points.

\begin{table}[!htbp]
\caption{Contract gaps among coworkers under two measures of labor}
\centering
\begingroup
\setlength{\tabcolsep}{4pt}
\begin{tabular*}{\textwidth}{@{\extracolsep{\fill}}lccccc@{}}
\toprule
 &  & \multicolumn{2}{c}{October labor} & \multicolumn{2}{c}{Annual-average labor}\\
\cmidrule(lr){3-4}\cmidrule(lr){5-6}
Occupational layer & Pay & Claim & Markdown & Claim & Markdown\\
\midrule
\multicolumn{6}{l}{\textit{A. Fixed-term relative to permanent}}\\
All layers & $-0.045^{***}$ & $0.010^{***}$ & $0.055^{***}$ & $0.009^{***}$ & $0.054^{***}$\\
 & $(0.003)$ & $(0.001)$ & $(0.002)$ & $(0.0003)$ & $(0.003)$\\
Service and manual workers & $-0.016^{***}$ & $0.009^{***}$ & $0.025^{***}$ & $0.012^{***}$ & $0.028^{***}$\\
 & $(0.003)$ & $(0.0002)$ & $(0.003)$ & $(0.0002)$ & $(0.003)$\\
Technicians and clerks & $-0.059^{***}$ & $0.005^{***}$ & $0.064^{***}$ & $0.011^{***}$ & $0.070^{***}$\\
 & $(0.003)$ & $(0.0002)$ & $(0.003)$ & $(0.0002)$ & $(0.003)$\\
Managers and professionals & $-0.159^{***}$ & $0.011^{***}$ & $0.169^{***}$ & $0.011^{***}$ & $0.170^{***}$\\
 & $(0.007)$ & $(0.001)$ & $(0.007)$ & $(0.0004)$ & $(0.007)$\\
\multicolumn{6}{l}{Share of residual variation in contract status explained by hours: 0.2\%}\\
\midrule
\multicolumn{6}{l}{\textit{B. Part-time relative to full-time}}\\
All layers & $0.090^{***}$ & $0.143^{***}$ & $0.053^{***}$ & $0.087^{***}$ & $-0.003$\\
 & $(0.004)$ & $(0.001)$ & $(0.004)$ & $(0.0004)$ & $(0.004)$\\
Service and manual workers & $0.107^{***}$ & $0.138^{***}$ & $0.031^{***}$ & $0.086^{***}$ & $-0.021^{***}$\\
 & $(0.004)$ & $(0.001)$ & $(0.004)$ & $(0.0004)$ & $(0.005)$\\
Technicians and clerks & $0.069^{***}$ & $0.141^{***}$ & $0.072^{***}$ & $0.088^{***}$ & $0.019^{***}$\\
 & $(0.006)$ & $(0.0004)$ & $(0.006)$ & $(0.0004)$ & $(0.006)$\\
Managers and professionals & $0.073^{***}$ & $0.147^{***}$ & $0.075^{***}$ & $0.088^{***}$ & $0.015$\\
 & $(0.010)$ & $(0.0004)$ & $(0.010)$ & $(0.0002)$ & $(0.010)$\\
\multicolumn{6}{l}{Share of residual variation in contract status explained by hours: 74.7\%}\\
\bottomrule
\end{tabular*}
\endgroup
\note[Notes]{The common sample comprises 19,088,715 worker-years at 83,397 firms. Entries are gaps in logs per full-time equivalent. Both indicators enter jointly, with firm-year-occupational layer effects and controls for sex, education, age, age squared and tenure bands. Claims use the estimated quality schedule and the indicated labor measure. The October columns use the headline technology, and the annual-average columns the technology with layers as perfect substitutes ($\nu^{\mathrm{in}}=1$; Appendix~\ref{app:nu_one}), the only one estimated with that measure of labor. The hours statistic gives the share of remaining within-cell variation in the contract indicator explained by normal hours and the overtime share. Firm-clustered standard errors in parentheses condition on the production estimates. $^{*}p<0.10$, $^{**}p<0.05$, $^{***}p<0.01$.
}
\label{tab:amenity_contracts}
\end{table}

\subsection{Job ladders, hiring costs and backloading}
\label{app:closing}

Across the same 433,511 long jobs, averaging expected log markdowns over the first ten eligible years (eligibility begins at two years of completed tenure) leaves about three quarters of the variance observed in the first eligible year (0.239 versus 0.315 in panel A of Table~\ref{tab:closing_persistence}). The realized-claim comparison is similar (0.234 versus 0.309). The median ratio of expected claim to employer cost is 1.517 in the first eligible year and 1.387 in the last. Panel B compares workers at different tenures in the cross-section. Among managers and professionals, the median ratio falls from 1.214 at two to five years to 0.914 at twenty or more.

\begin{table}[!htbp]
\caption{Markdown persistence on long jobs and claim-to-cost ratios by tenure}
\centering
\begingroup
\setlength{\tabcolsep}{5pt}
\begin{tabular*}{\textwidth}{@{\extracolsep{\fill}}lccccc@{}}
\toprule
\multicolumn{6}{l}{\textit{A. Windows of the same long jobs}}\\
 &  & \multicolumn{2}{c}{Variance across jobs} & \multicolumn{2}{c}{Median claim / employer cost}\\
\cmidrule(lr){3-4}\cmidrule(lr){5-6}
Observed window & Years averaged & Expected & Realized & Expected & Realized\\
\midrule
First eligible years & 1 & 0.315 & 0.309 & 1.517 & 1.505\\
 & 2 & 0.283 & 0.278 & 1.491 & 1.487\\
 & 3 & 0.269 & 0.266 & 1.470 & 1.475\\
 & 5 & 0.255 & 0.250 & 1.440 & 1.451\\
 & 10 & 0.239 & 0.234 & 1.389 & 1.408\\
Last eligible years & 1 & 0.286 & 0.390 & 1.387 & 1.319\\
 & 2 & 0.262 & 0.335 & 1.374 & 1.319\\
 & 3 & 0.254 & 0.314 & 1.349 & 1.316\\
 & 5 & 0.247 & 0.281 & 1.334 & 1.318\\
 & 10 & 0.237 & 0.243 & 1.351 & 1.361\\
\midrule
\multicolumn{6}{l}{\textit{B. Occupational layer and completed tenure, cross-section}}\\
Occupational layer & Tenure (years) & \multicolumn{2}{c}{Worker-years} & \multicolumn{2}{c}{Median claim / employer cost}\\
\cmidrule(lr){5-6}
 &  & \multicolumn{2}{c}{} & Expected & Realized\\
Service and manual workers & 2--5 & \multicolumn{2}{c}{1,704,601} & 1.367 & 1.380\\
 & 6--10 & \multicolumn{2}{c}{927,984} & 1.429 & 1.426\\
 & 11--19 & \multicolumn{2}{c}{818,320} & 1.422 & 1.421\\
 & 20+ & \multicolumn{2}{c}{545,948} & 1.422 & 1.416\\
Technicians and clerks & 2--5 & \multicolumn{2}{c}{2,567,105} & 1.372 & 1.362\\
 & 6--10 & \multicolumn{2}{c}{2,035,131} & 1.429 & 1.406\\
 & 11--19 & \multicolumn{2}{c}{2,385,576} & 1.413 & 1.394\\
 & 20+ & \multicolumn{2}{c}{1,855,303} & 1.362 & 1.333\\
Managers and professionals & 2--5 & \multicolumn{2}{c}{335,925} & 1.214 & 1.178\\
 & 6--10 & \multicolumn{2}{c}{269,646} & 1.134 & 1.104\\
 & 11--19 & \multicolumn{2}{c}{332,329} & 1.028 & 1.007\\
 & 20+ & \multicolumn{2}{c}{286,093} & 0.914 & 0.886\\
\bottomrule
\end{tabular*}
\endgroup
\note[Notes]{Panel A follows the same 433,511 jobs with at least ten consecutive eligible years. Eligibility begins at two years of completed tenure. The variance is across jobs after averaging each job's sector-year-demeaned log markdown over the indicated window. The median ratio uses each job's total claim divided by its total employer cost over that window. Panel B groups worker-years by occupation and completed tenure. Figure~\ref{fig:section6_life_of_job} plots its expected-claim ratios.
}
\label{tab:closing_persistence}
\end{table}

\begin{figure}[!htbp]
\caption{Claims relative to employer cost by tenure}
\centering
\includegraphics[width=.85\textwidth]{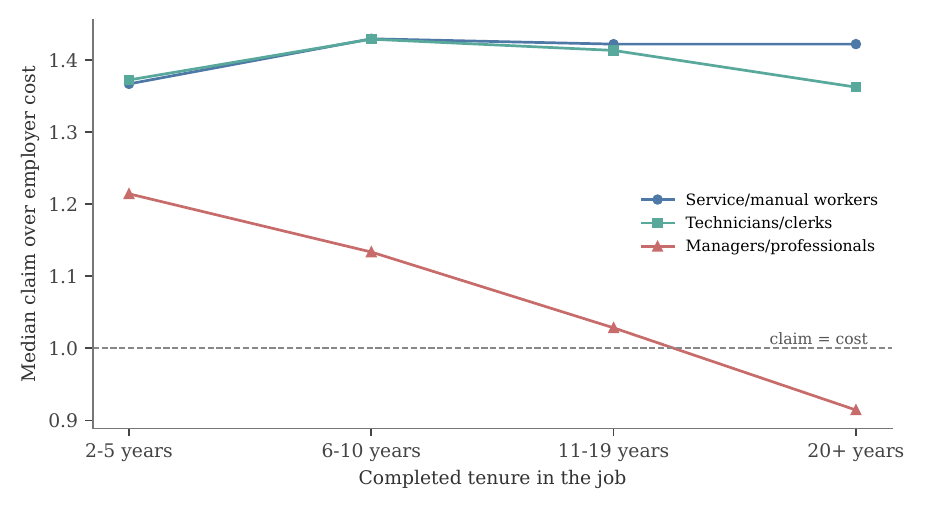}
\note[Notes]{Expected claims. Median ratio of the claim to employer cost (pay times 1.2375) across worker-years, by occupational layer and completed tenure in the job. The first tenure band (0--1 years) is left out because October labor overstates the labor of recent hires (Section~\ref{sec:data_pay}). Panel A of Table~\ref{tab:closing_persistence} follows the same jobs over tenure.}
\label{fig:section6_life_of_job}
\end{figure}

Figure~\ref{fig:section6_life_of_job} plots panel B of Table~\ref{tab:closing_persistence}: the median ratio of the claim to employer cost by tenure, for each occupational layer.

Within a labor market, workers who rank higher in pay leave less often, and larger firms pay more (Table~\ref{tab:closing_search_frictions}). Within a firm, year and occupational layer, and holding log efficiency units fixed, 10,000 euros more in employer cost per worker is associated with a 0.47 percentage-point higher exit probability. Formal training spending per hire rises with the firm claim component, with an elasticity of 1.17. The gap between claim and employer cost rises by 1.65 euros per euro of training cost times turnover under expected claims and by 2.22 under realized claims.

\begin{table}[!htbp]
\caption{Coworker exits, the job ladder and formal training costs}
\centering
\begingroup
\setlength{\tabcolsep}{5pt}
\begin{tabular*}{\textwidth}{@{\extracolsep{\fill}}llc@{}}
\toprule
Outcome & Predictor & Slope\\
\midrule
\multicolumn{3}{l}{\textit{A. Coworkers in the same firm, year and occupational layer}}\\
Exit probability & Employer cost per worker (10,000 euros) & $0.0047^{***}$\\
 &  & $(0.0002)$\\
Exit probability & Log efficiency units & $-0.135^{***}$\\
 &  & $(0.001)$\\
\midrule
\multicolumn{3}{l}{\textit{B. Position in the labor market}}\\
Exit probability & Pay rank in the market & $-0.025^{***}$\\
 &  & $(0.002)$\\
Firm log pay & Log firm size within the market & $0.048^{***}$\\
 &  & $(0.002)$\\
\midrule
\multicolumn{3}{l}{\textit{C. Formal training costs}}\\
Firm pay component & Log training spending per hire & $0.020^{***}$\\
 &  & $(0.002)$\\
Log training spending per hire & Firm claim component & $1.167^{***}$\\
 &  & $(0.108)$\\
Expected claim less cost & Training cost per hire $\times$ turnover & $1.65^{**}$\\
 &  & $(0.68)$\\
Realized claim less cost & Training cost per hire $\times$ turnover & $2.22^{***}$\\
 &  & $(0.85)$\\
\bottomrule
\end{tabular*}
\endgroup
\note[Notes]{The exit regressions use unweighted worker-years. Panel A reports two slopes from the same coworker regression. Pay rank is measured within region-industry-year markets. Firm regressions are weighted by workers. Formal training spending per observed hire includes training of incumbents and covers only part of hiring costs. The firm claim component uses expected claims. The last two outcomes are the claim minus employer cost per worker in euros. Parentheses give firm-clustered standard errors conditional on the production estimates. $^{*}p<0.10$, $^{**}p<0.05$, $^{***}p<0.01$.
}
\label{tab:closing_search_frictions}
\end{table}
\FloatBarrier
\section{Exhibits with realized claims}
\label{app:realized}

On the same 19.2 million worker-years, using realized value added raises the variance of log markdowns from 0.322 to 0.380 (Table~\ref{tab:claim_va_robustness}). Within-firm-year variance stays at 0.125 (Appendix~\ref{app:expected_va}). The exhibits below use all 20.8 million worker-years with realized claims, for which log markdown variance is 0.389.

At the median, pay is 62 percent of the worker's claim under either valuation (Tables~\ref{tab:distribution} and~\ref{tab:realized_distribution}).

\begin{table}[!htbp]
\caption{Realized claims: individual markdowns by worker characteristics}
\centering
\begingroup
\setlength{\tabcolsep}{5.5pt}
\renewcommand{\arraystretch}{0.78}
\begin{tabular*}{\textwidth}{@{\extracolsep{\fill}}lrrrr@{}}
\toprule
Worker group & Worker-years & \shortstack{Median\\claim/pay} & \shortstack{Middle 50\%\\of claim/pay} & \shortstack{Median pay as\\\% of claim} \\
\midrule
\textbf{All workers} & \textbf{20,827,777} & \textbf{1.61} & \textbf{1.15--2.30} & \textbf{62\%} \\
\midrule
\multicolumn{5}{l}{\textit{A. Occupational layer}} \\
Service and manual workers & 7,091,295 & 1.65 & 1.20--2.30 & 61\% \\
Technicians and clerks & 12,123,938 & 1.63 & 1.16--2.32 & 62\% \\
Managers and professionals & 1,612,544 & 1.31 & 0.85--2.01 & 77\% \\
\midrule
\multicolumn{5}{l}{\textit{B. Education}} \\
Below secondary & 10,519,885 & 1.52 & 1.11--2.11 & 66\% \\
Secondary & 7,574,140 & 1.80 & 1.27--2.57 & 56\% \\
Tertiary & 2,733,752 & 1.53 & 1.02--2.28 & 65\% \\
\midrule
\multicolumn{5}{l}{\textit{C. Age}} \\
Under 25 & 2,192,847 & 1.48 & 1.06--2.07 & 68\% \\
25--34 & 5,691,114 & 1.62 & 1.16--2.30 & 62\% \\
35--44 & 6,038,126 & 1.64 & 1.17--2.34 & 61\% \\
45--54 & 4,645,064 & 1.64 & 1.17--2.34 & 61\% \\
55--70 & 2,242,086 & 1.62 & 1.14--2.33 & 62\% \\
Over 70 & 18,540 & 1.54 & 0.98--2.36 & 65\% \\
\midrule
\multicolumn{5}{l}{\textit{D. Tenure}} \\
0--1 years & 5,294,134 & 1.40 & 0.99--2.00 & 71\% \\
2--5 years & 5,106,320 & 1.69 & 1.21--2.39 & 59\% \\
6 or more years & 10,427,323 & 1.69 & 1.21--2.39 & 59\% \\
\midrule
\multicolumn{5}{l}{\textit{E. Sex}} \\
Men & 12,400,306 & 1.54 & 1.09--2.21 & 65\% \\
Women & 8,427,471 & 1.72 & 1.24--2.42 & 58\% \\
\midrule
\multicolumn{5}{l}{\textit{F. Contract}} \\
Permanent & 15,002,806 & 1.65 & 1.18--2.35 & 61\% \\
Fixed term & 5,824,971 & 1.53 & 1.08--2.17 & 65\% \\
\midrule
\multicolumn{5}{l}{\textit{G. Work schedule}} \\
Full time & 18,499,125 & 1.60 & 1.15--2.28 & 62\% \\
Part time & 2,328,652 & 1.70 & 1.16--2.45 & 59\% \\
\midrule
\multicolumn{5}{l}{\textit{H. Task content}} \\
Low cognitive & 11,378,902 & 1.53 & 1.10--2.16 & 65\% \\
High cognitive & 9,448,875 & 1.72 & 1.22--2.47 & 58\% \\
Low routine & 12,347,368 & 1.54 & 1.10--2.17 & 65\% \\
High routine & 8,480,409 & 1.73 & 1.23--2.49 & 58\% \\
Low manual & 11,947,378 & 1.61 & 1.14--2.29 & 62\% \\
High manual & 8,880,399 & 1.62 & 1.16--2.31 & 62\% \\
\midrule
\multicolumn{5}{l}{\textit{I. Hours input}} \\
FTE below 1 & 5,632,431 & 1.68 & 1.18--2.47 & 59\% \\
FTE of 1 or above & 15,195,346 & 1.59 & 1.14--2.24 & 63\% \\
\bottomrule
\end{tabular*}

\endgroup
\note[Notes]{Each worker-year receives equal weight. The markdown is the worker's estimated claim on realized value added divided by annualized pay. The middle 50 percent spans the 25th to 75th percentiles. Each panel groups workers by one characteristic at a time, so comparisons include differences in where the groups work. Low and high task scores are defined relative to the worker-year median within sector and occupational layer, with ties in the low group. FTE measures hours relative to full time. Missing sex, contract type and hours are coded as male, permanent and full-time, respectively.}
\label{tab:realized_distribution}
\end{table}

\begin{figure}[!htbp]
\caption{Realized claims: the distribution of individual markdowns}
\centering
\includegraphics[width=\textwidth,height=.65\textheight,keepaspectratio]{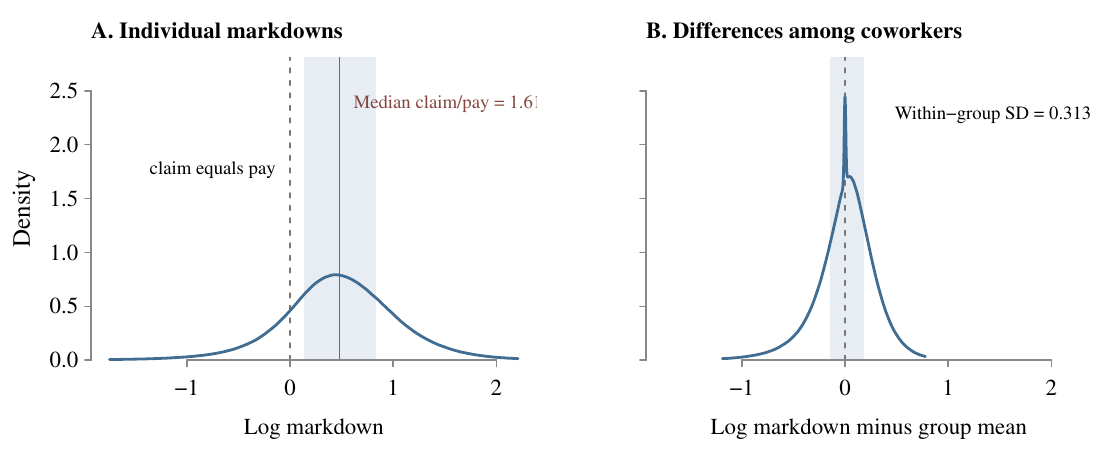}
\note[Notes]{Each observation is a worker-year with a realized claim. Panel A shows the log of the claim-to-pay ratio. Panel B subtracts the mean log markdown among workers in the same firm, year and occupational layer. Zero in panel B denotes the group mean. The spike at zero comes from the 1.5 percent of worker-years with no coworker in the same firm, year and occupational layer. Shading marks the middle 50 percent of each distribution. Each density uses the full sample and is displayed from its 0.5th to its 99.5th percentile.}
\label{fig:realized_individual_markdown_distribution}
\end{figure}

The additional dispersion lies between firm-year-layer cells: subtracting the mean log markdown for workers in the same firm, year and occupational layer reduces the standard deviation from 0.624 to 0.313, against 0.567 and 0.314 with expected claims (Figures~\ref{fig:realized_individual_markdown_distribution} and~\ref{fig:individual_markdown_distribution}).

On common worker-years, valuing claims at realized value added raises the between-firm-year share of markdown variance from 61.0 to 67.0 percent (Table~\ref{tab:claim_va_robustness}). Including all worker-years with realized claims brings the share to 68.0 percent (Table~\ref{tab:realized_resolution_ladder}).

\begin{table}[!htbp]
\caption{Realized claims: variation between and within groups}
\centering
\begingroup
\setlength{\tabcolsep}{5.5pt}
\begin{tabular*}{\textwidth}{@{\extracolsep{\fill}}lrlccc@{}}
\toprule
 & & & \multicolumn{2}{c}{Share of variance (\%)} & \\
\cmidrule(lr){4-5}
Grouping & Groups & Outcome & Between & Within & Within RMS (logs) \\
\midrule
Economy-wide & 1 & Markdown & 0.0 & 100.0 & 0.6241\\
 &  & Claim & 0.0 & 100.0 & 0.7605\\
 &  & Pay & 0.0 & 100.0 & 0.5619\\
\addlinespace
Sector and year & 80 & Markdown & 1.9 & 98.1 & 0.6181\\
 &  & Claim & 1.9 & 98.1 & 0.7534\\
 &  & Pay & 5.1 & 94.9 & 0.5475\\
\addlinespace
Occupational layer & 3 & Markdown & 0.9 & 99.1 & 0.6212\\
 &  & Claim & 7.6 & 92.4 & 0.7313\\
 &  & Pay & 20.9 & 79.1 & 0.4998\\
\addlinespace
Sector, year and layer & 240 & Markdown & 3.4 & 96.6 & 0.6135\\
 &  & Claim & 9.9 & 90.1 & 0.7218\\
 &  & Pay & 25.0 & 75.0 & 0.4865\\
\addlinespace
Firm and year & 757,354 & Markdown & 68.0 & 32.0 & 0.3532\\
 &  & Claim & 81.0 & 19.0 & 0.3316\\
 &  & Pay & 43.7 & 56.3 & 0.4215\\
\addlinespace
Firm, year and layer & 1,713,100 & Markdown & 74.9 & 25.1 & 0.3128\\
 &  & Claim & 85.3 & 14.7 & 0.2914\\
 &  & Pay & 60.3 & 39.7 & 0.3540\\
\bottomrule
\end{tabular*}

\endgroup
\note[Notes]{Each worker-year receives equal weight. All rows use the same sample of realized claims, annualized pay, and markdowns, measured in logs. Between and within shares sum to 100 percent for each outcome and grouping. Within RMS is the root mean squared deviation from the group mean.}
\label{tab:realized_resolution_ladder}
\end{table}

Women have higher markdowns than men within the same firm, year and occupational layer. The estimated gap is 22.0 log points with realized claims and 21.9 with expected claims (column (5) of Tables~\ref{tab:realized_observables} and~\ref{tab:observables}).

\begin{table}[!htbp]
\caption{Realized claims: worker characteristics and log markdowns}
\centering
\begingroup
\setlength{\tabcolsep}{5.5pt}
\begin{tabular*}{\textwidth}{@{\extracolsep{\fill}}lccccc@{}}
\toprule
 & (1) & (2) & (3) & (4) & (5)\\
Fixed effects & Year & Sector $\times$ year & \shortstack{Sector $\times$ year\\+ layer} & Firm $\times$ year & \shortstack{Firm $\times$ year\\$\times$ layer}\\
\midrule
Women & 0.106$^{***}$ & 0.097$^{***}$ & 0.084$^{***}$ & 0.240$^{***}$ & 0.220$^{***}$\\
 & (0.001) & (0.001) & (0.001) & (0.0005) & (0.0004)\\
Secondary education & 0.207$^{***}$ & 0.220$^{***}$ & 0.237$^{***}$ & 0.130$^{***}$ & 0.156$^{***}$\\
 & (0.001) & (0.001) & (0.001) & (0.0004) & (0.0004)\\
Tertiary education & 0.026$^{***}$ & 0.036$^{***}$ & 0.150$^{***}$ & $-0.227^{***}$ & $-0.090^{***}$\\
 & (0.001) & (0.001) & (0.001) & (0.001) & (0.001)\\
Age & 0.019$^{***}$ & 0.019$^{***}$ & 0.021$^{***}$ & 0.018$^{***}$ & 0.020$^{***}$\\
 & (0.0002) & (0.0002) & (0.0002) & (0.0001) & (0.0001)\\
Age$^2$/100 & $-0.018^{***}$ & $-0.018^{***}$ & $-0.020^{***}$ & $-0.018^{***}$ & $-0.019^{***}$\\
 & (0.0002) & (0.0002) & (0.0002) & (0.0001) & (0.0001)\\
\midrule
Observations & 20,827,777 & 20,827,777 & 20,827,777 & 20,827,488 & 20,518,992\\
$R^2$ & 0.04 & 0.05 & 0.06 & 0.73 & 0.78\\
Within $R^2$ & 0.034 & 0.035 & 0.038 & 0.166 & 0.151\\
\bottomrule
\end{tabular*}

\endgroup
\note[Notes]{The dependent variable is the log markdown based on realized claims. Each column includes sex, education, age and age squared, with the fixed effects shown in the heading. Column (3) adds separate occupational-layer effects to sector-by-year effects. Column (5) compares workers in the same firm, year and occupational layer. The reference groups are men and workers with less than secondary education. Standard errors in parentheses are clustered by worker. $^{*}p<0.10$, $^{**}p<0.05$, $^{***}p<0.01$.}
\label{tab:realized_observables}
\end{table}

Pay does not depend on the valuation, and its variance is similar in the two samples, so the higher variances of realized claims and markdowns are offset by a larger covariance between them (panel A of Tables~\ref{tab:realized_inequality_accounting} and~\ref{tab:inequality_accounting}). Managers and professionals earn 97.5 log points more than service and manual workers, while their realized claims are only 74.3 log points higher. Their mean markdown is therefore 23.1 log points lower (panel B).

\begin{table}[!htbp]
\caption{Realized claims: pay dispersion and occupational gaps in claims, pay and markdowns}
\centering
\begingroup
\setlength{\tabcolsep}{5.5pt}
\begin{tabular*}{\textwidth}{@{\extracolsep{\fill}}lcccc}
\toprule
\multicolumn{5}{l}{\textit{A. Variance of log pay}}\\
 & $\operatorname{Var}(C)$ & $\operatorname{Var}(M)$ & $-2\operatorname{Cov}(C,M)$ & $\operatorname{Var}(P)$\\
All workers & 0.5784 & 0.3895 & $-0.6521$ & 0.3158\\
\midrule
\multicolumn{5}{l}{\textit{B. Mean log gaps relative to service and manual workers}}\\
\multicolumn{2}{l}{Occupational layer} & Claim gap & Pay gap & Markdown gap\\
\multicolumn{2}{l}{Technicians/clerks} & 0.3283 & 0.3381 & $-0.0097$\\
\multicolumn{2}{l}{Managers/professionals} & 0.7433 & 0.9746 & $-0.2313$\\
\bottomrule
\end{tabular*}
\note[Notes]{Each worker-year in the full analysis panel receives equal weight. $C$, $P$ and $M$ denote log realized claims, log annualized pay and log markdowns per worker. Since $P=C-M$, the first three terms in panel A sum to the variance of log pay. Panel B subtracts the service and manual worker mean from each occupational layer mean.}

\endgroup
\label{tab:realized_inequality_accounting}
\end{table}

\begin{figure}[!htbp]
\caption{Realized claims: firm claim, pay and markdown components}
\centering
\subcaptionbox{Claims and pay\label{fig:realized_firm_claim_vs_compensation}}{\includegraphics[width=.48\textwidth]{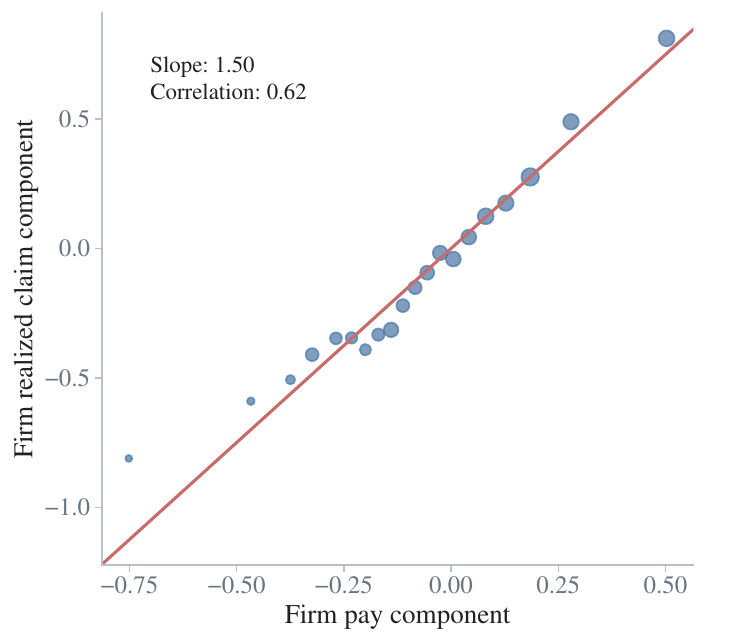}}\hfill
\subcaptionbox{Markdowns and pay\label{fig:realized_firm_markdown_vs_compensation}}{\includegraphics[width=.48\textwidth]{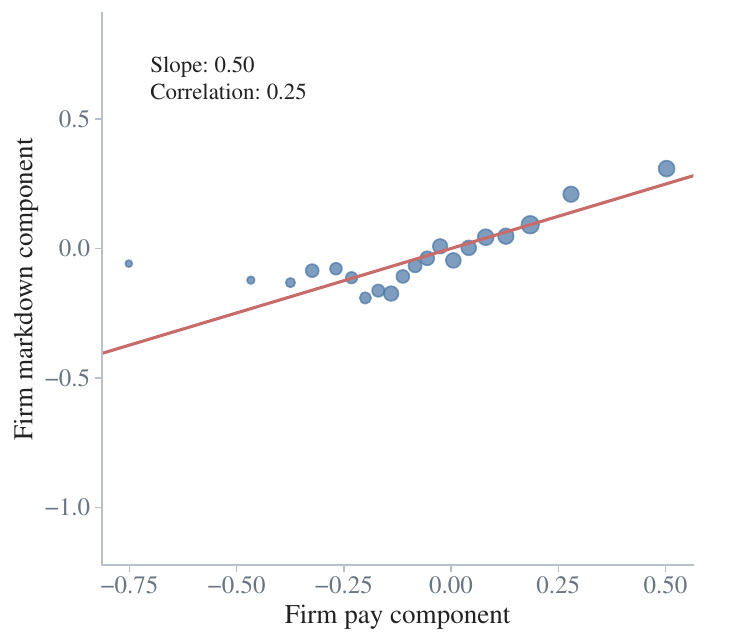}}
\note[Notes]{Uncorrected firm components from models with worker, firm and year effects and $(\mathrm{age}-40)^2$. Points are twenty equal-count firm-rank bins with worker-year-weighted means. Lines are weighted regressions over all firms, using their worker-year counts.}
\label{fig:realized_firm_wage_markdown_components}
\end{figure}

Across firms, a one-log-point increase in the firm pay component is associated with a 1.50-log-point increase in the realized claim component and a 0.50-log-point increase in the markdown component (Figure~\ref{fig:realized_firm_wage_markdown_components}). The corresponding slopes with expected claims are 1.51 and 0.51 (Figure~\ref{fig:firm_wage_markdown_components}).

\FloatBarrier
\section{Layers as perfect substitutes}
\label{app:nu_one}

The headline technology estimates the curvature $\nu^{\mathrm{in}}$ that governs substitution across occupational layers. This appendix repeats the main results with $\nu^{\mathrm{in}}$ fixed at one. Effective labor is then the weighted sum $H_{jt}=\sum_g a_{sg}L_{jtg}$, and the layers are perfect substitutes: one efficiency unit of layer $g$ replaces $a_{sg}/a_{sh}$ efficiency units of layer $h$, whatever the firm's mix. The restricted fit uses the same sample, moments and estimator as the headline (Appendix~\ref{app:pf_estimation}). The data reject the restriction. The estimate of $\nu^{\mathrm{in}}$ is 0.880 with a standard error of 0.013, and freeing it lowers Hansen's $J$ statistic from 1,420.3 to 1,299.2 at the cost of one degree of freedom.

The restriction changes the measurement in two ways. First, the claim per efficiency unit of layer $g$ becomes $\theta_{L,jt}Y_{jt}\,a_{sg}/H_{jt}$. The claims per efficiency unit of a firm's layers then differ only through the weights $a_{sg}$, and they no longer fall with a layer's size relative to the other layers. Second, the restricted fit has a labor elasticity about two percentage points higher in every sector, 0.75 to 0.85 instead of 0.73 to 0.82 (Table~\ref{tab:pf_technology}), and a somewhat different quality schedule (Table~\ref{tab:pf_schedule_full}). Its coefficients for women, for example, are 6 to 7 log points, and their 95 percent confidence intervals include zero in every layer. Because the claims of a firm's workers add up to the labor elasticity times value added (Proposition~\ref{prop:claims}), a higher elasticity by itself raises all claims of a firm in the same proportion.

\begin{table}[!htbp]
\caption{Main results under the two technologies}
\centering
\begingroup
\renewcommand{\arraystretch}{1}
\setlength{\tabcolsep}{5.5pt}
\begin{tabular*}{\textwidth}{@{\extracolsep{\fill}}lcc@{}}
\toprule
 & \makecell{Imperfect substitutes\\(headline)} & \makecell{Perfect substitutes\\($\nu^{\mathrm{in}}=1$)}\\
\midrule
\multicolumn{3}{l}{\textit{A. Technology}}\\
Labor elasticity, range across sectors & 0.73--0.82 & 0.75--0.85\\
\addlinespace
\multicolumn{3}{l}{\textit{B. Individual markdowns}}\\
Median markdown (claim over pay) & 1.62 & 1.68\\
Variance of the log markdown & 0.322 & 0.319\\
Share of that variance within firm-years (\%) & 39.0 & 38.4\\
Share within firm-year-layer cells (\%) & 30.7 & 29.6\\
Share between jobs, jobs of five or more years (\%) & 84 & 84\\
Firm component variance, corrected & 0.215 & 0.213\\
Worker component variance, corrected & 0.100 & 0.098\\
Twice the worker--firm covariance, corrected & $-$0.080 & $-$0.076\\
\addlinespace
\multicolumn{3}{l}{\textit{C. Pass-through and markdown gaps}}\\
Firm pay component on firm claim component & 0.242 & 0.244\\
Per 10 points of payroll share (log points) & 2.9 & 3.0\\
Women relative to male coworkers (log points) & 21.9 & 19.5\\
Fixed-term relative to permanent coworkers (log points) & 5.5 & 5.0\\
Displaced leavers, year five (log points) & 9.3 & 9.6\\
\addlinespace
\multicolumn{3}{l}{\textit{D. Value-added gains from removing 10\% of persistent variance, and moves}}\\
Firm markdowns across firms (\%) & 4.7 & 5.5\\
Firm effects only (\%) & 6.0 & 7.1\\
Workforce composition only (\%) & $-$1.6 & $-$1.8\\
Layer markdowns within firms (\%) & 0.4 & 0\textsuperscript{a}\\
Normal approximation at a labor elasticity of $2/3$ (\%) & 1.7 & 1.7\\
Moves on which pay and marginal product diverge (\%) & 46.5 & 46.4\\
\bottomrule
\end{tabular*}
\endgroup
\note[Notes]{Expected claims. The first column is the headline technology, with the curvature across layers estimated; the second fixes $\nu^{\mathrm{in}}=1$. Each entry comes from the exhibit of the main text or of Appendices~\ref{app:measurement}--\ref{app:theories} that reports it, computed in the same way under each technology. Panel A: means of the output elasticity of labor across firm-years, lowest and highest of the four sectors (Table~\ref{tab:pf_technology}). Panel B: markdown statistics of Tables~\ref{tab:distribution}, \ref{tab:resolution} and~\ref{tab:closing_four_blocks}, and the leave-out variance components of the log markdown (Appendix Table~\ref{tab:kss_variance_components}). Panel C: the slope of the firm pay component on the firm claim component (Appendix Table~\ref{tab:closing_passthrough}); the markdown slope on the payroll share (Table~\ref{tab:closing_market_power}); the coworker gaps for women and fixed-term workers (Appendix Tables~\ref{tab:observables} and~\ref{tab:amenity_contracts}); and the markdown gap of displaced leavers five years after the event (Figure~\ref{fig:job_loss}). Panel D: the gains of Figure~\ref{fig:misallocation_components} and Appendix Table~\ref{tab:misallocation}, and the share of moves of Table~\ref{tab:mover_pay_groups} on which relative pay and the marginal product move in opposite directions. $^{a}$With perfect substitutes, value added depends on the layers only through their weighted sum, so at given effective labor the mix of layers does not change output: the gain from compressing layer markdowns within firms is zero by construction.}
\label{tab:nu_comparison}
\end{table}

The level of markdowns moves with the labor elasticity (Table~\ref{tab:nu_comparison}): the median markdown is 1.68 with perfect substitutes and 1.62 in the headline. The shares of the variance of the log markdown within firm-years, within firm-year-layer cells and between jobs differ by one percentage point or less, and the leave-out decomposition gives the same ordering of worker and firm components. The pass-through of firm claims into firm pay is 0.244 with perfect substitutes and 0.242 in the headline. Among the coworker gaps, the gap for women is the one that moves most, from 19.5 to 21.9 log points, because the headline schedule credits women with more efficiency.

The output cost of markdown differences across firms is larger with perfect substitutes: removing 10 percent of their persistent variance raises value added by 5.5 percent, against 4.7 percent in the headline. The difference comes from the labor elasticity. A higher elasticity makes a firm's labor demand respond more to its markdown, and with the elasticity set to two thirds for both technologies the normal approximation gives the same 1.7 percent. With perfect substitutes, the within-firm layer exercise gains nothing by construction (note $a$ of Table~\ref{tab:nu_comparison}). Under both technologies, the output cost lies in the markdown differences between firms, and markdown differences within firms cost little or nothing.

\end{document}